\let\AMEKernelLabel\label
\documentclass[aps,physrev,reprint,superscriptaddress,nofootinbib,longbibliography,floatfix]{revtex4-2}
\usepackage[utf8]{inputenc}
\usepackage[T1]{fontenc}\usepackage{fix-cm}
\usepackage{amsmath,amssymb,amsthm,bm}
\allowdisplaybreaks[4]
\usepackage{dsfont}
\usepackage{graphicx}
\usepackage{booktabs}
\usepackage{xcolor}
\usepackage{longtable}
\usepackage{tikz}
\usetikzlibrary{arrows.meta,positioning,calc,patterns,fit,shapes.geometric,backgrounds}
\definecolor{qbc}{HTML}{0E7C86}      \definecolor{qtc}{HTML}{D4812A}      \definecolor{clfill}{HTML}{E4EEFA}   \definecolor{clline}{HTML}{2E5E99}
\definecolor{tfill}{HTML}{FCE2D8}    \definecolor{tline}{HTML}{C0392B}
\definecolor{dfill}{HTML}{EFE4F8}    \definecolor{dline}{HTML}{7A3E9D}
\definecolor{bandfill}{HTML}{EEF0F3} \definecolor{bandline}{HTML}{C9CED6}
\definecolor{agentc}{HTML}{2E5E99}   \definecolor{envc}{HTML}{0E7C86}     \definecolor{rewc}{HTML}{2E8B57}     \definecolor{emec}{HTML}{D4812A}     \definecolor{inkc}{HTML}{2B2F36}

\tikzset{
  qbwire/.style={draw=qbc, line width=0.75pt},
  qtwire/.style={draw=qtc, line width=0.75pt},
  plabel/.style={font=\footnotesize, text=inkc, inner sep=0pt},
  dchip/.style={rounded corners=1.1pt, text=white, inner sep=0pt, minimum width=2.5mm, minimum height=2.5mm,
                font=\fontsize{5.4}{5.4}\selectfont\bfseries\sffamily},
  dchip2/.style={dchip, fill=qbc},
  dchip3/.style={dchip, fill=qtc},
  gbase/.style={rounded corners=1.2pt, line width=0.5pt, minimum width=3.5mm, minimum height=3.4mm,
                inner sep=0.4pt, font=\fontsize{6.6}{6.6}\selectfont, text=inkc},
  gC/.style={gbase, draw=clline, fill=clfill},
  gT/.style={gbase, draw=tline, fill=tfill, line width=0.65pt},
  gD/.style={gbase, draw=dline, fill=dfill, line width=0.6pt},
  ctrldot/.style={circle, fill=inkc, inner sep=0pt, minimum size=1.75mm},
  targ/.style={circle, draw=inkc, fill=white, line width=0.55pt, inner sep=0pt, minimum size=2.8mm,
               path picture={\draw[inkc, line width=0.55pt]
                 (path picture bounding box.north) -- (path picture bounding box.south)
                 (path picture bounding box.west) -- (path picture bounding box.east);}},
  targP/.style={targ, minimum size=3.4mm},
  cnotline/.style={draw=inkc, line width=0.55pt},
  spine/.style={draw=inkc, line width=1.25pt, line cap=round},
  dlink/.style={draw=dline, line width=1.3pt},
}

\usetikzlibrary{decorations.pathreplacing}
\tikzset{
  cwire/.style={draw=black, line width=0.5pt},
  clabel/.style={font=\footnotesize, text=black, inner sep=0pt, anchor=east},
  cdim/.style={font=\fontsize{5.4}{5.4}\selectfont, text=black, inner sep=0pt, anchor=east},
  cbrace/.style={draw=black, line width=0.5pt, decorate, decoration={brace, mirror, amplitude=1.6pt}},
  cgate/.style={draw=black, fill=white, line width=0.5pt, minimum width=3.5mm, minimum height=3.4mm,
                inner sep=0.4pt, font=\fontsize{6.6}{6.6}\selectfont, text=black},
  cctrl/.style={circle, fill=black, inner sep=0pt, minimum size=1.6mm},
  ctarg/.style={circle, draw=black, fill=white, line width=0.5pt, inner sep=0pt, minimum size=2.8mm,
               path picture={\draw[black, line width=0.5pt]
                 (path picture bounding box.north) -- (path picture bounding box.south)
                 (path picture bounding box.west) -- (path picture bounding box.east);}},
  ctargP/.style={ctarg, minimum size=3.4mm},
  cvline/.style={draw=black, line width=0.5pt},
  cspine/.style={draw=black, line width=1.25pt, line cap=round},
}

\let\label\AMEKernelLabel \makeatletter \let\ltx@label\AMEKernelLabel \makeatother \usepackage[colorlinks=true,allcolors=blue!55!black]{hyperref}

\newcommand{\AME}[2]{\mathrm{AME}(#1,#2)}
\newcommand{\EME}[2]{\mathrm{EME}(#1,#2)}
\newcommand{\Qex}{Q_{\mathrm{ex}}}
\providecommand{\ket}[1]{}
\renewcommand{\ket}[1]{\lvert #1 \rangle}
\providecommand{\bra}[1]{}
\renewcommand{\bra}[1]{\langle #1 \rvert}
\newcommand{\Tr}{\operatorname{Tr}}
\newcommand{\CC}{\mathbb{C}}
\newcommand{\ZZ}{\mathbb{Z}}
\newcommand{\id}{\mathds{1}}
\newcommand{\Hs}{\mathcal{H}}
\newcommand{\cuts}{\mathcal{B}}

\DeclareMathOperator{\SUM}{SUM}

\theoremstyle{plain}

\theoremstyle{definition}

\newcommand\IITM{Department of Physics, Indian Institute of Technology Madras, Chennai 600036, India}
\newcommand\CQUICC{Center for Quantum Information, Communication and Computing, Indian Institute of Technology Madras, Chennai 600036, India}

\begin{document}

\title {Reinforcement Learning Framework for Discovering Maximally Entangled States}

\author{Sambhav Gupta}
\email{sambhavg.physics@gmail.com}
\affiliation{\IITM}
\affiliation{\CQUICC}

\author{Udit Kandpal}
\affiliation{\IITM}
\affiliation{\CQUICC}

\author{Aradhika Paul}
\affiliation{\IITM}

\author{Athreya Shankar}
\affiliation{\IITM}
\affiliation{\CQUICC}

\author{Arul Lakshminarayan}
\affiliation{\IITM}
\affiliation{\CQUICC}

\author{Siddharth Dhomkar}
\email{sdhomkar@physics.iitm.ac.in}
\affiliation{\IITM}
\affiliation{\CQUICC}
\affiliation{London Center for Nanotechnology, University College London, London WC1H0AH, United Kingdom.}  

\begin{abstract}
Absolutely maximally entangled (AME) states exhibit maximal entanglement across every bipartition of a multipartite quantum system. However, establishing their existence and developing methods for their preparation remain challenging for systems with varying numbers of parties and local dimensions. We present a target-free reinforcement learning framework that builds quantum circuits, gate by gate, using a reward based on the number of maximally mixed reduced states of half the parties. With discrete gates we recover known AME states with up to nine parties and known qubit extremal entanglement counts. Importantly, our framework achieves remarkable results for two open multipartite entanglement problems. For eight qutrits, it identifies a state in which 66 of the 70 four-party reductions are maximally mixed. For the open $\AME{8}{4}$ problem, it discovers a state with 68 of the 70 four-party reductions maximally mixed, reaching the maximum attainable within the stabilizer-state class for the chosen register. Another key advantage of our framework is that it inherently yields explicit state-preparation circuits. Thus, this establishes a powerful and general numerical framework for exploring multipartite entanglement and generating explicit state-preparation circuits. 
\end{abstract}

\maketitle

\section{Introduction}
\label{sec:introduction}
 
Absolutely maximally entangled (AME) states represent an extreme form of multipartite entanglement, exhibiting maximal entanglement across all bipartitions of a quantum system. An AME state, for a system of $n$ parties with local dimension $d$, written $\AME{n}{d}$, has maximally mixed reductions on every subset of up to $\lfloor n/2\rfloor$ parties, where $\lfloor x\rfloor$ denotes the largest integer not exceeding $x$.
An AME state of $2k$ parties allows any $k$ parties to teleport an unknown state to the remaining $k$ parties, and serves as a resource state for threshold quantum secret sharing \cite{Helwig2012,HelwigCui2013}. AME states are also closely connected to quantum maximum-distance-separable codes \cite{Scott2004,Raissi2018}, unitary matrices with maximal entangling power \cite{Scott2004,Goyeneche2015}, and perfect tensors for tensor-network constructions \cite{Pastawski2015,Pozsgay2023}.  
Despite their fundamental significance, determining whether AME states exist for arbitrary combinations of the number of parties $n$ and the local dimension $d$ remains a non-trivial problem.
For any fixed $n$, AME states exist when $d$ is sufficiently large \cite{Helwig2013}, whereas for qubits they exist only for $n=2,3,5,6$ \cite{Higuchi2000,Huber2017,Rains1999,Scott2004,RajchelMieldzioc2025}. Many cases are still open, such as $\AME{8}{4}$, while $\AME{7}{d}$ was settled only recently, with existence for every $d\geq3$ \cite{Shi2026}.
 
Known AME states come from a few families of constructions: graph and stabilizer states \cite{Hein2004,Helwig2013}, orthogonal arrays and Latin squares \cite{GoyenecheZyczkowski2014,Goyeneche2015}, and tensor-network decompositions \cite{Pozsgay2023}. Cases outside these families have been approached numerically. The best-known example is $\AME{4}{6}$, for which no pair of orthogonal Latin squares exists \cite{Tarry1900} and no stabilizer state exists \cite{Cha2026,Wojcik2026}. An analytic example, the ``golden-AME state'', was found in 2022 using an iterative Sinkhorn-like algorithm \cite{Rather2022}. By allowing for superposition and entanglement, it provided a quantum solution to the famous classically impossible Euler problem of 36-Officers. Further, it was embedded into an infinite family of inequivalent AME(4,6) states \cite{Rather2023}, and biunimodular vectors and complex Hadamard matrices were used to construct new analytic examples \cite{Rather2024,Gross2025,Bruzda2024}.
Explicit circuits have also been constructed to generate AME(4,6) states \cite{Casas2026}. 
These methods,
whether graph states, combinatorial designs, or the various approaches to AME(4,6), rely on structure specific to the case at hand, and no general scheme covers the whole $(n,d)$ grid. This motivates a general platform that searches for AME states and constructs them, together with explicit preparation circuits, for any $(n,d)$.

Reinforcement learning (RL) has emerged as an approach to quantum-state preparation in which an agent learns to select operations sequentially through reward-based feedback \cite{Sutton2018,BukovMarquardt2026}. It has been used to design quantum-optical experiments producing high-dimensional entangled states \cite{Melnikov2018}, generate representatives of four-qubit entanglement classes \cite{Giordano2022}, prepare target graph states \cite{Giordano2025}, construct disentangling circuits using reduced-state information \cite{Tashev2026}, and discover encoding and fault-tolerant state-preparation circuits for quantum error correction \cite{Olle2024,Zen2025}.  
We formulate AME discovery as a target-free sequential circuit-construction problem. Instead of specifying a desired state, the objective is defined directly by the AME condition on its reduced density matrices. 
An RL agent builds a quantum circuit by selecting gates one at a time, guided by a reward that quantifies entanglement across balanced bipartitions.
We implement this using proximal policy optimization (PPO) \cite{Schulman2017}. When AME states are known not to exist, the objective can instead maximize the number of maximally mixed balanced reductions. The largest achievable count defines the quantum extremal number $\Qex$, and states attaining it are extremal maximally entangled (EME) states \cite{Zhang2025}. A successful search provides both the state and an explicit preparation circuit.
 
Thus, we introduce a common RL framework for constructing AME and EME states across different numbers of parties and local dimensions, without prescribing a target state or a fixed gate sequence. Using a discrete gate formulation, we recover known AME states and reproduce known qubit EME results. For more difficult cases, including $\AME{4}{6}$, we extend the framework to hybrid discrete--continuous circuit search, where the agent determines the gate sequence while continuous optimization refines the phases of the diagonal gates it has selected. This results in further discovery of AME(4,6) states, but importantly along with concrete circuits for their realization. The states presented here are in the class constructed from biunimodular vectors \cite{Rather2024}. We further investigate maximal entanglement in higher-dimensional systems, finding an eight-qutrit state with 66 of its 70 four-party reductions maximally mixed. While it is known that there are no AME(8,3) states, the maximal number of symmetric bipartitions that can simultaneously be maximally mixed is to our knowledge not known, and this result implies a lower-bound. 

For the open $\AME{8}{4}$ case, the agent finds a state with 68 of its 70 four-party reductions maximally mixed, the largest number possible for stabilizer states~\cite{Ball2025}, but no AME state. We report explicit circuits and independently verified output states, without interpreting an unsuccessful finite-budget search as proof of non-existence.
 
The remainder of the paper is organized as follows. Section~\ref{sec:preliminaries} introduces AME and EME states and the relevant entanglement measures. Section~\ref{sec:methodology} presents the RL framework and its discrete and hybrid formulations. Section~\ref{sec:results} reports the discovered states and circuits, including known AME and EME cases and an open existence problem. Appendices~\ref{app:theory}--\ref{app:reproducibility} give the supporting derivations, training configurations, additional circuits, and verification procedures.

\section{Preliminaries}
\label{sec:preliminaries}

\subsection{Multipartite entanglement, AME, and EME}
\label{sec:ame_prelim}

We consider $n$ parties of local dimension $d$, with Hilbert space
$\Hs=(\CC^d)^{\otimes n}$. Let $[n]=\{1,\ldots,n\}$ label the parties. Circuit diagrams use the labels $A_0,\ldots,A_{n-1}$.
For a subset $S\subseteq[n]$, let $|S|$ denote its cardinality
and $\overline S=[n]\setminus S$ its complement, and write
$\rho_S=\Tr_{\overline S}\ket{\psi}\bra{\psi}$
for the reduced state of the subsystem $S$.
A pure state is $k$-uniform, for
$1\leq k\leq\lfloor n/2\rfloor$, if the reduced state of every
$k$-party subsystem is maximally mixed
~\cite{Scott2004,ArnaudCerf2013}:
\begin{equation}
\rho_S=\frac{\id_{d^k}}{d^k}
\qquad\text{for every }S\subseteq[n]\text{ with }|S|=k.
\label{eq:k_uniform}
\end{equation}
An absolutely maximally entangled (AME) state, denoted $\AME{n}{d}$,
is $\lfloor n/2\rfloor$-uniform~\cite{Helwig2012}. Equivalently, it is maximally entangled across every possible bipartition.
To verify that a state is AME, it suffices to check that every
reduced state of $\lfloor n/2\rfloor$ parties is maximally mixed,
since all smaller reductions are then maximally mixed by partial trace.

We denote a bipartition of the parties into complementary
subsystems $S$ and $\overline S$ by $S\mid\overline S$.
A bipartition is called balanced when its two subsystems contain
$\lfloor n/2\rfloor$ and $\lceil n/2\rceil$ parties, respectively.
We use the terms balanced bipartition and balanced
bipartite cut or simply balanced cut interchangeably. Taking $k=\lfloor n/2\rfloor$,
we denote by $\cuts_n$ a set of $k$-party subsets representing each
balanced cut exactly once. For odd $n$, all $k$-party subsets are
included. For even $n$, only one from each pair $S,\overline S$ is
retained, since the reduced states of these complementary subsystems
have identical spectra for a pure global state. The number of nonredundant
balanced cuts is therefore
\begin{equation}
M_n=|\cuts_n|=
\begin{cases}
\displaystyle\binom{n}{(n-1)/2}, & n\ \text{odd},\\[1.5mm]
\displaystyle\frac12\binom{n}{n/2}, & n\ \text{even}.
\end{cases}
\label{eq:balanced_count}
\end{equation}
For $n=4,\ldots,9$, the numbers of distinct balanced cuts are $3,10,10,35,35,126$, respectively.
The search objectives are evaluated over these balanced cuts,
excluding the cut that is maximally mixed by construction
when using a Bell-pair start (Sec.~\ref{sec:operator_state_reduction}).

\subsubsection{Entanglement diagnostics and purity residual}
\label{sec:diagnostics}

For a pure global state, entanglement across a bipartition
$S\mid\overline S$ can be quantified by the von Neumann entropy
$H_{VN}(\rho_S)=-\Tr(\rho_S\log\rho_S)$ of the reduced state.
For a subsystem of $k=|S|\leq\lfloor n/2\rfloor$ parties,
this entropy is at most $k\log d$, with equality if and only
if $\rho_S$ is maximally mixed.

An equivalent criterion for maximal entanglement across a
bipartition is provided by the purity $\Tr\rho_S^2$, which satisfies
$1/d^k\leq\Tr\rho_S^2\leq 1$.
The minimum purity $1/d^k$ is attained if and only if
$\rho_S=\id_{d^k}/d^k$, while purity equal to one corresponds
to a pure reduced state. The related quantity $1-\Tr\rho_S^2$
is called the linear entropy.

To quantify deviations from maximal mixing, we define the
purity residual
\begin{equation}
\Delta_S
=\Tr\!\left[
\left(\rho_S-\frac{\id_{d^k}}{d^k}\right)^2
\right]
=\Tr\rho_S^2-\frac{1}{d^k},
\qquad k=|S|.
\label{eq:purity_gap}
\end{equation}
The second equality follows from $\Tr\rho_S=1$.
The residual is the squared Frobenius distance from the maximally
mixed state, so it is nonnegative and vanishes if and only if
$\rho_S$ is maximally mixed. Consequently, a pure state is AME
if and only if $\Delta_S=0$ for every $S\in\cuts_n$.

Unlike von Neumann entropy, the purity and its residual can be
evaluated without diagonalizing $\rho_S$, making them convenient
for evaluating many candidate circuits during the search.
The construction of the RL reward from these residuals is discussed
in Sec.~\ref{sec:objectives}, while the numerical verification
criterion is given in App.~\ref{app:verification}.

\subsubsection{Quantum extremal number and EME states}
\label{sec:eme_prelim}

An AME state requires every balanced reduction to be maximally
mixed. When no such state exists, a natural question is how many
of these reductions can be maximally mixed simultaneously in a
single pure state. Zhang \emph{et al.} introduced the quantum
extremal number and extremal maximally entangled (EME) states to
study this problem for qubits, noting that their definitions
extend naturally to qudits~\cite{Zhang2025}.
Following their notation, we make the local dimension explicit.
For $1\leq k\leq\lfloor n/2\rfloor$, define
\begin{align}
m_k^{(d)}(\psi)
&=\#\left\{S\subseteq[n]:|S|=k,\;
\rho_S=\frac{\id_{d^k}}{d^k}\right\},
\label{eq:mk_qudit}\\
\Qex^{(d)}(n,k)
&=\max_{\ket{\psi}\in\Hs}m_k^{(d)}(\psi).
\label{eq:qex_general}
\end{align}
where the maximization is over normalized pure states.
Here $m_k^{(d)}(\psi)$ counts the maximally mixed $k$-party
reductions of $\ket{\psi}$, while $\Qex^{(d)}(n,k)$ is the
largest such count attainable for the given $n$, $d$, and $k$.

In this work, we focus on balanced reductions, for which
$k=\lfloor n/2\rfloor$, and abbreviate
$\Qex^{(d)}(n)=\Qex^{(d)}(n,\lfloor n/2\rfloor)$.
A pure state attaining this maximum is called an $\EME{n}{d}$
state. Since there are $\binom{n}{k}$ distinct $k$-party
subsets, $\Qex^{(d)}(n)\leq\binom{n}{k}$, with equality if
and only if an $\AME{n}{d}$ state exists.

The count $m_k^{(d)}(\psi)$ includes all $k$-party reductions,
whereas our search and results use the nonredundant set
$\cuts_n$ of balanced cuts defined above (\ref{eq:balanced_count}).
For $k=\lfloor n/2\rfloor$, let
\begin{equation}
\begin{aligned}
N(\psi)
&=\#\{S\in\cuts_n:\Delta_S=0\},\\
m_{\lfloor n/2\rfloor}^{(d)}(\psi)
&=\begin{cases}
N(\psi), & n\ \text{odd},\\
2N(\psi), & n\ \text{even}.
\end{cases}
\end{aligned}
\label{eq:qex_conversion}
\end{equation}
We report $N(\psi)$ out of $M_n$ nonredundant balanced cuts,
using the full subset count $m_k^{(d)}(\psi)$ when comparing
with published quantum extremal numbers.

For qubits, the following exact extremal values are established
for cases in which AME states do not exist
~\cite{Higuchi2000,Huber2017,Zhang2025}:
\begin{equation}
\Qex^{(2)}(4)=4,\qquad
\Qex^{(2)}(7)=32,\qquad
\Qex^{(2)}(8)=56.
\label{eq:qexknown}
\end{equation}
In our cut convention, these correspond to $2/3$, $32/35$,
and $28/35$ maximally mixed balanced cuts, respectively.
The exact extremal numbers for nine and ten qubits have recently been established in Ref.~\cite{ZhangHanZhang2026Robust}:
\begin{equation}
\Qex^{(2)}(9)=112,\qquad \Qex^{(2)}(10)=200.
\label{eq:qex_bounds}
\end{equation}
A state with $C$ exactly maximally mixed balanced reductions
establishes the lower bound $\Qex^{(d)}(n)\geq C$; a matching
proven upper bound is required to establish EME optimality.

\subsection{Pauli, Clifford, stabilizer, and non-Clifford structures}
\label{sec:stabilizer_prelim}

Let $\ZZ_d=\{0,1,\ldots,d-1\}$ denote the integers modulo
$d$, and let $\omega_d=e^{2\pi i/d}$. The generalized Pauli
operators $X$ and $Z$, the discrete Fourier transform $F$, and
the controlled-addition gate $\SUM$ on two qudits of the same
dimension are defined by
\begin{align}
X\ket{j}&=\ket{j+1\bmod d}, &
Z\ket{j}&=\omega_d^j\ket{j},\nonumber\\
F\ket{j}&=\frac{1}{\sqrt d}\sum_{k=0}^{d-1}
\omega_d^{jk}\ket{k}, &
\SUM\ket{j,k}&=\ket{j,j+k\bmod d}.
\label{eq:weyl_generators}
\end{align}
For $d=2$, $F$ is the Hadamard gate and $\SUM$ is
CNOT. A general d-dimensional phase gate is ~\cite{Farinholt2014, Gottesman1999qudit},
\begin{equation}
S\ket{j}=
\begin{cases}
\omega_d^{j(j-1)/2}\ket{j}, & d\ \mathrm{odd},\\[2pt]
e^{i\pi j^2/d}\ket{j}, & d\ \mathrm{even}.
\end{cases}
\label{eq:clifford_phase}
\end{equation}
For qubits, $S_2=\operatorname{diag}(1,i)$.

On $n$ qudits of dimension $d$, the operators
$W_{\mathbf a,\mathbf b}
=\bigotimes_{i=1}^n X_i^{a_i}Z_i^{b_i}$,
with $\mathbf a,\mathbf b\in\ZZ_d^n$,
together with scalar powers of $\omega_d$ for odd $d$
and of $e^{\pi i/d}$ for even $d$, form the cyclic
Pauli group $\mathcal P_{n,d}$
~\cite{Farinholt2014}.
On one qudit, $X$ and $Z$ satisfy $ZX=\omega_d XZ$.
The Clifford group $\mathcal C_{n,d}$ is the normalizer of
$\mathcal P_{n,d}$ in the unitary group: a unitary $U$ is
Clifford if
$U\mathcal P_{n,d}U^\dagger=\mathcal P_{n,d}$
~\cite{Hostens2005}. The gates $F$, $S$, and $\SUM$, as defined above,
normalize the cyclic Pauli group for every $d$.

In prime dimension $d=p$, the gates $X$, $F$, and
$S$ on individual qudits, together with $\SUM$
on ordered pairs, generate the $n$-qudit Clifford
group up to global phase~\cite{Farinholt2014}.

A pure stabilizer state is the unique common $+1$
eigenstate of a commuting Pauli subgroup whose joint
$+1$ eigenspace is one-dimensional
~\cite{Gottesman1999qudit,Hostens2005}.
Conjugation by a Clifford gate maps the stabilizer
generators to those of the output state. Thus,
Clifford circuits acting on stabilizer inputs
preserve the corresponding family of stabilizer states.

A unitary outside the specified Clifford group is called
non-Clifford. We use the following non-Clifford phase gates
$T_q$ in prime dimensions~\cite{Howard2012}:
\begin{equation}
T_q\ket{j}=e^{i\tau_q(j)}\ket{j},\qquad
\tau_q(j)=
\begin{cases}
\pi j/4, & q=2,\\[2pt]
2\pi j^3/9, & q=3,\\[2pt]
2\pi v_j/q, & q>3,
\end{cases}
\label{eq:t_gate_main}
\end{equation}
where $j\in\{0,\ldots,q-1\}$ and, for prime $q>3$,
$v_j=6^{-1}(j^3-3j^2)\bmod q$, with $6^{-1}$ the
multiplicative inverse of $6$ modulo $q$.
For example, $T_2=\operatorname{diag}(1,e^{i\pi/4})$
and $T_3=\operatorname{diag}(1,\zeta_9,\zeta_9^8)$,
where $\zeta_9=e^{2\pi i/9}$.
The inclusion of non-Clifford gates allows circuits
to access states beyond the stabilizer family.

An important computational advantage of stabilizer
states is that their evolution under Clifford gates
can be efficiently simulated on a classical computer
using finite-field tableau representations over $\mathbb F_p$ for prime-dimensional wires
~\cite{Gottesman1999qudit,Hostens2005}.
For compatible Clifford circuits acting on stabilizer
inputs, we exploit this representation to simulate
the circuit and evaluate its entanglement properties
without explicitly constructing the state vector
or its reduced density matrices.

For more general circuits, we employ state-vector
simulation, which explicitly represents the quantum
state through its $d^n$ complex computational-basis
amplitudes. The storage required for this representation grows exponentially with the number of parties.
The exact stabilizer test and the numerical verification are
described in App.~\ref{app:reproducibility}.

\subsection{Computational representations}
\label{sec:dimension_prelim}
\label{sec:registers}

For a local dimension $d=\prod_{j=1}^{m}q_j$, where each $q_j$ is prime,
a physical party can be represented using $m$ constituent qudits, called \emph{wires}:
\begin{equation}
\mathcal H_i\simeq\CC^d\simeq\bigotimes_{j=1}^{m}\CC^{q_j}.
\end{equation}
The computational-basis identification is
\begin{equation}
\ket{x}_d\longleftrightarrow
\ket{x_1}_{q_1}\otimes\cdots\otimes\ket{x_m}_{q_m},
\label{eq:register}
\end{equation}
where $0\leq x_j<q_j$ and
$x=\sum_{j=1}^{m}x_j\prod_{\ell=j+1}^{m}q_\ell$.
For prime $d$, each party consists of a single wire. For prime-power
dimensions $d=p^m$, each party consists of $m$ wires of dimension $p$.
For example, four- and eight-level parties can be represented by two
and three qubits, respectively, and a nine-level party by two qutrits.
The hybrid six-level circuits are expressed directly in the six-dimensional party basis.

Gates can act on complete physical parties (\emph{party-level gates})
or on their constituent wires (\emph{wire-level gates}). These descriptions
coincide in prime dimensions but generally correspond to different
operations in composite dimensions. For instance, $F_4$ differs from
$F_2\otimes F_2$.

Entanglement is evaluated across bipartitions of complete physical
parties, keeping all wires of each party together. Changes of basis
within each physical party preserve the reduced-state spectra and
therefore the AME and EME conditions. The relationship between cyclic
and constituent-wire Pauli structures is discussed in
App.~\ref{app:pauli_field}.

\section{Methodology}
\label{sec:methodology}

We formulate the discovery of absolutely maximally
entangled (AME) states and the search for extremal
maximally entangled (EME) candidates as a sequential
quantum-circuit construction problem. A reinforcement
learning (RL) agent interacts with an environment
that simulates the evolving quantum state and provides
feedback in the form of a scalar reward. The agent
selects quantum gates one at a time according to a
\emph{policy}, which assigns probabilities to the
available actions based on observations from the
environment. The agent learns this policy to maximize
the expected cumulative reward, which is designed
to favor circuits with more maximally mixed balanced
cuts while also rewarding progress towards maximal
mixing.

The search begins from a prescribed initial state,
either the product state $\ket{0}^{\otimes n}$ or
a state constructed from generalized Bell pairs
(Sec.~\ref{sec:operator_state_reduction}).
Rather than specifying a target state or a fixed
gate sequence, we provide a set of available
quantum gates and their permitted placements,
called the \emph{action space}, from which the
agent constructs a circuit sequentially.
We consider discrete gate sets comprising
Clifford gates and, in selected searches,
non-Clifford gates. We also consider a hybrid
approach in which continuously parameterized
gates provide additional freedom with more compact circuits.

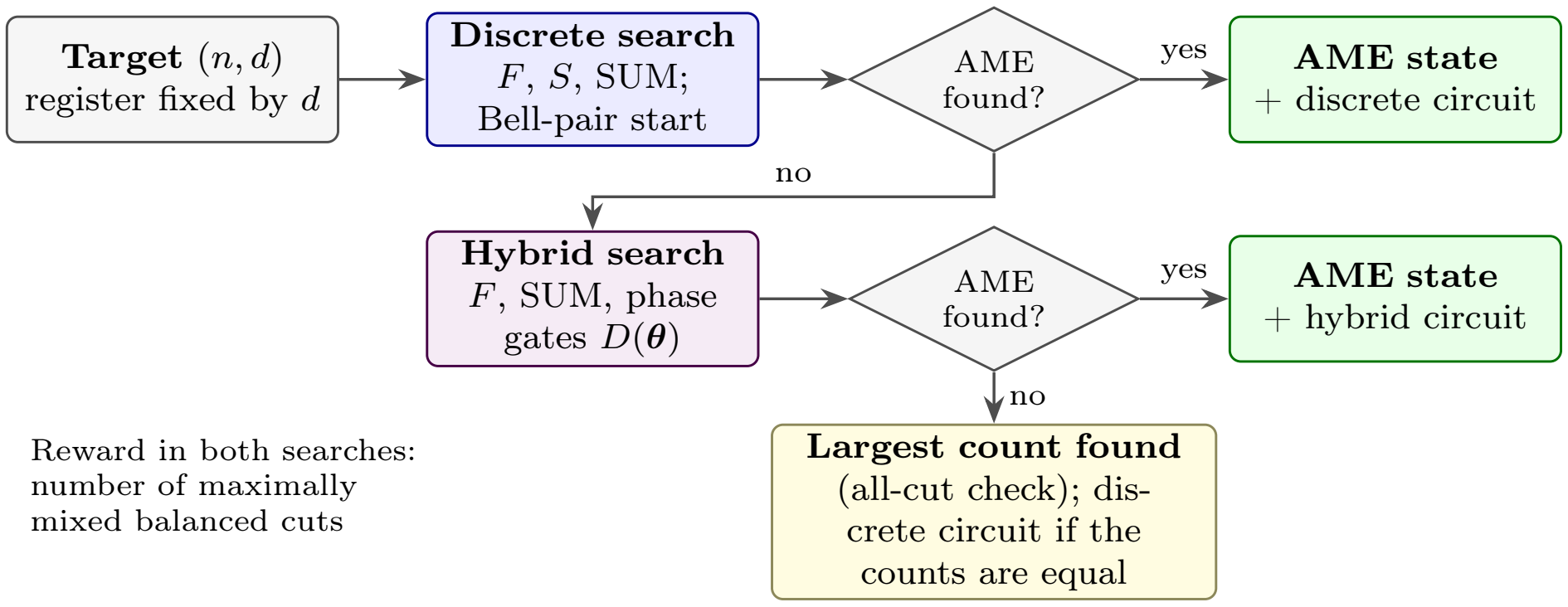
\begin{figure*}[!t]
\centering
\begin{tikzpicture}[font=\footnotesize, >={Stealth[length=2.2mm]},
  base/.style={draw, rounded corners=2.5pt, align=center, text width=25mm, minimum height=10mm, inner sep=2pt, line width=0.55pt},
  spec/.style={base, fill=gray!7, draw=gray!60!black},
  learn/.style={base, fill=blue!8, draw=blue!55!black},
  hyb/.style={base, fill=violet!8, draw=violet!55!black},
  ver/.style={base, fill=green!9, draw=green!45!black},
  fb/.style={base, fill=yellow!14, draw=yellow!45!black, text width=34mm},
  dec/.style={draw=gray!60!black, diamond, aspect=2, align=center, inner sep=0.5pt, fill=gray!8, text width=13mm, font=\scriptsize, line width=0.55pt},
  arr/.style={->, line width=0.65pt, draw=black!70}]
\node[spec] (spec) at (0,0) {\textbf{Target} $(n,d)$\\ register fixed by $d$};
\node[learn] (disc) at (3.35,0) {\textbf{Discrete search}\\ $F$, $S$, $\SUM$; Bell-pair start};
\node[dec] (dec1) at (6.55,0) {AME\\ found?};
\node[ver] (ame1) at (9.75,0) {\textbf{AME state}\\ + discrete circuit};
\node[hyb] (hyb) at (3.35,-1.75) {\textbf{Hybrid search}\\ $F$, $\SUM$, phase gates $D(\boldsymbol\theta)$};
\node[dec] (dec2) at (6.55,-1.75) {AME\\ found?};
\node[ver] (ame2) at (9.75,-1.75) {\textbf{AME state}\\ + hybrid circuit};
\node[fb] (eme) at (6.55,-3.45) {\textbf{Largest count found}\\ (all-cut check); discrete circuit if the counts are equal};
\draw[arr] (spec) -- (disc);
\draw[arr] (disc) -- (dec1);
\draw[arr] (dec1) -- node[above, font=\scriptsize]{yes} (ame1);
\draw[arr] (dec1.south) -- ++(0,-0.35) -| node[pos=0.25, above, font=\scriptsize]{no} (hyb.north);
\draw[arr] (hyb) -- (dec2);
\draw[arr] (dec2) -- node[above, font=\scriptsize]{yes} (ame2);
\draw[arr] (dec2) -- node[right, font=\scriptsize]{no} (eme);
\node[font=\scriptsize, align=left, text width=37mm, anchor=north west] at (-1.25,-2.75) {Reward in both searches:\\ number of maximally mixed balanced cuts};
\end{tikzpicture}

\caption{Circuit search and numerical verification. The agent starts from a fixed initial state, usually Bell pairs, and chooses gates from a discrete set ($F$, $S$, and $\SUM$; $T$ in selected runs). For selected cases, a hybrid search also allows diagonal gates whose phases are optimized continuously. The resulting states are tested on every balanced cut. An AME candidate is reported only after independent numerical verification. For exact Clifford witnesses, the achieved count gives a lower bound on $\Qex$. Counts for other candidates are reported at the numerical tolerance.}
\label{fig:pipeline}
\end{figure*}

We use proximal policy optimization (PPO),
an actor--critic reinforcement-learning algorithm
~\cite{Schulman2017}, to learn the gate-selection
policy. In the hybrid searches, PPO determines
the circuit structure, while L-BFGS, a
quasi-Newton optimization method~\cite{Liu1989},
refines the continuous gate parameters. The overall
framework is illustrated in Fig.~\ref{fig:pipeline}.

\subsection{Sequential circuit discovery}
\label{sec:rl_formulation}

\subsubsection{Initial states}
\label{sec:operator_state_reduction}
\label{sec:operator_state_prelim}

We consider two initializations: the product state
$\ket{0}^{\otimes n}$ and generalized Bell pairs.
For the latter, following the operator--state
mapping, we divide
the parties into subsystems $A$ and $B$ containing
$k=\lfloor n/2\rfloor$ and $n-k$ parties,
respectively. Each party in $A$ is paired with
one of $k$ parties in $B'\subseteq B$, giving
\begin{equation}
\ket{\Phi_{d^k}}_{A:B'}
=\frac{1}{\sqrt{d^k}}
\sum_{\mathbf j\in\ZZ_d^k}
\ket{\mathbf j}_A\ket{\mathbf j}_{B'}.
\label{eq:bell_initial}
\end{equation}
For odd $n$, the remaining party in $B$
is initialized in $\ket{0}$.

For the Bell-pair initialization, the agent
constructs a circuit acting only on $B$, producing
\begin{equation}
\ket{\psi_U}=(I_A\otimes U_B)\ket{\psi_0},
\label{eq:operator_state_mapping}
\end{equation}
where $\ket{\psi_0}$ is the complete initial
state. This preserves
$\rho_A=\id_{d^k}/d^k$, so the $A$ marginal of the balanced cut
$A\mid B$ is maximally mixed by construction.

The gates used to prepare Bell pairs form a fixed initialization; the
agent selects only the subsequent gates. Unrestricted unitary control on
$B$ allows preparation of any pure state with the protected marginal
$\rho_A=\id_{d^k}/d^k$ by unitary equivalence of purifications~\cite{NielsenChuang2010}.

Let $\cuts_n'$ denote the set of balanced cuts included in the entanglement
objective, with $M'=|\cuts_n'|$. For the Bell-pair initialization, the
protected cut $A|B$ is excluded, leaving $M'=M_n-1$. For the product-state
initialization, gates may act on all parties and all $M'=M_n$ cuts are
included. In both cases all $M_n$ cuts are examined during final verification.
For $n=2$, the Bell-pair initialization is already AME and no search is needed.

\subsubsection{Circuit updates and policy learning}

Unlike parameter optimization within a predefined
circuit ansatz, our approach treats the circuit
structure itself as a sequence of decisions.
Each selected gate is appended to the current
circuit, so an episode builds a gate sequence
step by step. An action need not improve the
entanglement properties immediately to be useful;
it may instead enable a later gate to produce
a more entangled state. The agent must
therefore learn useful sequences rather than
simply choosing the gate that produces the
largest immediate improvement.
An episode consists of successive circuit updates from the initial state until a specified search goal is reached or the maximum permitted number of gates is exhausted.

At each step $t$, the agent receives an observation
$o_t$ and selects an action $a_t\in\mathcal A$,
where $\mathcal A$ is the available action space.
Let $\mathcal C_t$ denote the unitary implemented
by the first $t$ selected gates, with
$\mathcal C_0=I$. In the discrete search,
appending the selected gate $U(a_t)$ updates
the circuit and its state according to
\begin{equation}
\mathcal C_{t+1}=U(a_t)\mathcal C_t,
\qquad
\ket{\psi_{t+1}}=\mathcal C_{t+1}\ket{\psi_0}.
\label{eq:rl_state}
\end{equation}
Here $\ket{\psi_0}$ is the initial state. In the hybrid search, the continuous
parameters of the circuit are additionally
refined after appending a gate, as described
in Sec.~\ref{sec:hybrid_action_space}.

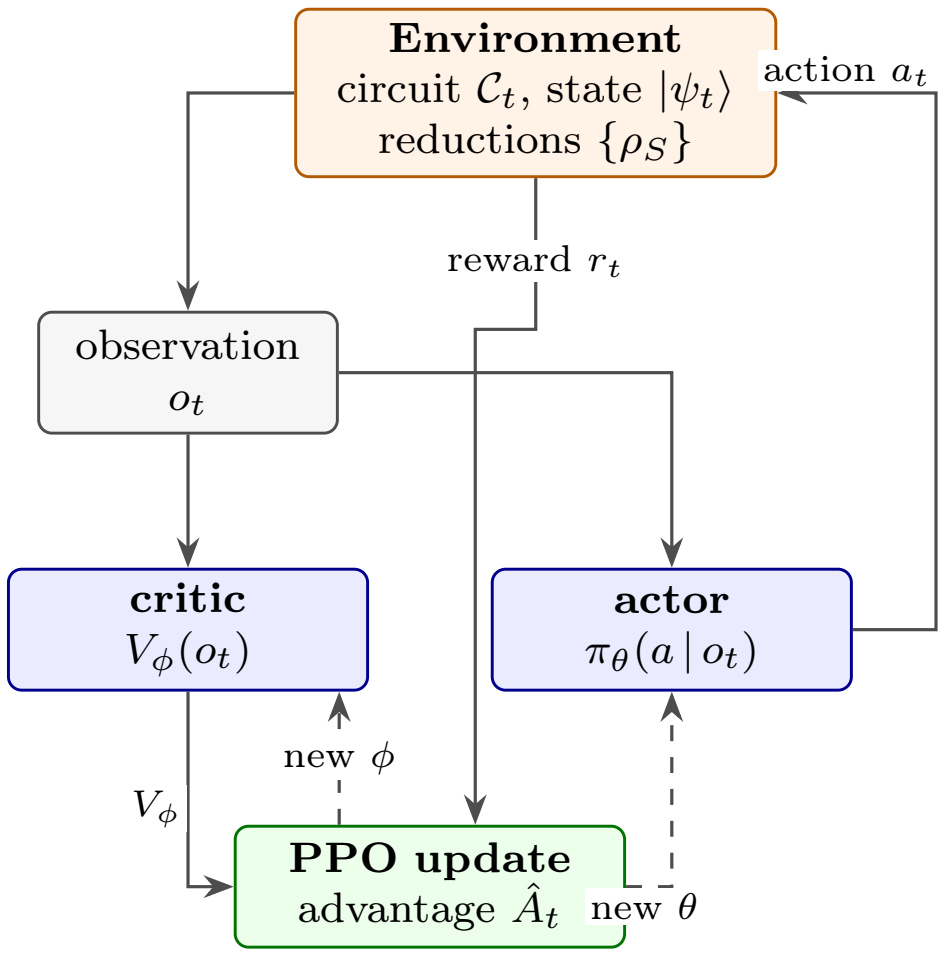
\begin{figure}[!htbp]
\centering
\begin{tikzpicture}[font=\footnotesize, >={Stealth[length=2mm]},
  box/.style={draw, rounded corners=2.5pt, align=center, minimum height=8mm, inner sep=2.5pt, line width=0.55pt},
  env/.style={box, fill=orange!10, draw=orange!70!black, text width=30mm},
  net/.style={box, fill=blue!8, draw=blue!55!black, text width=22mm},
  arr/.style={->, line width=0.6pt, draw=black!70},
  lab/.style={font=\scriptsize, fill=white, inner sep=1pt}]
\node[env] (env) at (0,0) {\textbf{Environment}\\ circuit $\mathcal C_t$, state $\ket{\psi_t}$\\ reductions $\{\rho_S\}$};
\node[box, fill=gray!7, draw=gray!60!black, text width=18mm] (obs) at (-2.3,-1.85) {observation\\ $o_t$};
\node[net] (actor) at (0.9,-3.55) {\textbf{actor}\\ $\pi_\theta(a\,|\,o_t)$};
\node[net] (critic) at (-2.3,-3.55) {\textbf{critic}\\ $V_\phi(o_t)$};
\node[box, fill=green!8, draw=green!45!black, text width=24mm] (ppo) at (-0.7,-5.25) {\textbf{PPO update}\\ advantage $\hat A_t$};
\draw[arr] (env.west) -| (obs.north);
\draw[arr] (obs.south) -- (critic.north);
\draw[arr] (obs.east) -| (actor.north);
\draw[arr] (actor.east) -- ++(0.55,0) |- node[lab, pos=0.78, above]{action $a_t$} (env.east);
\draw[arr] (env.south) -- node[lab, pos=0.55]{reward $r_t$} ++(0,-1.0) -| ([xshift=3mm]ppo.north);
\draw[arr] (critic.south) |- node[lab, pos=0.3, left]{$V_\phi$} (ppo.west);
\draw[arr, dashed] (ppo.east) -| node[lab, pos=0.2, below]{new $\theta$} (actor.south);
\draw[arr, dashed] ([xshift=-6mm]ppo.north) -- node[lab]{new $\phi$} ([xshift=-6mm, yshift=-0.0mm]ppo.north |- critic.south);
\end{tikzpicture}

\caption{PPO actor--critic loop for circuit construction. Given the current observation, the actor selects a gate, the simulator updates the state, and the balanced reductions determine the reward. The critic estimates future reward. PPO uses the resulting advantage estimates to update both networks.}
\label{fig:actorcritic}
\end{figure}

After each action, the environment evaluates
the resulting state and returns a scalar
reward $r_t$, defined in
Sec.~\ref{sec:objectives}. The policy
$\pi_\theta(a_t\mid o_t)$ is trained to
maximize the expected cumulative reward (called return)
rather than only the immediate reward.
The discounted return from step $t$ is
\begin{equation}
G_t=\sum_{j=t}^{T_{\mathrm{end}}-1}
\gamma^{j-t}r_j,
\qquad 0<\gamma<1,
\label{eq:return}
\end{equation}
where $T_{\mathrm{end}}$ denotes the end of
the episode and $\gamma$ is the discount
factor, assigning less weight to rewards
received further in the future. At a gate-limit truncation the
training implementation bootstraps the value estimate, as described
in App.~\ref{app:rl}.

To learn the gate-selection policy, we employ an
actor--critic architecture with policy and value outputs
~\cite{Sutton2018,Schulman2017}.
The \emph{actor} (policy network) represents the
policy $\pi_\theta(a_t\mid o_t)$ and outputs the
probabilities of selecting the available actions
given the current observation. The \emph{critic}
(value network) approximates the value function
$V_\phi(o_t)$, which estimates the expected
discounted cumulative reward under the current
policy. Here, $\theta$ and $\phi$ denote the
trainable parameters of the actor and critic,
respectively.

The critic provides a baseline for estimating
the \emph{advantage} $\hat A_t$, which measures
how favorable an action's outcome is relative
to the expected return. These advantage estimates
guide the updates of the actor, while the critic
is trained to improve its value estimates.
Thus, the actor selects the gates that construct
the circuit, whereas the critic assists in
learning the gate-selection policy.
The network architectures are given in App.~\ref{app:rl}, and the training settings are listed in Tables~\ref{tab:hyper} and~\ref{tab:recorded_ppo}.

\subsection{Action spaces}
\label{sec:action_spaces}
\label{sec:gate_reachability}
\label{sec:gate_operations}

The action space determines the circuits that the agent can construct.
Each action $a=(g,\ell)\in\mathcal A$ specifies a gate family $g$ and the
subsystem indices $\ell$ on which it acts. Gates act either on complete
physical parties or on constituent wires (Sec.~\ref{sec:registers}).
Every elementary gate considered here acts on at most two physical parties.
We consider discrete action spaces consisting of fixed gates and hybrid
action spaces additionally allowing continuously adjustable parameters.

\subsubsection{Discrete action spaces}
\label{sec:discrete_method}

Since stabilizer constructions provide AME states for many systems
~\cite{RajchelMieldzioc2025}, we first consider Clifford gates. To explore
states beyond the stabilizer family, we also consider the non-Clifford
$T$ gate. The corresponding discrete action spaces are
\begin{equation}
\begin{aligned}
\mathcal A_{\rm Cliff}&=\{F_i,S_i,\SUM_{i\rightarrow j}\},\\
\mathcal A_{{\rm Cliff}+T}&=\mathcal A_{\rm Cliff}\cup\{T_i\},
\end{aligned}
\label{eq:discrete_action_sets}
\end{equation}
where $i,j$ denote the allowed subsystem indices, with $i\ne j$.
The gates are defined in Sec.~\ref{sec:stabilizer_prelim}, with $\SUM$
acting on equal-dimensional qudits and $T$ defined for prime dimensions.
Individual configurations may restrict or extend these gate families.

For prime-dimensional qudits, $F_p,S_p$, and $\SUM_p$ generate the
Clifford group up to global phase, with the required connectivity between
qudits (App.~\ref{app:prime_clifford}). Clifford circuits acting on
stabilizer inputs preserve the stabilizer family. Including $T_p$
provides approximate universality when the full Clifford generators and
sufficient controlled-addition couplings are available
~\cite{Borda2026,BrylinskiBrylinski2002}.
For prime-power dimensions $d=p^m$, the same reasoning applies to the
constituent prime-dimensional wires. Our wire-level searches in dimensions
four and eight use qubit gates, while those in dimension nine use qutrit gates.

\label{sec:six_level_actions}
For composite dimensions with coprime factors, additional restrictions
can arise for cyclic party-level Clifford operations. In particular,
$F_6,S_6$, and $\SUM_6$ cannot prepare $\AME{4}{6}$ or $\AME{7}{6}$
from the specified initial states. This restriction follows from
factorization under the Chinese remainder theorem
~\cite{Borda2026} (App.~\ref{app:crt_obstruction}). It does not
exclude other, suitably extended discrete gate sets.

Extending the search beyond Clifford circuits is also motivated by the
existence of AME states not locally equivalent to stabilizer states
~\cite{RamadasLakshminarayan2025}, and by systems such as $(n,d)=(8,4)$,
for which AME states are excluded within the grouped-qubit stabilizer
family~\cite{Ball2025}.

\subsubsection{Hybrid action spaces}
\label{sec:hybrid_action_space}

Although discrete gate sets may provide approximate universality,
synthesizing a desired operation to sufficient accuracy may require long
gate sequences. The maximum permitted number of actions restricts the
accessible circuits, while increasing the circuit length or the number
of available actions makes the search computationally more demanding.
To provide additional freedom within compact circuits, we combine
discrete gate selection with continuous optimization of gate parameters.

For a subset $\mathcal S$ of one or two physical parties, we define a
parameterized diagonal gate
\begin{equation}
D_{\mathcal S}(\boldsymbol\theta)\ket{\mathbf x}
=e^{i\theta_{\mathbf x}}\ket{\mathbf x},\qquad
\mathbf x\in\ZZ_d^{|\mathcal S|}.
\label{eq:diagonal_phase}
\end{equation}
Single-party and two-party diagonal gates have $d$ and $d^2$ phase
entries, respectively, including one physically irrelevant overall
phase for each gate.
The party-level hybrid action space is
\begin{equation}
\mathcal A_{\rm hyb}=\{F_r,\SUM_{r\rightarrow s},D_{\{r\}},D_{\{r,s\}}\},
\label{eq:hybrid_action_set}
\end{equation}
where $r,s$ denote the allowed party indices, with $r\ne s$. The agent
selects the gate family and subsystem indices, while continuous phase
parameters are determined through numerical optimization.

For even $d$, Fourier transforms and arbitrary diagonal gates provide
exact single-party universality~\cite{LopezPastor2021}. Together with
suitable controlled-addition couplings connecting the active parties,
these resources provide exact universality at unrestricted circuit
length~\cite{BrylinskiBrylinski2002}. General diagonal gates can also
break the factorization restriction of cyclic Clifford circuits in
dimensions with coprime factors (App.~\ref{app:diagonal_factorization}).

\paragraph{Continuous phase optimization.}

At each refinement step following gate selection, L-BFGS~\cite{Liu1989},
using a differentiable state-vector simulator, jointly refines the phases
of all parameterized gates in the current circuit, including those selected
at previous steps. We use the summed-residual refinement loss
\begin{equation}
\mathcal L_{\rm sum}(\boldsymbol\theta)
=\sum_{S\in\cuts_n'}\Delta_S(\boldsymbol\theta),
\label{eq:continuous_loss}
\end{equation}
where $\boldsymbol\theta$ collects the adjustable phase parameters of
the current circuit and $\cuts_n'$ is the set of balanced cuts included
in the entanglement objective (Sec.~\ref{sec:operator_state_reduction}).

The loss is nonnegative and vanishes when all included reductions are
maximally mixed. Following refinement, the state is evaluated to determine
the reward received by the agent. Thus, the policy determines the circuit
structure, while continuous optimization refines its parameters. The
refinement loss is distinct from the RL reward. Optimization settings
are described in App.~\ref{app:refine}.

\subsection{Rewards}
\label{sec:objectives}

While the action space determines the circuits that
the agent can construct, the reward specifies the
physical properties of the states that it is
encouraged to realize. Maximizing the entanglement
across the least entangled cut or the mean entanglement
across all balanced cuts need not maximize the number
of maximally mixed reductions when an AME state does
not exist. Conversely, an objective based solely on
the number of maximally mixed cuts provides no feedback
on improvements that do not bring an additional
reduction to maximal mixing. We therefore prioritize
the number of maximally mixed balanced reductions
while providing continuous feedback through their
purity residuals.

Let $\cuts_n'$ denote the set of balanced cuts
included in the entanglement objective and
$M'=|\cuts_n'|$. As discussed in
Sec.~\ref{sec:operator_state_reduction}, the protected
cut $A|B$ is excluded under Bell-pair initialization,
whereas all balanced cuts are included under
product-state initialization.

A reduction is considered numerically maximally
mixed if its purity residual satisfies
$\Delta_S\leq\tau$, where $\tau$ is the numerical
threshold used by the environment, nominally
$10^{-12}$. Let $N'(\psi)$ denote the number of
reductions in $\cuts_n'$ satisfying this criterion.
For $M'>0$, we define the entanglement objective
\begin{equation}
\begin{gathered}
A(\psi)=\frac{N'(\psi)}{M'}
+\frac{w}{M'}\sum_{S\in\cuts_n'}\sigma_S(\psi),\\
\sigma_S(\psi)=
\operatorname{clip}_{[0,1]}\!\left(
\frac{-\log_{10}\max(\Delta_S,10^{-16})}{16}
\right).
\end{gathered}
\label{eq:eme_objective}
\end{equation}
The first term measures the fraction of maximally
mixed reductions, while the second provides a
continuous learning signal even when this number
remains unchanged. The logarithmic score resolves
improvements over several orders of magnitude in
the purity residual, with each tenfold reduction
increasing $\sigma_S$ by $1/16$ until saturation
at the numerical floor.

We choose the weight of the continuous contribution
according to the number of cuts,
\begin{equation}
w=\frac{1}{2\max(M'-1,1)}.
\end{equation}
This ensures that a state with a larger number of
maximally mixed reductions has a higher objective
value, independently of the remaining purity
residuals. The mathematical justification and
alternative entanglement objectives are discussed
in App.~\ref{app:rewards}.

The reward received after selecting action $a_t$
is constructed from the improvement in this objective.
In the positive-improvement formulation, we use
\begin{equation}
r_t=c_r[A(\psi_{t+1})-b_t]_+
-\lambda_{\rm step}
+B\,\mathds{1}_{\rm goal},
\label{eq:log_purity}
\end{equation}
where $[x]_+=\max(x,0)$, $c_r$ is the reward scaling
factor, $\lambda_{\rm step}$ is the step penalty,
and $B$ is the success bonus. In the discrete
peak-reward formulation, $b_t=\max_{0\leq j\leq t}
A(\psi_j)$ is the highest objective value attained
within the episode, so that an improvement is
rewarded only once. The corresponding hybrid
implementation uses $b_t=A(\psi_t)$. Other
reward-shaping schemes are described in
App.~\ref{app:rewards}.

The success bonus is awarded upon reaching the
specified search goal. For AME discovery, the goal
is maximal mixing across all scored cuts, whereas
an EME-targeted search may specify a desired number
of maximally mixed reductions. The step penalty,
when included, and the discounting of future
rewards can favor shorter preparation circuits.

The same objective thus allows the framework to
search for AME states and, when complete maximal
mixing is not attained, for states with as many
maximally mixed balanced reductions as possible.
For searches without a prescribed count target, we report
the largest verified number of maximally mixed cuts
attained within the search budget. All balanced cuts,
including the protected cut, are examined independently
of the training reward during final state verification,
using exact stabilizer ranks where applicable
(App.~\ref{app:exact_ranks}) or the numerical tolerance
$10^{-12}$ (App.~\ref{app:verification}).

\subsection{Observations and policy architecture}
\label{sec:observations}

At each step, the environment tracks the quantum
state and the evolving circuit, while the agent
receives an observation $o_t$ describing their
relevant properties. Rather than supplying the
full state vector, whose dimension grows as $d^n$,
we use features that summarize the entanglement
of the state, the progress of circuit construction,
and, in selected observation modes, the available
actions.

For discrete searches using action-specific
features, the entanglement of each balanced
reduction is represented by its normalized
R\'enyi-2 entropy,
\begin{equation}
\eta_S(\psi_t)
=
\frac{-\ln\Tr(\rho_S^2)}{k\ln d},
\qquad k=\lfloor n/2\rfloor,
\label{eq:normalized_renyi_observation}
\end{equation}
which lies in $[0,1]$ and equals unity for a
maximally mixed reduction. The observation is
given by
\begin{equation}
\begin{aligned}
o_t=\Bigg(
&\{\eta_S(\psi_t)\}_{S\in\cuts_n},
\frac{t}{L},
\frac{N_t}{M_n},
\frac{N_t^{\rm best}}{M_n},\\
&\frac{h_t}{L},
\{f_t(a)\}_{a\in\mathcal A}
\Bigg),
\end{aligned}
\label{eq:observation}
\end{equation}
where $L$ is the learned-gate budget, $N_t$ and
$N_t^{\rm best}$ are the current and episode-best
numbers of maximally mixed balanced cuts,
respectively, and $h_t$ is the number of steps
since the last increase in the best count.
Unlike the reward objective, these entanglement
features include all balanced cuts, including the
protected cut under Bell-pair initialization.

The action-specific feature vector $f_t(a)$
describes the gate family, whether the gate couples
distinct physical parties, whether it repeats
the preceding action, and the entanglement deficits
of the cuts crossed by the gate. We also consider
a \emph{one-step lookahead} mode, in which the
simulator evaluates the immediate consequences
of applying each candidate gate. The corresponding
features describe the changes in the number of
maximally mixed cuts and the mean normalized
R\'enyi-2 entropy. Although the lookahead provides
information about the immediate consequences
of an action, the agent must still learn gate
sequences whose effects may emerge only at
subsequent steps.

For hybrid searches, we additionally consider
a compact observation based on the logarithmic
purity-residual scores of balanced reductions
and individual parties,
\begin{equation}
\begin{aligned}
o_t^{\rm hyb}=\Bigg(
&\{\sigma_S(\psi_t)\}_{S\in\cuts_n},
\{\sigma_{\{i\}}(\psi_t)\}_{i=1}^{n},
\frac{t}{L},\\
&\left\{\frac{c_f(t)}{L}\right\}_{f\in\mathcal F},
\mathbf e(a_{t-1})
\Bigg),
\end{aligned}
\label{eq:hybrid_observation}
\end{equation}
where $\sigma_R$ is the logarithmic purity-residual
score of Eq.~\eqref{eq:eme_objective}, evaluated
using $\Delta_R=\Tr(\rho_R^2)-d^{-|R|}$,
$c_f(t)$ counts the selected gates belonging to
family $f\in\mathcal F$, and $\mathbf e(a_{t-1})$
is the one-hot encoding of the preceding action.

The compact observation avoids the computational cost
of refining every candidate action before selection.
The continuous phase parameters are not supplied
explicitly to the agent; their effects are reflected
in the entanglement features of the refined state. The observations are supplied to the actor and
critic networks. For action-specific observations,
a network with shared weights evaluates the
candidate actions, while compact observations
use a multilayer perceptron. The detailed feature
definitions, neural network architectures, and
PPO training procedure~\cite{Schulman2017} are
described in App.~\ref{app:rl}.

\section{Results and Discussion}
\label{sec:results}

We organize the numerical results around three questions. First, can the reinforcement learning framework recover known AME states across prime and composite local dimensions? Second, when AME states are known not to exist, can the same framework recover extremal maximally entangled (EME) states attaining established quantum extremal numbers ($\Qex$)~\cite{Zhang2025}? These first two questions serve to validate the framework against established theoretical results. Third, can the framework provide constructive lower bounds on quantum extremal numbers that remain unknown? We investigate this question for eight qutrits, where $\AME{8}{3}$ is known not to exist~\cite{Huber2018shadow}, and for eight four-level systems, where the existence of $\AME{8}{4}$ remains open.

For known AME states, we organize the results into three categories of local dimensions: prime, non-prime prime-power, and composite dimensions with distinct prime factors. Within these categories, we investigate the discrete Clifford gate set, its extension with non-Clifford gates, and the hybrid gate set introduced in Sec.~\ref{sec:action_spaces}. For composite dimensions, we further distinguish between wire-level and party-level operations.

Unless otherwise specified, we use the Bell-pair initialization described in Sec.~\ref{sec:operator_state_reduction}. We also investigate AME and EME state discovery from the product-state initialization, with further examples in App.~\ref{app:start_compare}. The objective of Eq.~\eqref{eq:eme_objective} provides a common formulation for both problems.

\begin{figure*}[!tb]
    \centering
    \colorlet{exfill}{rewc!13}
\begin{minipage}[t]{0.49\textwidth}\centering
{\small\textbf{(a) Existing constructions.}}\\[1mm]
\begin{tikzpicture}

\node[font=\scriptsize] at (3.20,0.62) {local dimension $d$};
\node[font=\scriptsize,rotate=90] at (-0.62,-3.20) {parties $n$};

\node[font=\scriptsize] at (0.40,0.2) {2};
\node[font=\scriptsize] at (1.20,0.2) {3};
\node[font=\scriptsize] at (2.00,0.2) {4};
\node[font=\scriptsize] at (2.80,0.2) {5};
\node[font=\scriptsize] at (3.60,0.2) {6};
\node[font=\scriptsize] at (4.40,0.2) {7};
\node[font=\scriptsize] at (5.20,0.2) {8};
\node[font=\scriptsize] at (6.00,0.2) {9};

\node[font=\scriptsize] at (-0.22,-0.40) {2};
\node[font=\scriptsize] at (-0.22,-1.20) {3};
\node[font=\scriptsize] at (-0.22,-2.00) {4};
\node[font=\scriptsize] at (-0.22,-2.80) {5};
\node[font=\scriptsize] at (-0.22,-3.60) {6};
\node[font=\scriptsize] at (-0.22,-4.40) {7};
\node[font=\scriptsize] at (-0.22,-5.20) {8};
\node[font=\scriptsize] at (-0.22,-6.00) {9};

\path[fill=exfill] (0.02,-0.78) rectangle (0.78,-0.02);
\path[fill=exfill] (0.82,-0.78) rectangle (1.58,-0.02);
\path[fill=exfill] (1.62,-0.78) rectangle (2.38,-0.02);
\path[fill=exfill] (2.42,-0.78) rectangle (3.18,-0.02);
\path[fill=exfill] (3.22,-0.78) rectangle (3.98,-0.02);
\path[fill=exfill] (4.02,-0.78) rectangle (4.78,-0.02);
\path[fill=exfill] (4.82,-0.78) rectangle (5.58,-0.02);
\path[fill=exfill] (5.62,-0.78) rectangle (6.38,-0.02);

\path[fill=exfill] (0.02,-1.58) rectangle (0.78,-0.82);
\path[fill=exfill] (0.82,-1.58) rectangle (1.58,-0.82);
\path[fill=exfill] (1.62,-1.58) rectangle (2.38,-0.82);
\path[fill=exfill] (2.42,-1.58) rectangle (3.18,-0.82);
\path[fill=exfill] (3.22,-1.58) rectangle (3.98,-0.82);
\path[fill=exfill] (4.02,-1.58) rectangle (4.78,-0.82);
\path[fill=exfill] (4.82,-1.58) rectangle (5.58,-0.82);
\path[fill=exfill] (5.62,-1.58) rectangle (6.38,-0.82);

\path[fill=exfill] (0.82,-2.38) rectangle (1.58,-1.62);
\path[fill=exfill] (1.62,-2.38) rectangle (2.38,-1.62);
\path[fill=exfill] (2.42,-2.38) rectangle (3.18,-1.62);
\path[fill=exfill] (3.22,-2.38) rectangle (3.98,-1.62);
\path[fill=exfill] (4.02,-2.38) rectangle (4.78,-1.62);
\path[fill=exfill] (4.82,-2.38) rectangle (5.58,-1.62);
\path[fill=exfill] (5.62,-2.38) rectangle (6.38,-1.62);

\path[fill=exfill] (0.02,-3.18) rectangle (0.78,-2.42);
\path[fill=exfill] (0.82,-3.18) rectangle (1.58,-2.42);
\path[fill=exfill] (1.62,-3.18) rectangle (2.38,-2.42);
\path[fill=exfill] (2.42,-3.18) rectangle (3.18,-2.42);
\path[fill=exfill] (3.22,-3.18) rectangle (3.98,-2.42);
\path[fill=exfill] (4.02,-3.18) rectangle (4.78,-2.42);
\path[fill=exfill] (4.82,-3.18) rectangle (5.58,-2.42);
\path[fill=exfill] (5.62,-3.18) rectangle (6.38,-2.42);

\path[fill=exfill] (0.02,-3.98) rectangle (0.78,-3.22);
\path[fill=exfill] (0.82,-3.98) rectangle (1.58,-3.22);
\path[fill=exfill] (1.62,-3.98) rectangle (2.38,-3.22);
\path[fill=exfill] (2.42,-3.98) rectangle (3.18,-3.22);
\path[fill=exfill] (3.22,-3.98) rectangle (3.98,-3.22);
\path[fill=exfill] (4.02,-3.98) rectangle (4.78,-3.22);
\path[fill=exfill] (4.82,-3.98) rectangle (5.58,-3.22);
\path[fill=exfill] (5.62,-3.98) rectangle (6.38,-3.22);

\path[fill=exfill] (0.82,-4.78) rectangle (1.58,-4.02);
\path[fill=exfill] (1.62,-4.78) rectangle (2.38,-4.02);
\path[fill=exfill] (2.42,-4.78) rectangle (3.18,-4.02);
\path[fill=exfill] (3.22,-4.78) rectangle (3.98,-4.02);
\path[fill=exfill] (4.02,-4.78) rectangle (4.78,-4.02);
\path[fill=exfill] (4.82,-4.78) rectangle (5.58,-4.02);
\path[fill=exfill] (5.62,-4.78) rectangle (6.38,-4.02);

\path[fill=exfill] (2.42,-5.58) rectangle (3.18,-4.82);
\path[fill=exfill] (4.02,-5.58) rectangle (4.78,-4.82);
\path[fill=exfill] (4.82,-5.58) rectangle (5.58,-4.82);
\path[fill=exfill] (5.62,-5.58) rectangle (6.38,-4.82);

\path[fill=exfill] (0.82,-6.38) rectangle (1.58,-5.62);
\path[fill=exfill] (1.62,-6.38) rectangle (2.38,-5.62);
\path[fill=exfill] (2.42,-6.38) rectangle (3.18,-5.62);
\path[fill=exfill] (4.02,-6.38) rectangle (4.78,-5.62);
\path[fill=exfill] (4.82,-6.38) rectangle (5.58,-5.62);
\path[fill=exfill] (5.62,-6.38) rectangle (6.38,-5.62);

\path[fill=red!6] (0.02,-2.38) rectangle (0.78,-1.62);
\path[pattern=north east lines, pattern color=tline!75]
      (0.02,-2.38) rectangle (0.78,-1.62);

\path[fill=red!6] (0.02,-4.78) rectangle (0.78,-4.02);
\path[pattern=north east lines, pattern color=tline!75]
      (0.02,-4.78) rectangle (0.78,-4.02);

\path[fill=red!6] (0.02,-5.58) rectangle (0.78,-4.82);
\path[pattern=north east lines, pattern color=tline!75]
      (0.02,-5.58) rectangle (0.78,-4.82);

\path[fill=red!6] (0.82,-5.58) rectangle (1.58,-4.82);
\path[pattern=north east lines, pattern color=tline!75]
      (0.82,-5.58) rectangle (1.58,-4.82);

\path[fill=red!6] (0.02,-6.38) rectangle (0.78,-5.62);
\path[pattern=north east lines, pattern color=tline!75]
      (0.02,-6.38) rectangle (0.78,-5.62);

\path[draw=gray!70, dashed, fill=white]
      (1.62,-5.58) rectangle (2.38,-4.82);

\path[draw=gray!70, dashed, fill=white]
      (3.22,-5.58) rectangle (3.98,-4.82);

\path[fill=exfill] (3.22,-6.38) rectangle (3.98,-5.62);

\fill[orange!90!black] (0.20,-0.20) circle (0.075);
\fill[teal] (0.60,-0.20) circle (0.075);
\fill[orange!90!black] (1.00,-0.20) circle (0.075);
\fill[teal] (1.40,-0.20) circle (0.075);
\fill[orange!90!black] (1.80,-0.20) circle (0.075);
\fill[teal] (2.20,-0.20) circle (0.075);
\fill[orange!90!black] (2.60,-0.20) circle (0.075);
\fill[teal] (3.00,-0.20) circle (0.075);
\fill[orange!90!black] (3.40,-0.20) circle (0.075);
\fill[teal] (3.80,-0.20) circle (0.075);
\fill[orange!90!black] (4.20,-0.20) circle (0.075);
\fill[teal] (4.60,-0.20) circle (0.075);
\fill[orange!90!black] (5.00,-0.20) circle (0.075);
\fill[teal] (5.40,-0.20) circle (0.075);
\fill[orange!90!black] (5.80,-0.20) circle (0.075);
\fill[teal] (6.20,-0.20) circle (0.075);

\fill[orange!90!black] (0.20,-1.00) circle (0.075);
\fill[teal] (0.60,-1.00) circle (0.075);
\fill[orange!90!black] (1.00,-1.00) circle (0.075);
\fill[teal] (1.40,-1.00) circle (0.075);
\fill[orange!90!black] (1.80,-1.00) circle (0.075);
\fill[teal] (2.20,-1.00) circle (0.075);
\fill[orange!90!black] (2.60,-1.00) circle (0.075);
\fill[teal] (3.00,-1.00) circle (0.075);
\fill[orange!90!black] (3.40,-1.00) circle (0.075);
\fill[teal] (3.80,-1.00) circle (0.075);
\fill[orange!90!black] (4.20,-1.00) circle (0.075);
\fill[teal] (4.60,-1.00) circle (0.075);
\fill[orange!90!black] (5.00,-1.00) circle (0.075);
\fill[teal] (5.40,-1.00) circle (0.075);
\fill[orange!90!black] (5.80,-1.00) circle (0.075);
\fill[teal] (6.20,-1.00) circle (0.075);

\fill[teal] (1.40,-1.80) circle (0.075);

\fill[violet] (1.00,-2.20) circle (0.075);
\fill[violet] (1.80,-2.20) circle (0.075);
\fill[magenta!85!black] (2.20,-2.20) circle (0.075);
\fill[violet] (2.60,-2.20) circle (0.075);
\fill[magenta!85!black] (3.00,-2.20) circle (0.075);
\fill[magenta!85!black] (3.80,-2.20) circle (0.075);
\fill[violet] (4.20,-2.20) circle (0.075);
\fill[magenta!85!black] (4.60,-2.20) circle (0.075);
\fill[violet] (5.00,-2.20) circle (0.075);
\fill[magenta!85!black] (5.40,-2.20) circle (0.075);
\fill[violet] (5.80,-2.20) circle (0.075);
\fill[magenta!85!black] (6.20,-2.20) circle (0.075);

\fill[teal] (0.60,-2.60) circle (0.075);
\fill[teal] (1.40,-2.60) circle (0.075);
\fill[teal] (2.20,-2.60) circle (0.075);
\fill[teal] (3.00,-2.60) circle (0.075);
\fill[teal] (3.80,-2.60) circle (0.075);
\fill[teal] (4.60,-2.60) circle (0.075);
\fill[teal] (5.40,-2.60) circle (0.075);
\fill[teal] (6.20,-2.60) circle (0.075);

\fill[teal] (0.60,-3.40) circle (0.075);
\fill[teal] (1.40,-3.40) circle (0.075);
\fill[teal] (2.20,-3.40) circle (0.075);
\fill[teal] (3.00,-3.40) circle (0.075);
\fill[teal] (3.80,-3.40) circle (0.075);
\fill[teal] (4.60,-3.40) circle (0.075);
\fill[teal] (5.40,-3.40) circle (0.075);
\fill[teal] (6.20,-3.40) circle (0.075);

\fill[teal] (1.40,-4.20) circle (0.075);
\node[font=\tiny,text=purple!70!black] at (1.20,-4.40)
{$\blacklozenge$};

\fill[teal] (2.20,-4.20) circle (0.075);
\node[font=\tiny,text=purple!70!black] at (2.00,-4.40)
{$\blacklozenge$};

\fill[teal] (3.00,-4.20) circle (0.075);
\node[font=\tiny,text=purple!70!black] at (2.80,-4.40)
{$\blacklozenge$};

\node[font=\tiny,text=purple!70!black] at (3.60,-4.40)
{$\blacklozenge$};

\fill[teal] (4.60,-4.20) circle (0.075);
\node[font=\tiny,text=purple!70!black] at (4.40,-4.40)
{$\blacklozenge$};

\fill[teal] (5.40,-4.20) circle (0.075);
\node[font=\tiny,text=purple!70!black] at (5.20,-4.40)
{$\blacklozenge$};

\fill[teal] (6.20,-4.20) circle (0.075);
\node[font=\tiny,text=purple!70!black] at (6.00,-4.40)
{$\blacklozenge$};

\fill[teal] (3.00,-5.00) circle (0.075);
\fill[teal] (4.60,-5.00) circle (0.075);
\fill[teal] (5.40,-5.00) circle (0.075);
\fill[teal] (6.20,-5.00) circle (0.075);

\fill[teal] (1.40,-5.80) circle (0.075);
\fill[teal] (2.20,-5.80) circle (0.075);
\fill[teal] (3.00,-5.80) circle (0.075);
\fill[teal] (4.60,-5.80) circle (0.075);
\fill[teal] (5.40,-5.80) circle (0.075);
\fill[teal] (6.20,-5.80) circle (0.075);

\node[font=\small,text=yellow!60!orange]
at (3.60,-2.00) {$\bigstar$};

\node[anchor=west,font=\scriptsize,text width=6.6cm,align=left,inner sep=1pt]
at (0.25,-6.90)
{Bell/GHZ states, $n\,{\le}\,3$};
\fill[orange!90!black] (0.05,-6.90) circle (0.075);

\node[anchor=west,font=\scriptsize,text width=6.6cm,align=left,inner sep=1pt]
at (0.25,-7.37)
{Graph states / stabilizer formalism
\cite{Helwig2013,HelwigCui2013,CerveraLierta2019}};
\fill[teal] (0.05,-7.37) circle (0.075);

\node[anchor=west,font=\scriptsize,text width=6.6cm,align=left,inner sep=1pt]
at (0.25,-7.84)
{OLS/OA/MDS codes; minimal support for four parties, blocked at $d{=}6$
\cite{Scott2004,GoyenecheZyczkowski2014,Goyeneche2015}};
\fill[violet] (0.05,-7.84) circle (0.075);

\node[anchor=west,font=\scriptsize,text width=6.6cm,align=left,inner sep=1pt]
at (0.25,-8.31)
{Families of 2-unitary matrices
\cite{Bistron2024,Bruzda2024}}; \fill[magenta!85!black] (0.05,-8.31) circle (0.075);

\node[anchor=west,font=\scriptsize,text width=6.6cm,align=left,inner sep=1pt]
at (0.25,-8.78)
{Golden $\AME{4}{6}$ \cite{Rather2022};
further constructions \cite{Rather2024,Casas2026}};
\node[font=\small,text=yellow!60!orange]
at (0.05,-8.78) {$\bigstar$};

\node[anchor=west,font=\scriptsize,text width=6.6cm,align=left,inner sep=1pt]
at (0.25,-9.25)
{Seven parties, all $d\,{\ge}\,3$ (2026) \cite{Shi2026}};
\node[font=\tiny,text=purple!70!black]
at (0.05,-9.25) {$\blacklozenge$};

\node[anchor=west,font=\scriptsize,text width=6.6cm,align=left,inner sep=1pt]
at (0.25,-9.72)
{No AME: impossibility proofs
\cite{Higuchi2000,Huber2017,Rains1999,Scott2004,Huber2018shadow}};
\path[pattern=north east lines,pattern color=tline!75]
(-0.1,-9.72-0.12) rectangle (0.2,-9.72+0.12);

\node[anchor=west,font=\scriptsize,text width=6.6cm,align=left,inner sep=1pt]
at (0.25,-10.19)
{Open};
\draw[gray!70,dashed]
(-0.1,-10.19-0.12) rectangle (0.2,-10.19+0.12);

\end{tikzpicture}
\end{minipage}
\hfill
\begin{minipage}[t]{0.49\textwidth}\centering
{\small\textbf{(b) This work.}}\\[1mm]

\begin{tikzpicture}

\colorlet{Dfill}{clline!20}\colorlet{exfill}{rewc!13}
\colorlet{Cfill}{dline!30}
\colorlet{EMEpattern}{clline!75}

\node[font=\scriptsize] at (3.20,0.62) {local dimension $d$};
\node[font=\scriptsize,rotate=90] at (-0.62,-3.20) {parties $n$};

\node[font=\scriptsize] at (0.40,0.2) {2};
\node[font=\scriptsize] at (1.20,0.2) {3};
\node[font=\scriptsize] at (2.00,0.2) {4};
\node[font=\scriptsize] at (2.80,0.2) {5};
\node[font=\scriptsize] at (3.60,0.2) {6};
\node[font=\scriptsize] at (4.40,0.2) {7};
\node[font=\scriptsize] at (5.20,0.2) {8};
\node[font=\scriptsize] at (6.00,0.2) {9};

\node[font=\scriptsize] at (-0.22,-0.40) {2};
\node[font=\scriptsize] at (-0.22,-1.20) {3};
\node[font=\scriptsize] at (-0.22,-2.00) {4};
\node[font=\scriptsize] at (-0.22,-2.80) {5};
\node[font=\scriptsize] at (-0.22,-3.60) {6};
\node[font=\scriptsize] at (-0.22,-4.40) {7};
\node[font=\scriptsize] at (-0.22,-5.20) {8};
\node[font=\scriptsize] at (-0.22,-6.00) {9};

\path[fill=gray!5] (0.02,-0.78) rectangle (0.78,-0.02);
\path[fill=gray!5] (0.82,-0.78) rectangle (1.58,-0.02);
\path[fill=gray!5] (1.62,-0.78) rectangle (2.38,-0.02);
\path[fill=gray!5] (2.42,-0.78) rectangle (3.18,-0.02);
\path[fill=gray!5] (3.22,-0.78) rectangle (3.98,-0.02);
\path[fill=gray!5] (4.02,-0.78) rectangle (4.78,-0.02);
\path[fill=gray!5] (4.82,-0.78) rectangle (5.58,-0.02);
\path[fill=gray!5] (5.62,-0.78) rectangle (6.38,-0.02);

\path[fill=gray!5] (0.02,-1.58) rectangle (0.78,-0.82);
\path[fill=gray!5] (0.82,-1.58) rectangle (1.58,-0.82);
\path[fill=gray!5] (1.62,-1.58) rectangle (2.38,-0.82);
\path[fill=gray!5] (2.42,-1.58) rectangle (3.18,-0.82);
\path[fill=gray!5] (3.22,-1.58) rectangle (3.98,-0.82);
\path[fill=gray!5] (4.02,-1.58) rectangle (4.78,-0.82);
\path[fill=gray!5] (4.82,-1.58) rectangle (5.58,-0.82);
\path[fill=gray!5] (5.62,-1.58) rectangle (6.38,-0.82);

\path[fill=gray!5] (0.02,-2.38) rectangle (0.78,-1.62);
\path[fill=gray!5] (0.82,-2.38) rectangle (1.58,-1.62);
\path[fill=gray!5] (1.62,-2.38) rectangle (2.38,-1.62);
\path[fill=gray!5] (2.42,-2.38) rectangle (3.18,-1.62);
\path[fill=gray!5] (3.22,-2.38) rectangle (3.98,-1.62);
\path[fill=gray!5] (4.02,-2.38) rectangle (4.78,-1.62);
\path[fill=gray!5] (4.82,-2.38) rectangle (5.58,-1.62);
\path[fill=gray!5] (5.62,-2.38) rectangle (6.38,-1.62);

\path[fill=gray!5] (0.02,-3.18) rectangle (0.78,-2.42);
\path[fill=gray!5] (0.82,-3.18) rectangle (1.58,-2.42);
\path[fill=gray!5] (1.62,-3.18) rectangle (2.38,-2.42);
\path[fill=gray!5] (2.42,-3.18) rectangle (3.18,-2.42);
\path[fill=gray!5] (3.22,-3.18) rectangle (3.98,-2.42);
\path[fill=gray!5] (4.02,-3.18) rectangle (4.78,-2.42);
\path[fill=gray!5] (4.82,-3.18) rectangle (5.58,-2.42);
\path[fill=gray!5] (5.62,-3.18) rectangle (6.38,-2.42);

\path[fill=gray!5] (0.02,-3.98) rectangle (0.78,-3.22);
\path[fill=gray!5] (0.82,-3.98) rectangle (1.58,-3.22);
\path[fill=gray!5] (1.62,-3.98) rectangle (2.38,-3.22);
\path[fill=gray!5] (2.42,-3.98) rectangle (3.18,-3.22);
\path[fill=gray!5] (3.22,-3.98) rectangle (3.98,-3.22);
\path[fill=gray!5] (4.02,-3.98) rectangle (4.78,-3.22);
\path[fill=gray!5] (4.82,-3.98) rectangle (5.58,-3.22);
\path[fill=gray!5] (5.62,-3.98) rectangle (6.38,-3.22);

\path[fill=gray!5] (0.02,-4.78) rectangle (0.78,-4.02);
\path[fill=gray!5] (0.82,-4.78) rectangle (1.58,-4.02);
\path[fill=gray!5] (1.62,-4.78) rectangle (2.38,-4.02);
\path[fill=gray!5] (2.42,-4.78) rectangle (3.18,-4.02);
\path[fill=gray!5] (3.22,-4.78) rectangle (3.98,-4.02);
\path[fill=gray!5] (4.02,-4.78) rectangle (4.78,-4.02);
\path[fill=gray!5] (4.82,-4.78) rectangle (5.58,-4.02);
\path[fill=gray!5] (5.62,-4.78) rectangle (6.38,-4.02);

\path[fill=gray!5] (0.02,-5.58) rectangle (0.78,-4.82);
\path[fill=gray!5] (0.82,-5.58) rectangle (1.58,-4.82);
\path[fill=gray!5] (1.62,-5.58) rectangle (2.38,-4.82);
\path[fill=gray!5] (2.42,-5.58) rectangle (3.18,-4.82);
\path[fill=gray!5] (3.22,-5.58) rectangle (3.98,-4.82);
\path[fill=gray!5] (4.02,-5.58) rectangle (4.78,-4.82);
\path[fill=gray!5] (4.82,-5.58) rectangle (5.58,-4.82);
\path[fill=gray!5] (5.62,-5.58) rectangle (6.38,-4.82);

\path[fill=gray!5] (0.02,-6.38) rectangle (0.78,-5.62);
\path[fill=gray!5] (0.82,-6.38) rectangle (1.58,-5.62);
\path[fill=gray!5] (1.62,-6.38) rectangle (2.38,-5.62);
\path[fill=gray!5] (2.42,-6.38) rectangle (3.18,-5.62);
\path[fill=gray!5] (3.22,-6.38) rectangle (3.98,-5.62);
\path[fill=gray!5] (4.02,-6.38) rectangle (4.78,-5.62);
\path[fill=gray!5] (4.82,-6.38) rectangle (5.58,-5.62);
\path[fill=gray!5] (5.62,-6.38) rectangle (6.38,-5.62);

\path[fill=Dfill] (0.02,-0.78) rectangle (0.78,-0.02);
\path[fill=Dfill] (0.82,-0.78) rectangle (1.58,-0.02);
\path[fill=Dfill] (1.62,-0.78) rectangle (2.38,-0.02);
\path[fill=Dfill] (2.42,-0.78) rectangle (3.18,-0.02);
\path[fill=Dfill] (3.22,-0.78) rectangle (3.98,-0.02);
\path[fill=Dfill] (4.02,-0.78) rectangle (4.78,-0.02);
\path[fill=Dfill] (4.82,-0.78) rectangle (5.58,-0.02);
\path[fill=Dfill] (5.62,-0.78) rectangle (6.38,-0.02);

\path[fill=Dfill] (0.02,-1.58) rectangle (0.78,-0.82);
\path[fill=Dfill] (0.82,-1.58) rectangle (1.58,-0.82);
\path[fill=Dfill] (1.62,-1.58) rectangle (2.38,-0.82);
\path[fill=Dfill] (2.42,-1.58) rectangle (3.18,-0.82);
\path[fill=Dfill] (3.22,-1.58) rectangle (3.98,-0.82);
\path[fill=Dfill] (4.02,-1.58) rectangle (4.78,-0.82);
\path[fill=Dfill] (4.82,-1.58) rectangle (5.58,-0.82);
\path[fill=Dfill] (5.62,-1.58) rectangle (6.38,-0.82);

\path[fill=Dfill] (0.82,-2.38) rectangle (1.58,-1.62);

\path[fill=Dfill] (1.62,-2.38) rectangle (2.38,-1.62);

\path[fill=Dfill] (2.42,-2.38) rectangle (3.18,-1.62);

\path[fill=Cfill] (3.22,-2.38) rectangle (3.98,-1.62);

\path[fill=Dfill] (4.02,-2.38) rectangle (4.78,-1.62);

\path[fill=Dfill] (4.82,-2.38) rectangle (5.58,-1.62);

\path[fill=Dfill] (5.62,-2.38) rectangle (6.38,-1.62);

\path[fill=Dfill] (0.02,-3.18) rectangle (0.78,-2.42);
\path[fill=Dfill] (0.82,-3.18) rectangle (1.58,-2.42);
\path[fill=Dfill] (1.62,-3.18) rectangle (2.38,-2.42);
\path[fill=Dfill] (2.42,-3.18) rectangle (3.18,-2.42);

\path[fill=Dfill] (3.22,-3.18) rectangle (3.98,-2.42);
\path[fill=Dfill] (4.02,-3.18) rectangle (4.78,-2.42);
\path[fill=Dfill] (4.82,-3.18) rectangle (5.58,-2.42); \path[fill=Dfill] (5.62,-3.18) rectangle (6.38,-2.42);

\path[fill=Dfill] (0.02,-3.98) rectangle (0.78,-3.22);
\path[fill=Dfill] (0.82,-3.98) rectangle (1.58,-3.22);
\path[fill=Dfill] (1.62,-3.98) rectangle (2.38,-3.22);
\path[fill=Dfill] (2.42,-3.98) rectangle (3.18,-3.22);

\path[fill=Dfill] (0.82,-4.78) rectangle (1.58,-4.02);
\path[fill=Dfill] (1.62,-4.78) rectangle (2.38,-4.02);
\path[fill=Dfill] (2.42,-4.78) rectangle (3.18,-4.02);
\path[fill=Dfill] (2.42,-5.58) rectangle (3.18,-4.82);
\path[fill=Dfill] (0.82,-6.38) rectangle (1.58,-5.62); \path[fill=Dfill] (1.62,-6.38) rectangle (2.38,-5.62); \path[fill=Dfill] (2.42,-6.38) rectangle (3.18,-5.62);

\path[fill=Dfill]
(0.02,-2.38) rectangle (0.78,-1.62);

\path[
    pattern=north east lines,
    pattern color=EMEpattern
]
(0.02,-2.38) rectangle (0.78,-1.62);

\node[
    font=\scriptsize,
    text=black,
    fill=white, fill opacity=0.92, text opacity=1,
    rounded corners=1pt,
    inner sep=0.8pt
]
at (0.40,-2.00)
{$\frac{4}{6}$};

\path[fill=Dfill]
(0.02,-4.78) rectangle (0.78,-4.02);

\path[
    pattern=north east lines,
    pattern color=EMEpattern
]
(0.02,-4.78) rectangle (0.78,-4.02);

\node[
    font=\scriptsize,
    text=black,
    fill=white, fill opacity=0.92, text opacity=1,
    rounded corners=1pt,
    inner sep=0.8pt
]
at (0.40,-4.40)
{$\frac{32}{35}$};

\path[fill=Dfill]
(0.02,-5.58) rectangle (0.78,-4.82);

\path[
    pattern=north east lines,
    pattern color=EMEpattern
]
(0.02,-5.58) rectangle (0.78,-4.82);

\node[
    font=\scriptsize,
    text=black,
    fill=white, fill opacity=0.92, text opacity=1,
    rounded corners=1pt,
    inner sep=0.8pt
]
at (0.40,-5.20)
{$\frac{56}{70}$};

\path[fill=Dfill]
(0.82,-5.58) rectangle (1.58,-4.82);

\path[
    pattern=north east lines,
    pattern color=EMEpattern
]
(0.82,-5.58) rectangle (1.58,-4.82);

\node[
    font=\scriptsize,
    text=black,
    fill=white, fill opacity=0.92, text opacity=1,
    rounded corners=1pt,
    inner sep=0.8pt
]
at (1.20,-5.20)
{$\frac{66}{70}$};

\path[fill=Dfill]
(0.02,-6.38) rectangle (0.78,-5.62);

\path[
    pattern=north east lines,
    pattern color=EMEpattern
]
(0.02,-6.38) rectangle (0.78,-5.62);

\node[
    font=\tiny,
    text=black,
    fill=white, fill opacity=0.93, text opacity=1,
    rounded corners=1pt,
    inner sep=0.5pt
]
at (0.40,-6.00)
{$\frac{112}{126}$};

\path[fill=Dfill, draw=gray!75, dashed, line width=0.45pt]
(1.62,-5.58) rectangle (2.38,-4.82);

\node[font=\tiny, text=black, inner sep=0pt]
at (2.00,-5.06) {$\frac{68}{70}$};
\node[font=\fontsize{4.5}{5}\selectfont, text=black, inner sep=0pt]
at (2.00,-5.41) {\textit{Open}};

\node[
    anchor=west,
    font=\scriptsize,
    text width=6.6cm,
    inner sep=1pt
]
at (0.25,-6.90)
{Discrete gate set (D); AME verified};

\fill[Dfill]
(-0.1,-6.90-0.12) rectangle (0.2,-6.90+0.12);

\node[
    anchor=west,
    font=\scriptsize,
    text width=6.6cm,
    inner sep=1pt
]
at (0.25,-7.37)
{Hybrid gate set (H); AME verified};

\fill[Cfill]
(-0.1,-7.37-0.12) rectangle (0.2,-7.37+0.12);

\node[
    anchor=west,
    font=\scriptsize,
    text width=6.6cm,
    inner sep=1pt
]
at (0.25,-7.84)
{AME excluded; maximal cuts found / total};

\path[fill=Dfill]
(-0.1,-7.84-0.12) rectangle (0.2,-7.84+0.12);

\path[
    pattern=north east lines,
    pattern color=EMEpattern
]
(-0.1,-7.84-0.12) rectangle (0.2,-7.84+0.12);

\node[
    anchor=west,
    font=\scriptsize,
    text width=6.6cm,
    inner sep=1pt
]
at (0.25,-8.31)
{Open AME case; discrete RL, finite-budget count};

\path[fill=Dfill, draw=gray!75, dashed, line width=0.4pt]
(-0.1,-8.31-0.12) rectangle (0.2,-8.31+0.12);

\end{tikzpicture}
\end{minipage}

    \caption{\label{fig:landscape}AME existence and the cases studied here. (a) Known existence, nonexistence, and open cases, based on Refs.~\cite{RajchelMieldzioc2025,HuberWyderkaTable,Shi2026}. An explicit construction establishes existence for $(9,6)$~\cite{Kitamura96,PandyaFamilies}. Markers indicate known construction families; they do not imply that every family covers every allowed case. (b) Results of this work. Colors distinguish the gate sets used to obtain AME states. Hatched cells are cases in which AME states are excluded; their labels give the largest verified number of maximally mixed $\lfloor n/2\rfloor$-party reductions attained, using the full subset count of Eq.~\eqref{eq:mk_qudit}. The dashed cell $(8,4)$ is an open AME case; its label is an achieved count, not an upper bound. The cases $(4,2)$, $(7,2)$, $(8,2)$, and $(9,2)$ attain known $\Qex$ values~\cite{Zhang2025,ZhangHanZhang2026Robust}. The survey uses the Bell-pair initialization, which already prepares an AME state for $n=2$.}
\end{figure*}
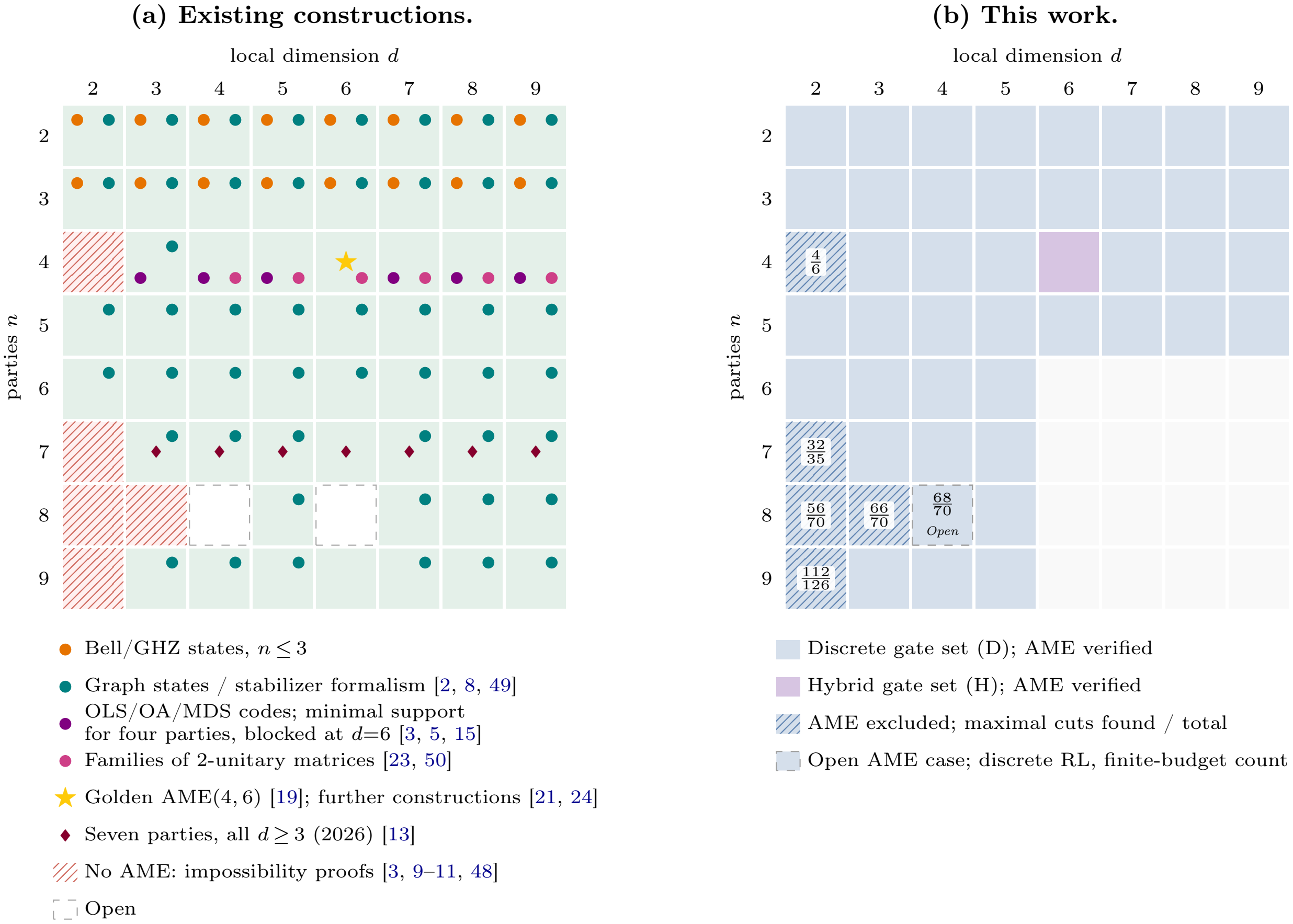

A balanced reduction is considered maximally mixed to numerical precision when $\Delta_S\leq10^{-12}$. A numerical AME state satisfies this criterion on every balanced cut. Verification procedures are given in App.~\ref{app:verification}. Circuit lengths are reported as $L_{\rm init}+L_{\rm learned}$, counting the initialization and learned gates, respectively. Figure~\ref{fig:landscape}(b) summarizes the cases investigated and the results obtained by the RL framework. Table~\ref{tab:master} summarizes representative results discussed in this paper; additional circuits and state representations are given in App.~\ref{app:toolbox}.

\begin{table*}[!t]
\caption{\label{tab:master}Reported states and circuits, from the Bell-pair start. Set: C, Clifford gates; C$+T$, Clifford gates extended by $T$; H, hybrid gates. Level: P, party-level; W, wire-level. For prime dimensions the two coincide. Gates: fixed prelude\,+\,learned gates. $\#\theta$: phase parameters. Support: nonzero amplitudes out of $d^n$. Cuts: maximally mixed balanced cuts out of $M_n$ (for even $n$ the number of maximally mixed $n/2$-party reductions is twice this number, Eq.~\eqref{eq:mk_qudit}); for the cases without AME states the corresponding full-subset count gives a lower bound on $\Qex$ for an exact witness (Sec.~\ref{sec:eme}). Lit.: AME state known to exist (\checkmark), excluded ($\times$), or open (\textit{open}). The listed circuits are representative retained results; a dash indicates an unreported quantity.}

\centering\scriptsize\setlength{\tabcolsep}{5pt}\renewcommand{\arraystretch}{0.93}
\begin{tabular}{@{}l c c c r r r l@{}}
\toprule
case & Lit. & set & level & gates & $\#\theta$ & support & cuts\\
\midrule
$\AME{4}{3}$ & \checkmark & C & P & 4+2 & 0 & 9/81 & 3/3\\
$\AME{4}{3}$ & \checkmark & C$+T$ & P & 4+2 & 0 & -- & 3/3\\
$\AME{4}{4}$ & \checkmark & C & W & 8+4 & 0 & 16/256 & 3/3\\
$\AME{4}{4}$ & \checkmark & C$+T$ & W & 8+25 & 0 & 64/256 & 3/3\\
$\AME{4}{4}$ & \checkmark & C$+T$ & W & 8+4 & 0 & 16/256 & 3/3\\
$\AME{4}{4}$ & \checkmark & H & P & 4+10 & -- & -- & 3/3\\
$\AME{4}{5}$ & \checkmark & C & P & 4+2 & 0 & 25/625 & 3/3\\
$\AME{4}{6}$ & \checkmark & H & P & 4+5 & 36 & 1\,296/1\,296 & 3/3\\
$\AME{4}{6}$ & \checkmark & H & P & 4+5 & 36 & 216/1296 & 3/3\\
$\AME{4}{7}$ & \checkmark & C & P & 4+2 & 0 & 49/2401 & 3/3\\
$\AME{4}{8}$ & \checkmark & C & W & 12+6 & 0 & 64/4\,096 & 3/3\\
$\AME{4}{8}$ & \checkmark & H & P & 4+8 & -- & -- & 3/3\\
$\AME{4}{9}$ & \checkmark & C & W & 8+12 & 0 & 81/6561 & 3/3\\
$\AME{5}{2}$ & \checkmark & C & P & 4+4 & 0 & 8/32 & 10/10\\
$\AME{5}{3}$ & \checkmark & C & P & 4+4 & 0 & 27/243 & 10/10\\
$\AME{5}{4}$ & \checkmark & C & W & 8+32 & 0 & 64/1024 & 10/10\\
$\AME{5}{4}$ & \checkmark & H & P & 4+12 & -- & -- & 10/10\\
$\AME{5}{6}$ & \checkmark & C & P & 4+12 & 0 & -- & 10/10\\
$\AME{5}{8}$ & \checkmark & C & W & 12+40 & 0 & 1024/32\,768 & 10/10\\
$\AME{5}{9}$ & \checkmark & C & W & 8+18 & 0 & 243/59\,049 & 10/10\\
$\AME{6}{2}$ & \checkmark & C & P & 6+7 & 0 & 32/64 & 10/10\\
$\AME{6}{2}$ & \checkmark & C$+T$ & P & 6+7 & 0 & -- & 10/10\\
$\AME{6}{2}$ & \checkmark & H & P & 6+16 & -- & -- & 10/10\\
$\AME{6}{4}$ & \checkmark & C & W & 12+156 & 0 & -- & 10/10\\
$\AME{6}{5}$ & \checkmark & C & P & 6+5 & 0 & 125/15\,625 & 10/10\\
$\AME{7}{4}$ & \checkmark & C & W & 12+86 & 0 & -- & 35/35\\
$\AME{7}{5}$ & \checkmark & C & P & 6+8 & 0 & 625/78\,125 & 35/35\\
$\AME{8}{5}$ & \checkmark & C & P & 8+81 & 0 & 390\,625/390\,625 & 35/35\\
$\AME{9}{3}$ & \checkmark & C & P & 8+141 & 0 & 19\,683/19\,683 & 126/126\\
$\AME{9}{4}$ & \checkmark & C & W & 16+339 & 0 & 262\,144/262\,144 & 126/126\\
$\AME{9}{5}$ & \checkmark & C & P & 8+31 & 0 & 390\,625/1\,953\,125 & 126/126\\
\midrule
$(4,2)$ & $\times$ & C & P & 4+0 & 0 & 4/16 & 2/3\\
$(7,2)$ & $\times$ & C & P & 6+7 & 0 & 16/128 & 32/35\\
$(8,2)$ & $\times$ & C & P & 8+6 & 0 & 16/256 & 28/35\\
$(9,2)$ & $\times$ & C & P & 8+11 & 0 & 64/512 & 112/126\\
$(8,3)$ & $\times$ & C & P & 8+9 & 0 & 243/6\,561 & 33/35\\
\midrule
$(8,4)$ & \textit{open} & C & W & 16+33 & 0 & 2\,048/65\,536 & 34/35\\
\bottomrule\end{tabular}\end{table*}

\subsection{Known AME states}
\label{sec:validation}

We first investigate whether the framework can recover known AME states. For two parties, the Bell-pair initialization itself prepares an AME state. For three parties, a single party-level $\SUM$ gate with one member of the Bell pair as control and the remaining party as target produces the generalized GHZ state
\begin{equation}
    \ket{\mathrm{GHZ}_d}=\frac{1}{\sqrt{d}}\sum_{j=0}^{d-1}\ket{j,j,j},
\end{equation}
which is an $\AME{3}{d}$ state. The framework recovers three-party AME states for all tested local dimensions $d=2,\ldots,9$.

From the product-state initialization, a Fourier gate followed by one or two controlled additions prepares the Bell or GHZ state, respectively. The framework also recovers AME states from the product-state initialization for larger systems, including $\AME{4}{3}$, $\AME{5}{2}$ and $\AME{6}{2}$ (Fig.~\ref{fig:product}). We therefore focus on systems with four or more parties, where the AME conditions become more restrictive and the preparation problem is non-trivial.

\subsubsection{Prime local dimensions}
\label{sec:prime_results}
\label{sec:ame43}

For prime local dimensions $d=2,3,5,7$, we investigate the recovery of known AME states using the Clifford, Clifford+$T$ and hybrid gate sets. With Clifford gates $F$, $S$ and $\SUM$, the framework recovers AME states for a range of party numbers.

\begin{figure}[!tbp]
    \centering
    \resizebox{0.8\columnwidth}{!}{\begin{tikzpicture}[x=0.400cm,y=1cm]
\node[clabel] at (-0.745,-0.000) {$A_{0}$};
\draw[cwire] (-0.45,-0.000) -- (7.60,-0.000);
\node[clabel] at (-0.745,-0.400) {$A_{1}$};
\draw[cwire] (-0.45,-0.400) -- (7.60,-0.400);
\node[clabel] at (-0.745,-0.800) {$A_{2}$};
\draw[cwire] (-0.45,-0.800) -- (7.60,-0.800);
\node[clabel] at (-0.745,-1.200) {$A_{3}$};
\draw[cwire] (-0.45,-1.200) -- (7.60,-1.200);
\node[cgate,minimum height=0.34cm] at (0.50,-0.000) {$F$};
\draw[cvline] (1.50,-0.000) -- (1.50,-0.800);
\node[cctrl] at (1.50,-0.000) {};
\node[ctarg] at (1.50,-0.800) {};
\node[cgate,minimum height=0.34cm] at (2.50,-0.400) {$F$};
\draw[cvline] (3.50,-0.400) -- (3.50,-1.200);
\node[cctrl] at (3.50,-0.400) {};
\node[ctarg] at (3.50,-1.200) {};
\draw[cvline] (5.50,-0.800) -- (5.50,-1.200);
\node[cctrl] at (5.50,-0.800) {};
\node[ctarg] at (5.50,-1.200) {};
\draw[cvline] (6.50,-1.200) -- (6.50,-0.800);
\node[cctrl] at (6.50,-1.200) {};
\node[ctarg] at (6.50,-0.800) {};
\draw[black!60, dashed, line width=0.6pt] (4.50,0.320) -- (4.50,-1.520);
\node[font=\scriptsize, text=black, anchor=south] at (2.00,0.300) {Bell pairs};
\end{tikzpicture}
}
    \caption{Preparation circuit for $\AME{4}{3}$ with $4+2$ gates. The dashed line separates the fixed initialization from the gates selected by the agent. The same circuit structure also prepares $\AME{4}{5}$ and $\AME{4}{7}$.}
    \label{fig:prime_four}
\end{figure}
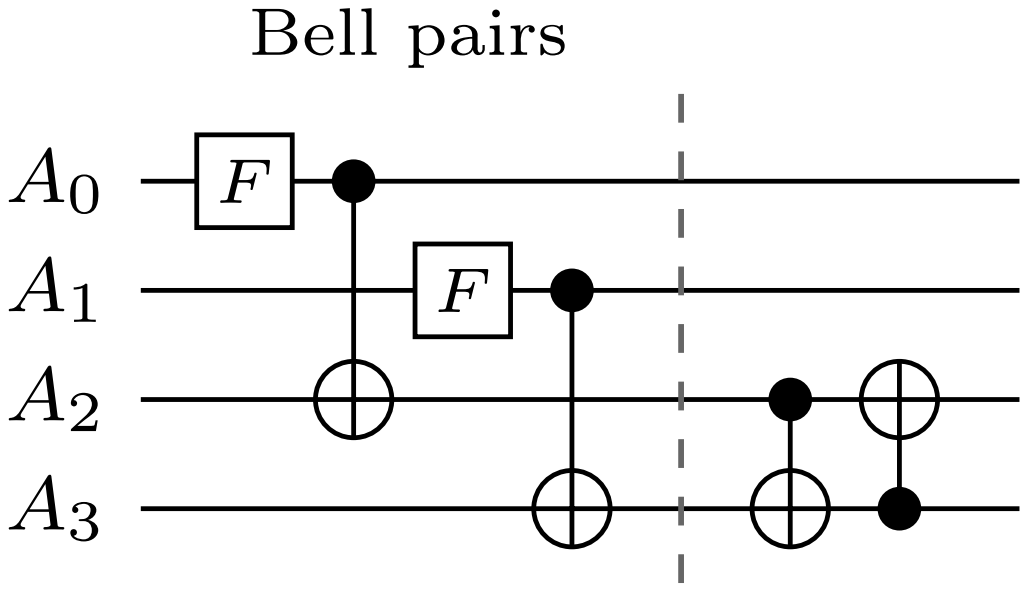

\textbf{\emph{Four-party systems.}}
For $d=3$, the agent discovers a compact preparation circuit requiring only two $\SUM$ gates in addition to the fixed initialization (Fig.~\ref{fig:prime_four}). The resulting state is
\begin{equation}
    \ket{\psi_{4,3}}=\frac{1}{3}\sum_{i,j\in\ZZ_3}\ket{i,\,j,\,2i+j,\,i+j},
    \label{eq:state43_disc}
\end{equation}
which reads explicitly
\begin{align}
    \ket{\psi_{4,3}}=\frac13\big(&\ket{0000}+\ket{0111}+\ket{0222}
    +\ket{1021}+\ket{1102}\nonumber\\
    &+\ket{1210}+\ket{2012}+\ket{2120}+\ket{2201}\big).
\end{align}

The two functions $2i+j$ and $i+j$ define a pair of orthogonal Latin squares of order three. The agent thus recovers the standard construction of $\AME{4}{3}$ from orthogonal Latin squares~\cite{GoyenecheZyczkowski2014,Goyeneche2015}. It is known that all $\AME{4}{3}$ states belong to a single local-unitary equivalence class~\cite{Rather2023}.

For $d=5$ and $7$, the agent learns the same sequence of two $\SUM$ gates, recovering the corresponding orthogonal Latin squares constructions given by
\begin{equation}
    \ket{\psi_{4,d}}=\frac{1}{d}\sum_{i,j\in\ZZ_d}\ket{i,\,j,\,2i+j,\,i+j}.
    \label{eq:state4d_ols}
\end{equation}

The computational-basis support $R$ of an $\AME{n}{d}$ state satisfies~\cite{GoyenecheZyczkowski2014,Goyeneche2015}
\begin{equation}
 R\geq d^{\lfloor n/2\rfloor}.
 \label{eq:minimal_support_bound}
\end{equation}
The four-party states above attain this bound with $R=d^2$, without an explicit support constraint in the reward.

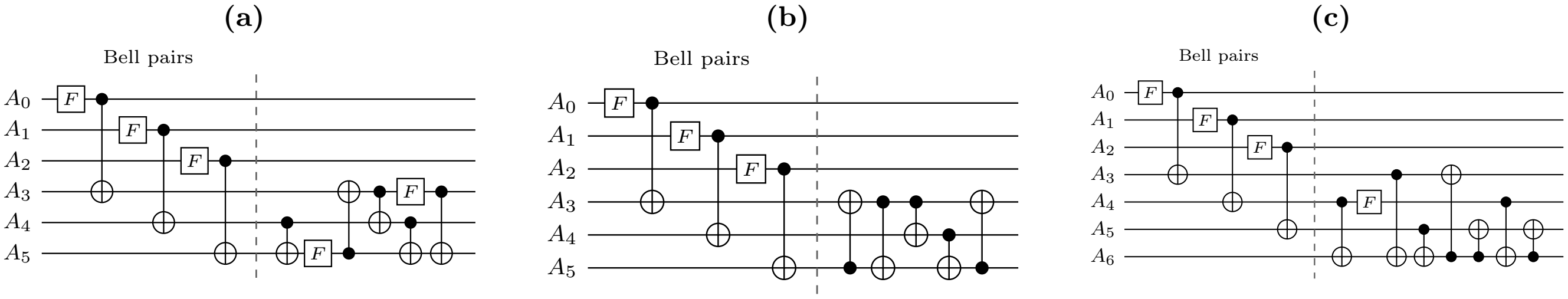
\begin{figure*}[!tbp]
    \centering
    \begin{minipage}[t]{0.32\textwidth}
        \centering\textbf{(a)}\\[0.5ex]
        \resizebox{0.94\linewidth}{!}{\begin{tikzpicture}[x=0.400cm,y=1cm]
\node[clabel] at (-0.745,-0.000) {$A_{0}$};
\draw[cwire] (-0.45,-0.000) -- (13.60,-0.000);
\node[clabel] at (-0.745,-0.400) {$A_{1}$};
\draw[cwire] (-0.45,-0.400) -- (13.60,-0.400);
\node[clabel] at (-0.745,-0.800) {$A_{2}$};
\draw[cwire] (-0.45,-0.800) -- (13.60,-0.800);
\node[clabel] at (-0.745,-1.200) {$A_{3}$};
\draw[cwire] (-0.45,-1.200) -- (13.60,-1.200);
\node[clabel] at (-0.745,-1.600) {$A_{4}$};
\draw[cwire] (-0.45,-1.600) -- (13.60,-1.600);
\node[clabel] at (-0.745,-2.000) {$A_{5}$};
\draw[cwire] (-0.45,-2.000) -- (13.60,-2.000);
\node[cgate,minimum height=0.34cm] at (0.50,-0.000) {$F$};
\draw[cvline] (1.50,-0.000) -- (1.50,-1.200);
\node[cctrl] at (1.50,-0.000) {};
\node[ctarg] at (1.50,-1.200) {};
\node[cgate,minimum height=0.34cm] at (2.50,-0.400) {$F$};
\draw[cvline] (3.50,-0.400) -- (3.50,-1.600);
\node[cctrl] at (3.50,-0.400) {};
\node[ctarg] at (3.50,-1.600) {};
\node[cgate,minimum height=0.34cm] at (4.50,-0.800) {$F$};
\draw[cvline] (5.50,-0.800) -- (5.50,-2.000);
\node[cctrl] at (5.50,-0.800) {};
\node[ctarg] at (5.50,-2.000) {};
\draw[cvline] (7.50,-1.600) -- (7.50,-2.000);
\node[cctrl] at (7.50,-1.600) {};
\node[ctarg] at (7.50,-2.000) {};
\node[cgate,minimum height=0.34cm] at (8.50,-2.000) {$F$};
\draw[cvline] (9.50,-2.000) -- (9.50,-1.200);
\node[cctrl] at (9.50,-2.000) {};
\node[ctarg] at (9.50,-1.200) {};
\draw[cvline] (10.50,-1.200) -- (10.50,-1.600);
\node[cctrl] at (10.50,-1.200) {};
\node[ctarg] at (10.50,-1.600) {};
\node[cgate,minimum height=0.34cm] at (11.50,-1.200) {$F$};
\draw[cvline] (11.50,-1.600) -- (11.50,-2.000);
\node[cctrl] at (11.50,-1.600) {};
\node[ctarg] at (11.50,-2.000) {};
\draw[cvline] (12.50,-1.200) -- (12.50,-2.000);
\node[cctrl] at (12.50,-1.200) {};
\node[ctarg] at (12.50,-2.000) {};
\draw[black!60, dashed, line width=0.6pt] (6.50,0.320) -- (6.50,-2.320);
\node[font=\scriptsize, text=black, anchor=south] at (3.00,0.300) {Bell pairs};
\end{tikzpicture}
}
    \end{minipage}\hfill
    \begin{minipage}[t]{0.32\textwidth}
        \centering\textbf{(b)}\\[0.5ex]
        \resizebox{0.94\linewidth}{!}{\begin{tikzpicture}[x=0.400cm,y=1cm]
\node[clabel] at (-0.745,-0.000) {$A_{0}$};
\draw[cwire] (-0.45,-0.000) -- (12.60,-0.000);
\node[clabel] at (-0.745,-0.400) {$A_{1}$};
\draw[cwire] (-0.45,-0.400) -- (12.60,-0.400);
\node[clabel] at (-0.745,-0.800) {$A_{2}$};
\draw[cwire] (-0.45,-0.800) -- (12.60,-0.800);
\node[clabel] at (-0.745,-1.200) {$A_{3}$};
\draw[cwire] (-0.45,-1.200) -- (12.60,-1.200);
\node[clabel] at (-0.745,-1.600) {$A_{4}$};
\draw[cwire] (-0.45,-1.600) -- (12.60,-1.600);
\node[clabel] at (-0.745,-2.000) {$A_{5}$};
\draw[cwire] (-0.45,-2.000) -- (12.60,-2.000);
\node[cgate,minimum height=0.34cm] at (0.50,-0.000) {$F$};
\draw[cvline] (1.50,-0.000) -- (1.50,-1.200);
\node[cctrl] at (1.50,-0.000) {};
\node[ctarg] at (1.50,-1.200) {};
\node[cgate,minimum height=0.34cm] at (2.50,-0.400) {$F$};
\draw[cvline] (3.50,-0.400) -- (3.50,-1.600);
\node[cctrl] at (3.50,-0.400) {};
\node[ctarg] at (3.50,-1.600) {};
\node[cgate,minimum height=0.34cm] at (4.50,-0.800) {$F$};
\draw[cvline] (5.50,-0.800) -- (5.50,-2.000);
\node[cctrl] at (5.50,-0.800) {};
\node[ctarg] at (5.50,-2.000) {};
\draw[cvline] (7.50,-2.000) -- (7.50,-1.200);
\node[cctrl] at (7.50,-2.000) {};
\node[ctarg] at (7.50,-1.200) {};
\draw[cvline] (8.50,-1.200) -- (8.50,-2.000);
\node[cctrl] at (8.50,-1.200) {};
\node[ctarg] at (8.50,-2.000) {};
\draw[cvline] (9.50,-1.200) -- (9.50,-1.600);
\node[cctrl] at (9.50,-1.200) {};
\node[ctarg] at (9.50,-1.600) {};
\draw[cvline] (10.50,-1.600) -- (10.50,-2.000);
\node[cctrl] at (10.50,-1.600) {};
\node[ctarg] at (10.50,-2.000) {};
\draw[cvline] (11.50,-2.000) -- (11.50,-1.200);
\node[cctrl] at (11.50,-2.000) {};
\node[ctarg] at (11.50,-1.200) {};
\draw[black!60, dashed, line width=0.6pt] (6.50,0.320) -- (6.50,-2.320);
\node[font=\scriptsize, text=black, anchor=south] at (3.00,0.300) {Bell pairs};
\end{tikzpicture}
}
    \end{minipage}\hfill
    \begin{minipage}[t]{0.32\textwidth}
        \centering\textbf{(c)}\\[0.5ex]
        \resizebox{0.94\linewidth}{!}{\begin{tikzpicture}[x=0.400cm,y=1cm]
\node[clabel] at (-0.745,-0.000) {$A_{0}$};
\draw[cwire] (-0.45,-0.000) -- (15.60,-0.000);
\node[clabel] at (-0.745,-0.400) {$A_{1}$};
\draw[cwire] (-0.45,-0.400) -- (15.60,-0.400);
\node[clabel] at (-0.745,-0.800) {$A_{2}$};
\draw[cwire] (-0.45,-0.800) -- (15.60,-0.800);
\node[clabel] at (-0.745,-1.200) {$A_{3}$};
\draw[cwire] (-0.45,-1.200) -- (15.60,-1.200);
\node[clabel] at (-0.745,-1.600) {$A_{4}$};
\draw[cwire] (-0.45,-1.600) -- (15.60,-1.600);
\node[clabel] at (-0.745,-2.000) {$A_{5}$};
\draw[cwire] (-0.45,-2.000) -- (15.60,-2.000);
\node[clabel] at (-0.745,-2.400) {$A_{6}$};
\draw[cwire] (-0.45,-2.400) -- (15.60,-2.400);
\node[cgate,minimum height=0.34cm] at (0.50,-0.000) {$F$};
\draw[cvline] (1.50,-0.000) -- (1.50,-1.200);
\node[cctrl] at (1.50,-0.000) {};
\node[ctarg] at (1.50,-1.200) {};
\node[cgate,minimum height=0.34cm] at (2.50,-0.400) {$F$};
\draw[cvline] (3.50,-0.400) -- (3.50,-1.600);
\node[cctrl] at (3.50,-0.400) {};
\node[ctarg] at (3.50,-1.600) {};
\node[cgate,minimum height=0.34cm] at (4.50,-0.800) {$F$};
\draw[cvline] (5.50,-0.800) -- (5.50,-2.000);
\node[cctrl] at (5.50,-0.800) {};
\node[ctarg] at (5.50,-2.000) {};
\draw[cvline] (7.50,-1.600) -- (7.50,-2.400);
\node[cctrl] at (7.50,-1.600) {};
\node[ctarg] at (7.50,-2.400) {};
\node[cgate,minimum height=0.34cm] at (8.50,-1.600) {$F$};
\draw[cvline] (9.50,-1.200) -- (9.50,-2.400);
\node[cctrl] at (9.50,-1.200) {};
\node[ctarg] at (9.50,-2.400) {};
\draw[cvline] (10.50,-2.000) -- (10.50,-2.400);
\node[cctrl] at (10.50,-2.000) {};
\node[ctarg] at (10.50,-2.400) {};
\draw[cvline] (11.50,-2.400) -- (11.50,-1.200);
\node[cctrl] at (11.50,-2.400) {};
\node[ctarg] at (11.50,-1.200) {};
\draw[cvline] (12.50,-2.400) -- (12.50,-2.000);
\node[cctrl] at (12.50,-2.400) {};
\node[ctarg] at (12.50,-2.000) {};
\draw[cvline] (13.50,-1.600) -- (13.50,-2.400);
\node[cctrl] at (13.50,-1.600) {};
\node[ctarg] at (13.50,-2.400) {};
\draw[cvline] (14.50,-2.400) -- (14.50,-2.000);
\node[cctrl] at (14.50,-2.400) {};
\node[ctarg] at (14.50,-2.000) {};
\draw[black!60, dashed, line width=0.6pt] (6.50,0.320) -- (6.50,-2.720);
\node[font=\scriptsize, text=black, anchor=south] at (3.00,0.300) {Bell pairs};
\end{tikzpicture}
}
    \end{minipage}
    \caption{Representative compact Clifford circuits for (a) $\AME{6}{2}$ with $6+7$ gates, (b) $\AME{6}{5}$ with $6+5$ gates, and (c) $\AME{7}{5}$ with $6+8$ gates. The dashed line separates the fixed initialization from the gates selected by the agent.}
    \label{fig:prime_larger}
\end{figure*}

\textbf{\emph{Larger systems.}}
As representative results for larger systems, the agent learns Clifford circuits preparing known AME states with five, six and seven parties. Figure~\ref{fig:prime_larger} shows compact preparation circuits for $\AME{6}{2}$, $\AME{6}{5}$ and $\AME{7}{5}$, consisting of $6+7$, $6+5$ and $6+8$ gates, respectively.

In particular, the learned portion of the $\AME{6}{5}$ circuit consists of only five $\SUM$ gates, and the resulting state has support $5^3=125$, attaining the lower bound of Eq.~\eqref{eq:minimal_support_bound}.

For eight parties, the framework recovers $\AME{8}{5}$ with a circuit of $8+81$ gates. The resulting state has all 35 balanced cuts maximally mixed and full computational-basis support of size $5^8=390\,625$. Its amplitudes have equal modulus, with relative phases that are multiples of $2\pi/5$ (App.~\ref{app:known_circuits}).

For nine parties, the framework recovers $\AME{9}{3}$ and $\AME{9}{5}$ with $8+141$ and $8+31$ gates, respectively, with all 126 balanced cuts maximally mixed. The two states have $3^9$ and $5^8$ nonzero amplitudes, respectively, of equal modulus. The latter has Hilbert-space dimension $5^9=1\,953\,125$, the largest among our reported AME results. The stabilizer representation allows the entanglement properties of these Clifford circuits to be evaluated without explicitly constructing their state vectors.

The framework also recovers AME states with Clifford+$T$ gates, including $\AME{4}{3}$ and $\AME{6}{2}$. With the hybrid gate set, it recovers $\AME{6}{2}$ with $6+16$ gates.

\subsubsection{Non-prime prime-power dimensions}
\label{sec:composite}
\label{sec:prime_power_results}

For local dimensions $d=p^m$, with $p$ prime and $m>1$, each party can be represented by $m$ constituent wires of dimension $p$. The wire-level and cyclic party-level Clifford structures differ in this case (Sec.~\ref{sec:registers}). We consider $d=4,8,9$.

\paragraph{Wire-level Clifford circuits.}

\begin{figure*}[!tbp]
    \centering
    \begin{minipage}[t]{0.43\textwidth}
        \centering\textbf{(a)}\\[0.5ex]
        \resizebox{0.94\linewidth}{!}{\begin{tikzpicture}[x=0.400cm,y=1cm]
\draw[cbrace] (-0.745,0.070) -- (-0.745,-0.340);
\node[clabel] at (-1.045,-0.135) {$A_{0}$};
\draw[cwire] (-0.45,-0.000) -- (13.60,-0.000);
\draw[cwire] (-0.45,-0.270) -- (13.60,-0.270);
\draw[cbrace] (-0.745,-0.630) -- (-0.745,-1.040);
\node[clabel] at (-1.045,-0.835) {$A_{1}$};
\draw[cwire] (-0.45,-0.700) -- (13.60,-0.700);
\draw[cwire] (-0.45,-0.970) -- (13.60,-0.970);
\draw[cbrace] (-0.745,-1.330) -- (-0.745,-1.740);
\node[clabel] at (-1.045,-1.535) {$A_{2}$};
\draw[cwire] (-0.45,-1.400) -- (13.60,-1.400);
\draw[cwire] (-0.45,-1.670) -- (13.60,-1.670);
\draw[cbrace] (-0.745,-2.030) -- (-0.745,-2.440);
\node[clabel] at (-1.045,-2.235) {$A_{3}$};
\draw[cwire] (-0.45,-2.100) -- (13.60,-2.100);
\draw[cwire] (-0.45,-2.370) -- (13.60,-2.370);
\node[cgate,minimum height=0.34cm] at (0.50,-0.000) {$F$};
\draw[cvline] (1.50,-0.000) -- (1.50,-1.400);
\node[cctrl] at (1.50,-0.000) {};
\node[ctarg] at (1.50,-1.400) {};
\node[cgate,minimum height=0.34cm] at (2.50,-0.270) {$F$};
\draw[cvline] (3.50,-0.270) -- (3.50,-1.670);
\node[cctrl] at (3.50,-0.270) {};
\node[ctarg] at (3.50,-1.670) {};
\node[cgate,minimum height=0.34cm] at (4.50,-0.700) {$F$};
\draw[cvline] (5.50,-0.700) -- (5.50,-2.100);
\node[cctrl] at (5.50,-0.700) {};
\node[ctarg] at (5.50,-2.100) {};
\node[cgate,minimum height=0.34cm] at (6.50,-0.970) {$F$};
\draw[cvline] (7.50,-0.970) -- (7.50,-2.370);
\node[cctrl] at (7.50,-0.970) {};
\node[ctarg] at (7.50,-2.370) {};
\draw[cvline] (9.50,-2.370) -- (9.50,-1.400);
\node[cctrl] at (9.50,-2.370) {};
\node[ctarg] at (9.50,-1.400) {};
\draw[cvline] (10.50,-1.670) -- (10.50,-2.370);
\node[cctrl] at (10.50,-1.670) {};
\node[ctarg] at (10.50,-2.370) {};
\draw[cvline] (11.50,-1.400) -- (11.50,-2.100);
\node[cctrl] at (11.50,-1.400) {};
\node[ctarg] at (11.50,-2.100) {};
\draw[cvline] (12.50,-2.100) -- (12.50,-1.670);
\node[cctrl] at (12.50,-2.100) {};
\node[ctarg] at (12.50,-1.670) {};
\draw[black!60, dashed, line width=0.6pt] (8.50,0.320) -- (8.50,-2.690);
\node[font=\scriptsize, text=black, anchor=south] at (4.00,0.300) {Bell pairs};
\end{tikzpicture}
}
    \end{minipage}\hfill
    \begin{minipage}[t]{0.53\textwidth}
        \centering\textbf{(b)}\\[0.5ex]
        \resizebox{0.94\linewidth}{!}{\begin{tikzpicture}[x=0.400cm,y=1cm]
\draw[cbrace] (-0.745,0.070) -- (-0.745,-0.610);
\node[clabel] at (-1.045,-0.270) {$A_{0}$};
\draw[cwire] (-0.45,-0.000) -- (19.60,-0.000);
\draw[cwire] (-0.45,-0.270) -- (19.60,-0.270);
\draw[cwire] (-0.45,-0.540) -- (19.60,-0.540);
\draw[cbrace] (-0.745,-0.630) -- (-0.745,-1.310);
\node[clabel] at (-1.045,-0.970) {$A_{1}$};
\draw[cwire] (-0.45,-0.700) -- (19.60,-0.700);
\draw[cwire] (-0.45,-0.970) -- (19.60,-0.970);
\draw[cwire] (-0.45,-1.240) -- (19.60,-1.240);
\draw[cbrace] (-0.745,-1.330) -- (-0.745,-2.010);
\node[clabel] at (-1.045,-1.670) {$A_{2}$};
\draw[cwire] (-0.45,-1.400) -- (19.60,-1.400);
\draw[cwire] (-0.45,-1.670) -- (19.60,-1.670);
\draw[cwire] (-0.45,-1.940) -- (19.60,-1.940);
\draw[cbrace] (-0.745,-2.030) -- (-0.745,-2.710);
\node[clabel] at (-1.045,-2.370) {$A_{3}$};
\draw[cwire] (-0.45,-2.100) -- (19.60,-2.100);
\draw[cwire] (-0.45,-2.370) -- (19.60,-2.370);
\draw[cwire] (-0.45,-2.640) -- (19.60,-2.640);
\node[cgate,minimum height=0.34cm] at (0.50,-0.000) {$F$};
\draw[cvline] (1.50,-0.000) -- (1.50,-1.400);
\node[cctrl] at (1.50,-0.000) {};
\node[ctarg] at (1.50,-1.400) {};
\node[cgate,minimum height=0.34cm] at (2.50,-0.270) {$F$};
\draw[cvline] (3.50,-0.270) -- (3.50,-1.670);
\node[cctrl] at (3.50,-0.270) {};
\node[ctarg] at (3.50,-1.670) {};
\node[cgate,minimum height=0.34cm] at (4.50,-0.540) {$F$};
\draw[cvline] (5.50,-0.540) -- (5.50,-1.940);
\node[cctrl] at (5.50,-0.540) {};
\node[ctarg] at (5.50,-1.940) {};
\node[cgate,minimum height=0.34cm] at (6.50,-0.700) {$F$};
\draw[cvline] (7.50,-0.700) -- (7.50,-2.100);
\node[cctrl] at (7.50,-0.700) {};
\node[ctarg] at (7.50,-2.100) {};
\node[cgate,minimum height=0.34cm] at (8.50,-0.970) {$F$};
\draw[cvline] (9.50,-0.970) -- (9.50,-2.370);
\node[cctrl] at (9.50,-0.970) {};
\node[ctarg] at (9.50,-2.370) {};
\node[cgate,minimum height=0.34cm] at (10.50,-1.240) {$F$};
\draw[cvline] (11.50,-1.240) -- (11.50,-2.640);
\node[cctrl] at (11.50,-1.240) {};
\node[ctarg] at (11.50,-2.640) {};
\draw[cvline] (13.50,-1.940) -- (13.50,-2.640);
\node[cctrl] at (13.50,-1.940) {};
\node[ctarg] at (13.50,-2.640) {};
\draw[cvline] (14.50,-1.670) -- (14.50,-2.370);
\node[cctrl] at (14.50,-1.670) {};
\node[ctarg] at (14.50,-2.370) {};
\draw[cvline] (15.50,-2.100) -- (15.50,-1.670);
\node[cctrl] at (15.50,-2.100) {};
\node[ctarg] at (15.50,-1.670) {};
\draw[cvline] (16.50,-2.370) -- (16.50,-1.940);
\node[cctrl] at (16.50,-2.370) {};
\node[ctarg] at (16.50,-1.940) {};
\draw[cvline] (17.50,-2.640) -- (17.50,-1.400);
\node[cctrl] at (17.50,-2.640) {};
\node[ctarg] at (17.50,-1.400) {};
\draw[cvline] (18.50,-1.400) -- (18.50,-2.100);
\node[cctrl] at (18.50,-1.400) {};
\node[ctarg] at (18.50,-2.100) {};
\draw[black!60, dashed, line width=0.6pt] (12.50,0.320) -- (12.50,-2.960);
\node[font=\scriptsize, text=black, anchor=south] at (6.00,0.300) {Bell pairs};
\end{tikzpicture}
}
    \end{minipage}
    \caption{Wire-level Clifford preparation circuits for (a) $\AME{4}{4}$ with $8+4$ gates and (b) $\AME{4}{8}$ with $12+6$ gates. The braces group constituent qubits into physical parties. Here $F$ denotes the Hadamard gate, and a control dot connected to $\oplus$ denotes a CNOT. The dashed line separates the fixed initialization from the gates selected by the agent.}
    \label{fig:prime_power_four}
\end{figure*}
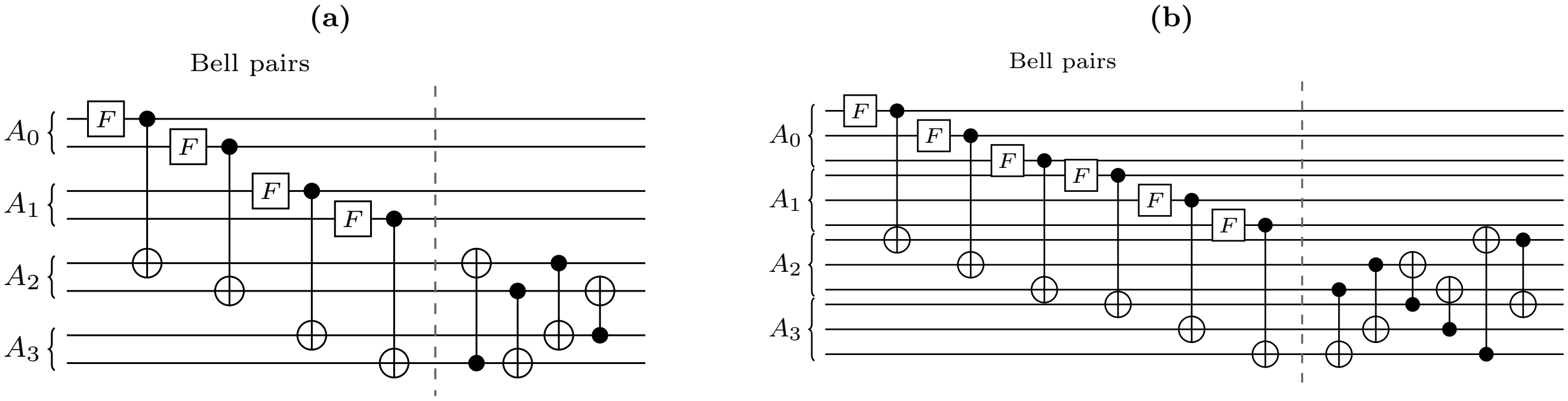

\textbf{\emph{Four-party systems.}}
For $d=4$ and $8$, each party is represented by two and three constituent qubits, respectively. The agent learns compact AME preparation circuits consisting of only four and six CNOT gates, respectively, connecting the constituent wires of $A_2$ and $A_3$ after initialization (Fig.~\ref{fig:prime_power_four}).

The resulting states have $d^2$ nonzero computational-basis amplitudes of equal modulus, attaining the minimal support given by Eq.~\eqref{eq:minimal_support_bound}. For $d=4$, the state is

\begin{align}
\ket{\psi_{4,4}}=\tfrac{1}{4}\Big[&\ket{0000} +\ket{0133} +\ket{0212} +\ket{0321}\nonumber\\
&\quad +\ket{1011} +\ket{1122} +\ket{1203} +\ket{1330}\nonumber\\
&\quad +\ket{2032} +\ket{2101} +\ket{2220} +\ket{2313}\nonumber\\
&\quad +\ket{3023} +\ket{3110} +\ket{3231} +\ket{3302}\Big]
\end{align}

with party labels $x=2a+b$ formed from the two constituent qubits of each physical party. This state is also seen to be from an orthogonal Latin squares construction. It is known that, unlike AME(4,3), there are AME(4,4) states that are local-unitarily inequivalent to any from minimal support orthogonal Latin squares \cite{Rather_PRXQ_2022}.

For $d=9$, each party is represented by two constituent qutrits. The framework recovers $\AME{4}{9}$ with a circuit of $8+12$ gates. The resulting state also has minimal computational-basis support, with 81 nonzero amplitudes.

All these circuits consist exclusively of Clifford gates acting on the constituent prime-dimensional wires and start from stabilizer states. They therefore prepare stabilizer states with respect to the corresponding prime-wire Pauli group.

\textbf{\emph{Larger systems.}}
As representative examples for larger systems, the same wire-level Clifford formulation recovers five-party AME states for $d=4,8,9$, as well as $\AME{6}{4}$, $\AME{7}{4}$ and $\AME{9}{4}$. In particular, the $\AME{9}{4}$ state is prepared by a circuit of $16+339$ gates, with all 126 balanced cuts maximally mixed and full computational-basis support of size $4^9$ (App.~\ref{app:known_circuits}).

\paragraph{Clifford+$T$ circuits.}

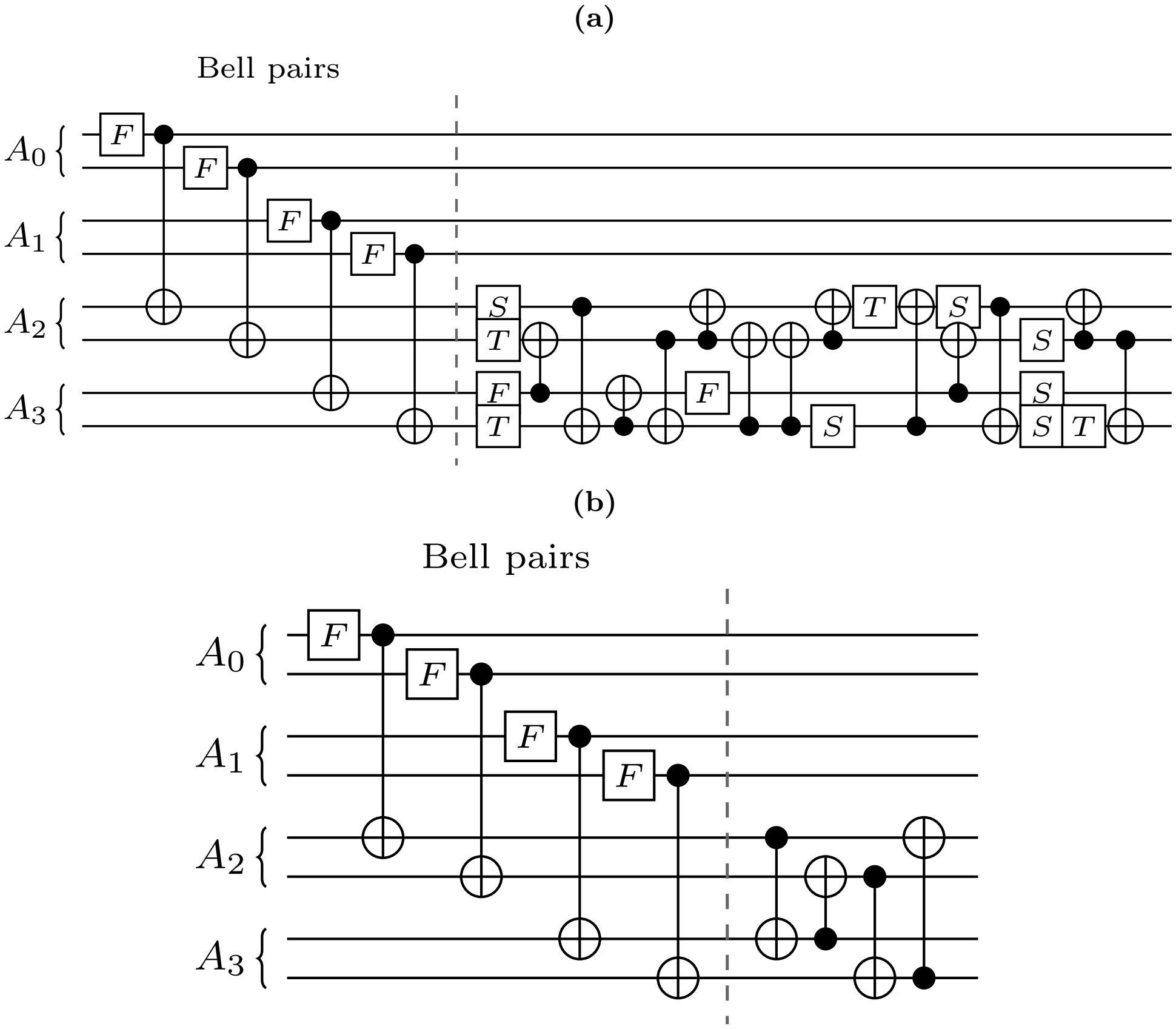
\begin{figure*}[!tbp]
    \centering
    \begin{minipage}[t]{0.96\textwidth}
        \centering\textbf{(a)}\\[0.5ex]
        \resizebox{0.75\linewidth}{!}{\begin{tikzpicture}[x=0.340cm,y=1cm]
\draw[cbrace] (-0.876,0.070) -- (-0.876,-0.340);
\node[clabel] at (-1.229,-0.135) {$A_{0}$};
\draw[cwire] (-0.45,-0.000) -- (25.60,-0.000);
\draw[cwire] (-0.45,-0.270) -- (25.60,-0.270);
\draw[cbrace] (-0.876,-0.630) -- (-0.876,-1.040);
\node[clabel] at (-1.229,-0.835) {$A_{1}$};
\draw[cwire] (-0.45,-0.700) -- (25.60,-0.700);
\draw[cwire] (-0.45,-0.970) -- (25.60,-0.970);
\draw[cbrace] (-0.876,-1.330) -- (-0.876,-1.740);
\node[clabel] at (-1.229,-1.535) {$A_{2}$};
\draw[cwire] (-0.45,-1.400) -- (25.60,-1.400);
\draw[cwire] (-0.45,-1.670) -- (25.60,-1.670);
\draw[cbrace] (-0.876,-2.030) -- (-0.876,-2.440);
\node[clabel] at (-1.229,-2.235) {$A_{3}$};
\draw[cwire] (-0.45,-2.100) -- (25.60,-2.100);
\draw[cwire] (-0.45,-2.370) -- (25.60,-2.370);
\node[cgate,minimum height=0.34cm] at (0.50,-0.000) {$F$};
\draw[cvline] (1.50,-0.000) -- (1.50,-1.400);
\node[cctrl] at (1.50,-0.000) {};
\node[ctarg] at (1.50,-1.400) {};
\node[cgate,minimum height=0.34cm] at (2.50,-0.270) {$F$};
\draw[cvline] (3.50,-0.270) -- (3.50,-1.670);
\node[cctrl] at (3.50,-0.270) {};
\node[ctarg] at (3.50,-1.670) {};
\node[cgate,minimum height=0.34cm] at (4.50,-0.700) {$F$};
\draw[cvline] (5.50,-0.700) -- (5.50,-2.100);
\node[cctrl] at (5.50,-0.700) {};
\node[ctarg] at (5.50,-2.100) {};
\node[cgate,minimum height=0.34cm] at (6.50,-0.970) {$F$};
\draw[cvline] (7.50,-0.970) -- (7.50,-2.370);
\node[cctrl] at (7.50,-0.970) {};
\node[ctarg] at (7.50,-2.370) {};
\node[cgate,minimum height=0.34cm] at (9.50,-1.400) {$S$};
\node[cgate,minimum height=0.34cm] at (9.50,-1.670) {$T$};
\node[cgate,minimum height=0.34cm] at (9.50,-2.100) {$F$};
\node[cgate,minimum height=0.34cm] at (9.50,-2.370) {$T$};
\draw[cvline] (10.50,-2.100) -- (10.50,-1.670);
\node[cctrl] at (10.50,-2.100) {};
\node[ctarg] at (10.50,-1.670) {};
\draw[cvline] (11.50,-1.400) -- (11.50,-2.370);
\node[cctrl] at (11.50,-1.400) {};
\node[ctarg] at (11.50,-2.370) {};
\draw[cvline] (12.50,-2.370) -- (12.50,-2.100);
\node[cctrl] at (12.50,-2.370) {};
\node[ctarg] at (12.50,-2.100) {};
\draw[cvline] (13.50,-1.670) -- (13.50,-2.370);
\node[cctrl] at (13.50,-1.670) {};
\node[ctarg] at (13.50,-2.370) {};
\draw[cvline] (14.50,-1.670) -- (14.50,-1.400);
\node[cctrl] at (14.50,-1.670) {};
\node[ctarg] at (14.50,-1.400) {};
\node[cgate,minimum height=0.34cm] at (14.50,-2.100) {$F$};
\draw[cvline] (15.50,-2.370) -- (15.50,-1.670);
\node[cctrl] at (15.50,-2.370) {};
\node[ctarg] at (15.50,-1.670) {};
\draw[cvline] (16.50,-2.370) -- (16.50,-1.670);
\node[cctrl] at (16.50,-2.370) {};
\node[ctarg] at (16.50,-1.670) {};
\draw[cvline] (17.50,-1.670) -- (17.50,-1.400);
\node[cctrl] at (17.50,-1.670) {};
\node[ctarg] at (17.50,-1.400) {};
\node[cgate,minimum height=0.34cm] at (17.50,-2.370) {$S$};
\node[cgate,minimum height=0.34cm] at (18.50,-1.400) {$T$};
\draw[cvline] (19.50,-2.370) -- (19.50,-1.400);
\node[cctrl] at (19.50,-2.370) {};
\node[ctarg] at (19.50,-1.400) {};
\node[cgate,minimum height=0.34cm] at (20.50,-1.400) {$S$};
\draw[cvline] (20.50,-2.100) -- (20.50,-1.670);
\node[cctrl] at (20.50,-2.100) {};
\node[ctarg] at (20.50,-1.670) {};
\draw[cvline] (21.50,-1.400) -- (21.50,-2.370);
\node[cctrl] at (21.50,-1.400) {};
\node[ctarg] at (21.50,-2.370) {};
\node[cgate,minimum height=0.34cm] at (22.50,-1.670) {$S$};
\node[cgate,minimum height=0.34cm] at (22.50,-2.100) {$S$};
\node[cgate,minimum height=0.34cm] at (22.50,-2.370) {$S$};
\draw[cvline] (23.50,-1.670) -- (23.50,-1.400);
\node[cctrl] at (23.50,-1.670) {};
\node[ctarg] at (23.50,-1.400) {};
\node[cgate,minimum height=0.34cm] at (23.50,-2.370) {$T$};
\draw[cvline] (24.50,-1.670) -- (24.50,-2.370);
\node[cctrl] at (24.50,-1.670) {};
\node[ctarg] at (24.50,-2.370) {};
\draw[black!60, dashed, line width=0.6pt] (8.50,0.320) -- (8.50,-2.690);
\node[font=\scriptsize, text=black, anchor=south] at (4.00,0.300) {Bell pairs};
\end{tikzpicture}
}
    \end{minipage}
    \par\medskip
    \begin{minipage}[t]{0.65\textwidth}
        \centering\textbf{(b)}\\[0.5ex]
        \resizebox{0.75\linewidth}{!}{\begin{tikzpicture}[x=0.340cm,y=1cm]
\draw[cbrace] (-0.876,0.070) -- (-0.876,-0.340);
\node[clabel] at (-1.229,-0.135) {$A_{0}$};
\draw[cwire] (-0.45,-0.000) -- (13.60,-0.000);
\draw[cwire] (-0.45,-0.270) -- (13.60,-0.270);
\draw[cbrace] (-0.876,-0.630) -- (-0.876,-1.040);
\node[clabel] at (-1.229,-0.835) {$A_{1}$};
\draw[cwire] (-0.45,-0.700) -- (13.60,-0.700);
\draw[cwire] (-0.45,-0.970) -- (13.60,-0.970);
\draw[cbrace] (-0.876,-1.330) -- (-0.876,-1.740);
\node[clabel] at (-1.229,-1.535) {$A_{2}$};
\draw[cwire] (-0.45,-1.400) -- (13.60,-1.400);
\draw[cwire] (-0.45,-1.670) -- (13.60,-1.670);
\draw[cbrace] (-0.876,-2.030) -- (-0.876,-2.440);
\node[clabel] at (-1.229,-2.235) {$A_{3}$};
\draw[cwire] (-0.45,-2.100) -- (13.60,-2.100);
\draw[cwire] (-0.45,-2.370) -- (13.60,-2.370);
\node[cgate,minimum height=0.34cm] at (0.50,-0.000) {$F$};
\draw[cvline] (1.50,-0.000) -- (1.50,-1.400);
\node[cctrl] at (1.50,-0.000) {};
\node[ctarg] at (1.50,-1.400) {};
\node[cgate,minimum height=0.34cm] at (2.50,-0.270) {$F$};
\draw[cvline] (3.50,-0.270) -- (3.50,-1.670);
\node[cctrl] at (3.50,-0.270) {};
\node[ctarg] at (3.50,-1.670) {};
\node[cgate,minimum height=0.34cm] at (4.50,-0.700) {$F$};
\draw[cvline] (5.50,-0.700) -- (5.50,-2.100);
\node[cctrl] at (5.50,-0.700) {};
\node[ctarg] at (5.50,-2.100) {};
\node[cgate,minimum height=0.34cm] at (6.50,-0.970) {$F$};
\draw[cvline] (7.50,-0.970) -- (7.50,-2.370);
\node[cctrl] at (7.50,-0.970) {};
\node[ctarg] at (7.50,-2.370) {};
\draw[cvline] (9.50,-1.400) -- (9.50,-2.100);
\node[cctrl] at (9.50,-1.400) {};
\node[ctarg] at (9.50,-2.100) {};
\draw[cvline] (10.50,-2.100) -- (10.50,-1.670);
\node[cctrl] at (10.50,-2.100) {};
\node[ctarg] at (10.50,-1.670) {};
\draw[cvline] (11.50,-1.670) -- (11.50,-2.370);
\node[cctrl] at (11.50,-1.670) {};
\node[ctarg] at (11.50,-2.370) {};
\draw[cvline] (12.50,-2.370) -- (12.50,-1.400);
\node[cctrl] at (12.50,-2.370) {};
\node[ctarg] at (12.50,-1.400) {};
\draw[black!60, dashed, line width=0.6pt] (8.50,0.320) -- (8.50,-2.690);
\node[font=\scriptsize, text=black, anchor=south] at (4.00,0.300) {Bell pairs};
\end{tikzpicture}
}
    \end{minipage}
    \caption{Two $\AME{4}{4}$ preparation circuits obtained with the $T$ gate available in the wire-level action space. (a) A circuit with $8+25$ gates, including four $T$ gates, preparing a non-stabilizer state with support 64. (b) A compact circuit with $8+4$ gates, containing no $T$ gates and preparing a stabilizer state of minimal support 16. The stabilizer classifications refer to the eight-qubit representation.}
    \label{fig:tgates}
\end{figure*}

With the wire-level Clifford+$T$ gate set, the agent recovers both stabilizer and non-stabilizer AME states. Figure~\ref{fig:tgates} shows two representative $\AME{4}{4}$ circuits obtained using this action space.

The circuit in Fig.~\ref{fig:tgates}(a) contains four $T$ gates and prepares an AME state with support 64. In the eight-qubit computational basis, two of its nonzero amplitudes are
\begin{equation}
    \begin{aligned}
        \bra{00000000}\psi_T\rangle&=\frac{1}{8},\\
        \bra{00010010}\psi_T\rangle&=\frac{e^{3i\pi/4}}{8}.
    \end{aligned}
    \label{eq:nonstab_amplitudes_44}
\end{equation}
For a pure qubit stabilizer state, relative phases between nonzero computational-basis amplitudes are integer multiples of $\pi/2$~\cite{Dehaene2003}. The relative phase of $3\pi/4$ in Eq.~\eqref{eq:nonstab_amplitudes_44} therefore establishes that $\ket{\psi_T}$ is a non-stabilizer state in the constituent-qubit Pauli structure.

A stronger notion is non-local non-stabilizerness, i.e., the absence of any stabilizer representative in the local-unitary equivalence class of a state. The particular state above is local-unitarily equivalent to a stabilizer state. Establishing non-local non-stabilizerness for general discovered states is a nontrivial problem and lies beyond the scope of this work.

The circuit in Fig.~\ref{fig:tgates}(b), by contrast, contains only four gates selected by the agent, none of which is $T$, and prepares a stabilizer AME state of minimal support 16. The agent can thus recover a shorter Clifford circuit even with $T$ available; 
\paragraph{Hybrid circuits.}

With party-level hybrid gates, the framework recovers $\AME{4}{4}$, $\AME{4}{8}$ and $\AME{5}{4}$ with circuits of $4+10$, $4+8$ and $4+12$ gates, respectively.

\subsubsection{Composite dimensions with coprime factors}
\label{sec:ame46}
\label{sec:further_targets}

We now consider $d=6=2\times3$, the only local dimension with distinct prime factors studied in this work. The classical construction from orthogonal Latin squares fails at order six~\cite{Tarry1900}. Quantum orthogonal Latin squares provide a generalization~\cite{GoyenecheDesigns2018,RajchelMieldzioc2025}, and an $\AME{4}{6}$ state was first constructed in 2022~\cite{Rather2022}. This was a non-stabilizer state, and subsequently it was shown that indeed there are no stabilizer $\AME{4}{6}$ states for the cyclic six-level Pauli group~\cite{Cha2026,Wojcik2026}.
\paragraph{Discrete circuits.}

With six-level Clifford gates $F$, $S$ and $\SUM$, the agent cannot recover $\AME{4}{6}$, attaining only two of the three balanced cuts. Under the local change of basis of App.~\ref{app:crt_obstruction}, these gates decompose into independent qubit and qutrit Clifford operations~\cite{Borda2026}. Starting from the Bell pairs, the resulting state is consequently a product of a four-qubit state and a four-qutrit state. A physical-party reduction can be maximally mixed only when both corresponding reductions are maximally mixed. Since $\AME{4}{2}$ does not exist~\cite{Higuchi2000}, all three cuts cannot be maximally mixed simultaneously. This explains the observed limitation, consistently with the nonexistence of cyclic stabilizer $\AME{4}{6}$ states. In contrast, both $\AME{5}{2}$ and $\AME{5}{3}$ exist, and the agent recovers $\AME{5}{6}$ with $4+12$ gates.

Adding $T$ gates that act independently on the same qubit and qutrit sectors does not overcome this obstruction. An alternative action space containing mixed-dimensional controlled additions couples the two sectors and, with suitable Clifford gates, can be universal~\cite{Borda2026}. Such an action space could therefore be used to discover $\AME{4}{6}$ without continuous phase optimization (App.~\ref{app:universality}).

\paragraph{Hybrid circuits.}

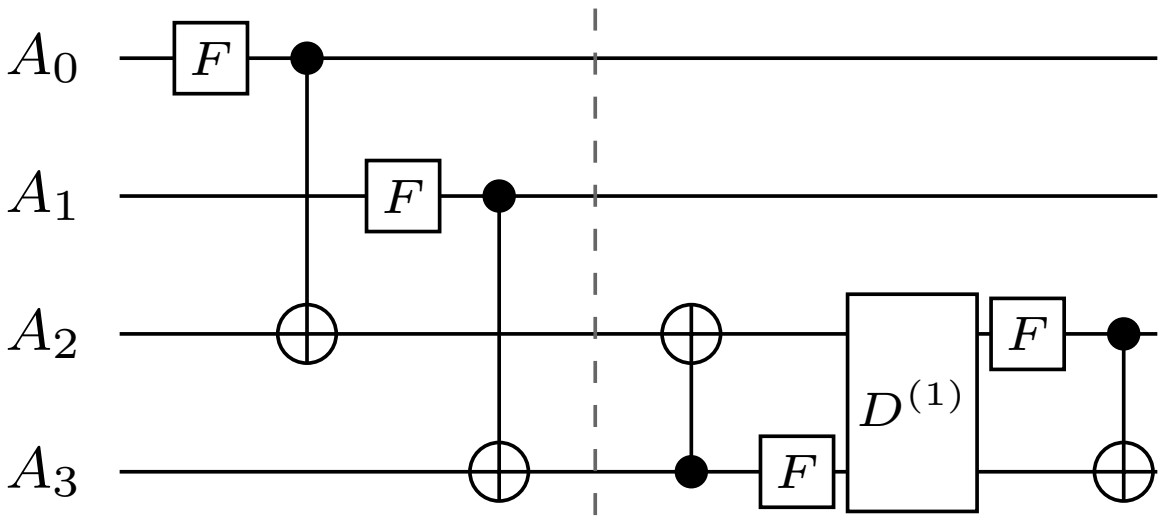
\begin{figure}[!tbp]
 \centering
 \resizebox{0.90\columnwidth}{!}{\begin{tikzpicture}[x=0.46cm,y=0.66cm]
\foreach \p in {0,1,2,3}{
  \node[clabel] at (-0.82,-\p) {$A_{\p}$};
  \draw[cwire] (-0.45,-\p) -- (10.35,-\p);
}
\node[cgate,minimum height=0.34cm] at (0.5,0) {$F$};
\draw[cvline] (1.5,0) -- (1.5,-2);
\node[cctrl] at (1.5,0) {};
\node[ctarg] at (1.5,-2) {};
\node[cgate,minimum height=0.34cm] at (2.5,-1) {$F$};
\draw[cvline] (3.5,-1) -- (3.5,-3);
\node[cctrl] at (3.5,-1) {};
\node[ctarg] at (3.5,-3) {};
\draw[cvline] (5.5,-3) -- (5.5,-2);
\node[cctrl] at (5.5,-3) {};
\node[ctarg] at (5.5,-2) {};
\node[cgate,minimum height=0.34cm] at (6.6,-3) {$F$};
\node[cgate,minimum width=0.62cm,minimum height=1.04cm,inner sep=1pt] at (7.8,-2.5) {$D^{(1)}$};
\node[cgate,minimum height=0.34cm] at (9,-2) {$F$};
\draw[cvline] (10,-2) -- (10,-3);
\node[cctrl] at (10,-2) {};
\node[ctarg] at (10,-3) {};
\draw[black!60,dashed,line width=0.5pt] (4.5,0.36) -- (4.5,-3.4);
\end{tikzpicture}
 }
 \caption{Hybrid preparation circuit for $\AME{4}{6}$ with $4+5$ gates. Each wire represents a complete six-dimensional party. The dashed line separates the fixed initialization from the five gates implementing $U_1$. The diagonal phases are given in Table~\ref{tab:angles46}.}
 \label{fig:ame46_circuits}
\end{figure}

With the hybrid action space, the agent discovers two $\AME{4}{6}$ preparation circuits of $4+5$ gates satisfying the numerical AME criterion. Under the operator-state mapping of Sec.~\ref{sec:operator_state_reduction}, the circuit in Fig.~\ref{fig:ame46_circuits} implements the two-party unitary
\begin{equation}
 U_1=\SUM_{A_2\to A_3}\,F_{A_2}\,D^{(1)}_{A_2A_3}\,F_{A_3}\,\SUM_{A_3\to A_2},
 \label{eq:ame46_learned_main}
\end{equation}
where the rightmost gate acts first. The 36 phases of $D^{(1)}$ are tabulated in Table~\ref{tab:angles46}.

An important feature of this result is its connection to the biunimodular-vector construction of Refs.~\cite{Rather2024,Casas2026} where AME(4,6) states were written as
\begin{equation}
U[D]=\mathrm{CX}\,(F\otimes\id)\,D\,(F^\dagger\otimes\id)\,\mathrm{CX}^{T},
\end{equation}
with $D$ being a diagonal matrix of phases, and $\mathrm{CX}=\SUM_{A_2\to A_3}$.
Under the operator-state mapping, the four-party state is obtained by applying $U[D]$ to the last two parties of the Bell-pair initialization. This state is AME if and only if $U[D]$ is 2-unitary. Comparing Eq.~\eqref{eq:ame46_learned_main} with the above construction gives the exact gate identity
\begin{equation}
 U_1=U[D^{(1)}](F\otimes F).
 \label{eq:ame46_biunimodular}
\end{equation}
This identity holds for any diagonal $D^{(1)}$: the agent recovers the circuit structure of the known construction up to local Fourier transformations, with its own optimized phases.

The state discovered by the agent has full computational-basis support, with all 1296 amplitudes of modulus $1/36$. This equal-modulus property follows from the structure of $U_1$, independently of the diagonal phases. For the optimized phases of $D^{(1)}$, the maximum purity residual across the three balanced cuts is $9.06\times10^{-18}$, and the maximum entrywise deviation of $M_SM_S^\dagger$ from the identity is $5.05\times10^{-9}$. The matrices $6M_S$ are thus complex Hadamard matrices to numerical accuracy, connecting this result to the constructions of Refs.~\cite{Rather2024,Bruzda2024}.

\begin{figure}[!tbp]
 \centering
 \resizebox{0.90\columnwidth}{!}{\begin{tikzpicture}[x=0.46cm,y=0.66cm]
\foreach \p in {0,1,2,3}{
  \node[clabel] at (-0.82,-\p) {$A_{\p}$};
  \draw[cwire] (-0.45,-\p) -- (10.35,-\p);
}
\node[cgate,minimum height=0.34cm] at (0.5,0) {$F$};
\draw[cvline] (1.5,0) -- (1.5,-2);
\node[cctrl] at (1.5,0) {};
\node[ctarg] at (1.5,-2) {};
\node[cgate,minimum height=0.34cm] at (2.5,-1) {$F$};
\draw[cvline] (3.5,-1) -- (3.5,-3);
\node[cctrl] at (3.5,-1) {};
\node[ctarg] at (3.5,-3) {};
\draw[cvline] (5.5,-2) -- (5.5,-3);
\node[cctrl] at (5.5,-2) {};
\node[ctarg] at (5.5,-3) {};
\node[cgate,minimum height=0.34cm] at (6.6,-2) {$F$};
\node[cgate,minimum width=0.62cm,minimum height=1.04cm,inner sep=1pt] at (7.8,-2.5) {$D^{(2)}$};
\node[cgate,minimum height=0.34cm] at (9,-2) {$F$};
\draw[cvline] (10,-2) -- (10,-3);
\node[cctrl] at (10,-2) {};
\node[ctarg] at (10,-3) {};
\draw[black!60,dashed,line width=0.5pt] (4.5,0.36) -- (4.5,-3.4);
\end{tikzpicture}
 }
 \caption{Alternative hybrid preparation circuit for $\AME{4}{6}$ with $4+5$ gates. Each wire represents a six-dimensional party. Both Fourier gates in $U_2$ act on $A_2$. The diagonal phases are given in Table~\ref{tab:angles46_216}.}
 \label{fig:ame46_216}
\end{figure}
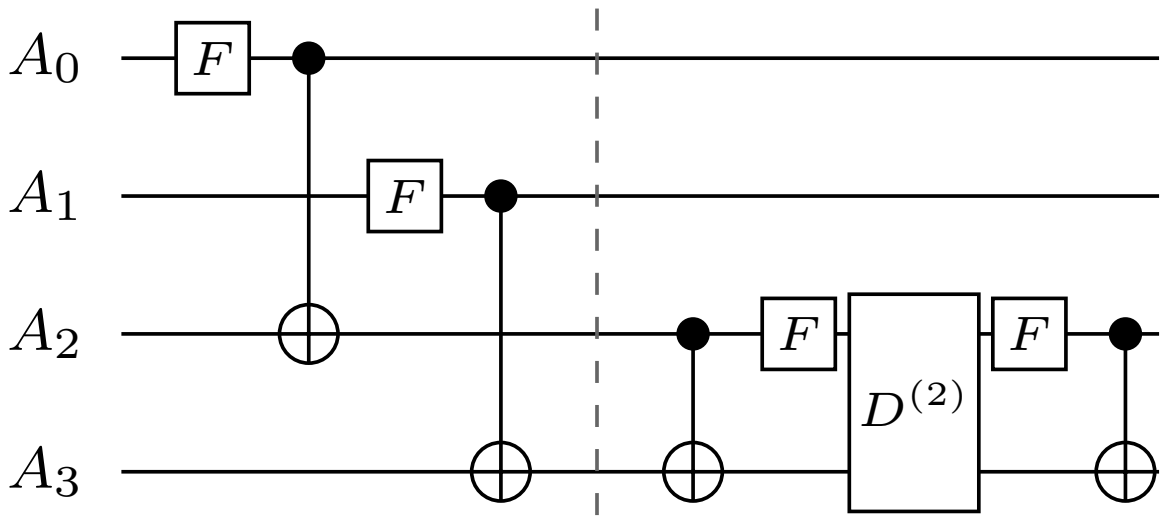

A second $4+5$-gate circuit, shown in Fig.~\ref{fig:ame46_216}, implements
\begin{equation}
 U_2=\SUM_{A_2\to A_3}\,F_{A_2}\,D^{(2)}_{A_2A_3}\,F_{A_2}\,\SUM_{A_2\to A_3},
 \label{eq:ame46_216_main}
\end{equation}
with the phases of $D^{(2)}$ given in Table~\ref{tab:angles46_216}. The resulting state has 216 nonzero amplitudes of unequal moduli and a maximum purity residual of $1.16\times10^{-17}$ across its three balanced cuts. Both representatives therefore satisfy our numerical AME criterion.

This circuit directly realizes the symmetric form of Rather's construction~\cite{Rather2024},
\begin{equation}
 U'[D]=\mathrm{CX}(F\otimes\id)D(F\otimes\id)\mathrm{CX},
\end{equation}
with $D=D^{(2)}$. Equivalently,
\begin{equation}
 U_2=U[D^{(2)}](F^2\otimes\id).
 \label{eq:ame46_216_biunimodular}
\end{equation}
Thus $U_2(F^\dagger\otimes F)=U[D^{(2)}](F\otimes F)$ has the same equal-modulus matrix structure as $U_1$, but with the phases of $D^{(2)}$. The 216-support state is therefore local-unitarily equivalent to a full-support representative with amplitudes of modulus $1/36$; the balanced-cut purity residuals are unchanged by these local transformations.

The optimized phase arrays of both diagonal gates satisfy the biunimodularity and weighted autocorrelation conditions of Ref.~\cite{Rather2024} to numerical accuracy, with deviations below $2.4\times10^{-8}$ in Fourier moduli and $2.4\times10^{-7}$ in the unnormalized autocorrelations. The nonzero block of the realigned diagonal operator $D^{(r)}$ is the phase-factor matrix $(e^{i\theta^{(r)}_{xy}})_{x,y=0}^{5}$. For both gates this matrix has rank six, so each diagonal gate has operator Schmidt rank six and cannot be written as a product of single-party gates. Further verification details are given in App.~\ref{app:ame46_details}.

The framework thus recovers two forms of the biunimodular construction without prescribing the target state or circuit. This does not establish local-unitary equivalence to any particular published representative. Fixed-phase constructions~\cite{Casas2026} also show that suitably chosen discrete gates can prepare $\AME{4}{6}$.

Table~\ref{tab:ame46compare} compares selected representatives from the literature, including the real construction made available by Rather~\cite{RatherRealRepository}, with the two circuits obtained here. Support and amplitude structure depend on the local basis.

\begin{table}[!tbp]
\centering
\caption{Selected $\AME{4}{6}$ representatives. Support refers to the displayed computational basis, out of 1296 amplitudes. Gate counts are given for our circuits only. A dash denotes an untabulated value.}
\label{tab:ame46compare}
\scriptsize\setlength{\tabcolsep}{3pt}
\begin{tabular}{@{}l r p{2.45cm}@{}}
\toprule
Representative & Support & Structure\\
\midrule
Golden~\cite{Rather2022} & 112 & Golden-ratio amplitudes\\
Bruzda and \.Zyczkowski~\cite{Bruzda2024} & 1296 & Sixth-root phases\\
Rather~\cite{Rather2024} & 1296 & Complex Hadamard form\\
Casas et al.~\cite{Casas2026} & 1296 & Equal moduli; fixed diagonal phases\\
Rather~\cite{RatherRealRepository} & -- & Real amplitudes\\
Pandya~\cite{Pandya2026} & 60 & Real amplitudes\\
Bruzda~\cite{Bruzda2026} & 60 & Real amplitudes\\
Hontarenko et al.~\cite{HontarenkoZyczkowski2026} & 96 & Real amplitudes\\
This work ($4+5$, $U_1$) & 1296 & Equal moduli\\
This work ($4+5$, $U_2$) & 216 & Unequal moduli\\
\bottomrule
\end{tabular}
\end{table}

\subsection{Extremal maximally entangled states}
\label{sec:eme}
\label{sec:eme_known}
\label{sec:two_rewards}

We next consider systems where AME states are known not to exist. Using the entanglement objective of Eq.~\eqref{eq:eme_objective}, the agent seeks states with the largest possible number of maximally mixed balanced reductions. When an exact count matches a proven upper bound, the state attains the quantum extremal number $\Qex$.

For four, seven and eight qubits, the framework recovers the known extremal counts of $4/6$, $32/35$ and $56/70$, respectively~\cite{Higuchi2000,Huber2017,Zhang2025}. For four qubits, the Bell-pair initialization already prepares an EME state; the agent also reaches the same count starting from a product state (App.~\ref{app:four_qubit_product}). For seven and eight qubits, representative Clifford circuits consist of $6+7$ and $8+6$ gates, respectively (Fig.~\ref{fig:circ_app}). A seven-qubit hybrid run with additional $X$ gates also attains 32 of 35 reductions starting from a product state.

For nine and ten qubits, the framework obtains counts of 112 out of 126 and 200 out of 252, respectively. During the preparation of this manuscript, these values were established as the exact quantum extremal numbers $\Qex^{(2)}(9)=112$ and $\Qex^{(2)}(10)=200$ in the revised preprint of Ref.~\cite{ZhangHanZhang2026Robust}. The agreement provides a further validation of the numerical framework. The same counts are recovered using Clifford+$T$ and hybrid gates, as summarized in Table~\ref{tab:eme_comparison}.

\begin{table}[!tbp]
    \centering
    \caption{Number of maximally mixed $\lfloor n/2\rfloor$-party reductions out of $\binom{n}{\lfloor n/2\rfloor}$ possible reductions, obtained using Clifford (C), Clifford+$T$ (C$+T$) and hybrid (H) gate sets, compared with the established quantum extremal numbers. The numerical counts use the purity-residual criterion.}
    \label{tab:eme_comparison}
    \setlength{\tabcolsep}{4pt}
    \begin{tabular}{ccccc}
        \toprule
        $n$ & C & C$+T$ & H & $\Qex^{(2)}(n)$ \\
        \midrule
        4  & $4/6$     & $4/6$     & $4/6$     & $4/6$     \\
        7  & $32/35$   & $32/35$   & $32/35$   & $32/35$   \\
        8  & $56/70$   & $56/70$   & $56/70$   & $56/70$   \\
        9  & $112/126$ & $112/126$ & $112/126$ & $112/126$ \\
        10 & $200/252$ & $200/252$ & $200/252$ & $200/252$ \\
        \bottomrule
    \end{tabular}
\end{table}

\subsection{Open Cases}
\label{sec:unknown_ame}

Having validated the framework against known AME constructions and established qubit extremal numbers, we extend the extremal-number investigation to higher local dimensions. We consider eight qutrits and eight four-level parties, for which the general quantum extremal numbers remain unknown.

\paragraph{Eight qutrits.}
\label{sec:eme83}

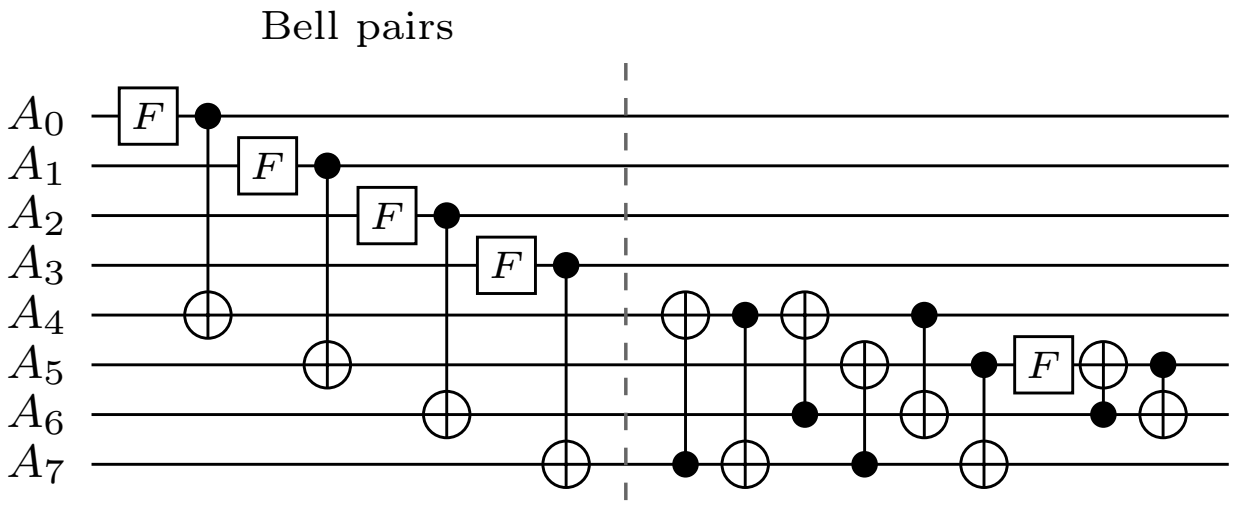
\begin{figure}[!tbp]
\centering
\resizebox{0.95\columnwidth}{!}{\begin{tikzpicture}[x=0.360cm,y=1cm]
\node[clabel] at (-0.828,-0.000) {$A_{0}$};
\draw[cwire] (-0.45,-0.000) -- (18.60,-0.000);
\node[clabel] at (-0.828,-0.300) {$A_{1}$};
\draw[cwire] (-0.45,-0.300) -- (18.60,-0.300);
\node[clabel] at (-0.828,-0.600) {$A_{2}$};
\draw[cwire] (-0.45,-0.600) -- (18.60,-0.600);
\node[clabel] at (-0.828,-0.900) {$A_{3}$};
\draw[cwire] (-0.45,-0.900) -- (18.60,-0.900);
\node[clabel] at (-0.828,-1.200) {$A_{4}$};
\draw[cwire] (-0.45,-1.200) -- (18.60,-1.200);
\node[clabel] at (-0.828,-1.500) {$A_{5}$};
\draw[cwire] (-0.45,-1.500) -- (18.60,-1.500);
\node[clabel] at (-0.828,-1.800) {$A_{6}$};
\draw[cwire] (-0.45,-1.800) -- (18.60,-1.800);
\node[clabel] at (-0.828,-2.100) {$A_{7}$};
\draw[cwire] (-0.45,-2.100) -- (18.60,-2.100);
\node[cgate,minimum height=0.34cm] at (0.50,-0.000) {$F$};
\draw[cvline] (1.50,-0.000) -- (1.50,-1.200);
\node[cctrl] at (1.50,-0.000) {};
\node[ctarg] at (1.50,-1.200) {};
\node[cgate,minimum height=0.34cm] at (2.50,-0.300) {$F$};
\draw[cvline] (3.50,-0.300) -- (3.50,-1.500);
\node[cctrl] at (3.50,-0.300) {};
\node[ctarg] at (3.50,-1.500) {};
\node[cgate,minimum height=0.34cm] at (4.50,-0.600) {$F$};
\draw[cvline] (5.50,-0.600) -- (5.50,-1.800);
\node[cctrl] at (5.50,-0.600) {};
\node[ctarg] at (5.50,-1.800) {};
\node[cgate,minimum height=0.34cm] at (6.50,-0.900) {$F$};
\draw[cvline] (7.50,-0.900) -- (7.50,-2.100);
\node[cctrl] at (7.50,-0.900) {};
\node[ctarg] at (7.50,-2.100) {};
\draw[cvline] (9.50,-2.100) -- (9.50,-1.200);
\node[cctrl] at (9.50,-2.100) {};
\node[ctarg] at (9.50,-1.200) {};
\draw[cvline] (10.50,-1.200) -- (10.50,-2.100);
\node[cctrl] at (10.50,-1.200) {};
\node[ctarg] at (10.50,-2.100) {};
\draw[cvline] (11.50,-1.800) -- (11.50,-1.200);
\node[cctrl] at (11.50,-1.800) {};
\node[ctarg] at (11.50,-1.200) {};
\draw[cvline] (12.50,-2.100) -- (12.50,-1.500);
\node[cctrl] at (12.50,-2.100) {};
\node[ctarg] at (12.50,-1.500) {};
\draw[cvline] (13.50,-1.200) -- (13.50,-1.800);
\node[cctrl] at (13.50,-1.200) {};
\node[ctarg] at (13.50,-1.800) {};
\draw[cvline] (14.50,-1.500) -- (14.50,-2.100);
\node[cctrl] at (14.50,-1.500) {};
\node[ctarg] at (14.50,-2.100) {};
\node[cgate,minimum height=0.34cm] at (15.50,-1.500) {$F$};
\draw[cvline] (16.50,-1.800) -- (16.50,-1.500);
\node[cctrl] at (16.50,-1.800) {};
\node[ctarg] at (16.50,-1.500) {};
\draw[cvline] (17.50,-1.500) -- (17.50,-1.800);
\node[cctrl] at (17.50,-1.500) {};
\node[ctarg] at (17.50,-1.800) {};
\draw[black!60, dashed, line width=0.6pt] (8.50,0.320) -- (8.50,-2.420);
\node[font=\scriptsize, text=black, anchor=south] at (4.00,0.300) {Bell pairs};
\end{tikzpicture}
}
\caption{Clifford preparation circuit for an eight-qutrit state with 66 of 70 four-party reductions maximally mixed. The dashed line separates the fixed initialization from the nine learned gates.}
\label{fig:eme83_circuit}
\end{figure}

Eight qutrits constitute the first qutrit system for which AME nonexistence is established~\cite{Huber2018shadow}. The agent obtains 33 of 35 maximally mixed balanced cuts using Clifford gates, corresponding to 66 of 70 four-party reductions. Figure~\ref{fig:eme83_circuit} shows the $8+9$-gate preparation circuit. Its cut count is exact and agrees with the stabilizer optimum established by Dahbi~\cite{Dahbi2026Tradeoffs}. Additional Clifford+$T$ and hybrid runs attain the same count according to the numerical criterion.

The exact Clifford witness establishes the lower bound for the general extremal number. Since $\AME{8}{3}$ does not exist and complementary four-party reductions have identical spectra, we obtain
\begin{equation}
    66\leq\Qex^{(3)}(8)\leq68.
    \label{eq:qex83_bound}
\end{equation}
The framework identifies 66 as a candidate value beyond the qubit setting; whether a non-stabilizer state can attain 68 remains open.

\paragraph{Eight four-level parties.}
\label{sec:eme84}

The existence of $\AME{8}{4}$ remains open~\cite{HuberWyderkaTable,Shi2026}. However, Clifford gates acting on the two constituent qubits of each party cannot prepare such a state from a stabilizer initial state, because the corresponding $[[8,0,5]]_4$ stabilizer code does not exist~\cite{Ball2025}. A product of two eight-qubit states cannot yield $\AME{8}{4}$ either, since $\AME{8}{2}$ does not exist~\cite{Helwig2013}.

The agent obtains 34 of 35 maximally mixed balanced cuts using wire-level Clifford gates, corresponding to 68 of 70 four-party reductions (Fig.~\ref{fig:circ84}). The $16+33$-gate circuit attains the stabilizer optimum. Additional Clifford+$T$ and hybrid runs also achieve 34 of 35 cuts. In the hybrid formulation, the 34-cut representative uses wire-level fixed gates and party-level diagonal gates. 
This establishes
\begin{equation}
    68\leq\Qex^{(4)}(8)\leq70.
    \label{eq:qex84_bound}
\end{equation}
The two possible values, 68 and 70, correspond to the nonexistence and existence of $\AME{8}{4}$, respectively. Any state attaining 70 must lie outside the constituent-qubit stabilizer family.

\subsection{Learning behaviour and circuit discovery}
\label{sec:dynamics}

Through repeated interactions with the environment, the RL
agent updates its policy to maximize the expected discounted
return (Eq.~\eqref{eq:return}). During training, the agent
 discovers multiple successful preparation circuits satisfying
the prescribed bipartite entanglement conditions, with
different lengths and gate compositions. The reward shaping,
terminal bonus, step penalty and discount factor can favour
the discovery of progressively shorter preparation circuits
(Sec.~\ref{sec:objectives}). Appendix~\ref{app:dynamics_curves} reports how successful circuit lengths
changed during training in two representative runs.
The shortest circuits obtained are not necessarily globally
optimal, since the search depends on the chosen action space,
initialization and finite training budget.

An interesting aspect of the learning process is the
selection of gates when the Clifford action space is extended
to include non-Clifford $T$ gates. Although successful circuits
may contain $T$ gates and prepare either stabilizer or
non-stabilizer states, the agent does not explicitly distinguish
between these classes of states. Its policy is instead guided
by the return associated with the preparation task. When the
desired entanglement properties can be attained more efficiently
using Clifford gates alone, the learned policy can favour such
circuits despite the availability of non-Clifford operations.
This is illustrated by the recovery of compact Clifford
circuits for $\AME{4}{3}$, $\AME{4}{4}$ and $\AME{6}{2}$
within the extended discrete action spaces. In particular,
for $\AME{4}{4}$, the agent discovers a circuit with 25 learned
gates, including four $T$ gates, and a considerably shorter
circuit with only four learned gates and no $T$ gates
(Fig.~\ref{fig:tgates}).

The recovery of minimal-support AME states is another
notable observation, although computational-basis support
is not explicitly constrained by the reward function.
The Bell-pair initialization already has support
$d^{\lfloor n/2\rfloor}$, which is preserved by
computational-basis permutations and diagonal gates.
The two extended discrete $\AME{4}{4}$ circuits, for
example, prepare states with supports of 64 and 16,
respectively, with the shorter circuit attaining minimal
support. However, circuit compactness and computational-basis
support are distinct properties, and no general relationship
between their respective minima is established. Indeed,
the two hybrid $\AME{4}{6}$ circuits have identical gate
counts but prepare states with supports of 1296 and 216,
respectively.

The introduction of continuously parameterized gates
provides additional flexibility in circuit discovery and
can yield more compact circuit representations. For instance,
the party-level hybrid search for $\AME{5}{4}$ yields a
circuit with 16 gates, compared with 40 gates in the
wire-level Clifford construction (Table~\ref{tab:master}).
These gate counts, however, correspond to different
elementary gate alphabets and do not necessarily reflect
their relative physical implementation costs.

Beyond circuit compactness, the discovery of multiple
successful preparation circuits through our RL framework
provides an opportunity to investigate different
representations and mathematical structures of AME and
EME states. Distinct circuits need not prepare distinct
quantum states or states belonging to different local-unitary
equivalence classes. Nevertheless, the analysis of these
circuits can reveal underlying mathematical constructions,
as illustrated by the recovery of the biunimodular
construction for $\AME{4}{6}$ to numerical accuracy,
without explicitly incorporating its mathematical
structure into the RL search.

\section{Conclusion}
\label{sec:conclusion}

In this work, we introduced a unified reinforcement learning
framework for the constructive discovery of AME and EME
states across different numbers of parties and local
dimensions. Rather than prescribing a target state or
a particular circuit ansatz, the search is guided by the
bipartite entanglement properties of the generated state.
Using discrete gate sets, the framework recovers known
AME states, while the hybrid discrete--continuous
formulation enables the discovery of more challenging
states such as $\AME{4}{6}$, along with explicit circuits
for their preparation.

The framework also extends naturally to cases where AME
states do not exist or their existence remains unresolved.
For the qubit systems investigated, the agent recovers
states attaining the known quantum extremal numbers,
including those established only recently. For eight
qutrits and eight four-level parties, the agent attains
the stabilizer optima of the respective register encodings,
providing lower bounds on the unrestricted quantum extremal
numbers, $66\leq\Qex^{(3)}(8)\leq68$ and
$68\leq\Qex^{(4)}(8)\leq70$, respectively.

The results also highlight the importance of action-space
and reward design. Theoretical results on the expressivity
of different gate sets could guide the design of action
spaces while retaining the advantages of efficient simulation
wherever possible. Similarly, suitably motivated reward
functions could guide the agent towards states with specific
mathematical or physical properties, such as real-valued
representatives of $\AME{4}{6}$, or incorporate measures
of nonlocal magic to search for AME states that are not
locally equivalent to stabilizer states.

The computational cost of quantum-state simulation and
RL training currently limits the system sizes and local
dimensions that can be investigated. While the Clifford
formulation benefits from efficient stabilizer simulation,
the exponential growth of the Hilbert space remains a
challenge for more general searches. 

Overall, these results establish a general numerical framework
for exploring multipartite entanglement and generating explicit
state-preparation circuits.
Further optimization of the framework could enable the
investigation of larger and unresolved systems, including the remaining $(8,d)$ cases such as $d=6$, and the mathematical structures
emerging from the circuits discovered by the RL agent could
guide theory and the development of new analytical constructions.

Beyond AME and EME discovery, the framework could be adapted,
with task-specific modifications to the reward function and
action space, to other quantum-computing problems, including
quantum error-correction code discovery, logical-state encoding,
and quantum gate synthesis and optimization
\cite{Nautrup2019optimizingquantum,Zen2025}.
Another promising direction is to move beyond relatively simple
actor--critic networks and investigate more expressive architectures,
such as convolutional neural networks and transformers, that may
better capture circuit structure, symmetries, and long-range
correlations. Previous work has demonstrated the utility of
convolutional architectures for reinforcement-learning-based
circuit optimization~\cite{FoselCircuit} and transformers for
quantum feedback control
\cite{Vaidhyanathan2026QuantumFeedbackTransformer}.
Whether these architectures can improve the scalability,
sample efficiency, and generalization of multipartite-state
discovery remains an important question for future investigation.

A further promising direction is to investigate what the
actor--critic agent learns through systematic input--output
analysis of its policy and value networks, building on recent
efforts to characterize representations learned by
reinforcement-learning agents \cite{Wang2024RLRepresenattions}.
Such an analysis could reveal latent patterns, symmetries,
and correlations in the learned representations, potentially
providing new insights into the mathematical structures
underlying multipartite entanglement.
Finally, the states prepared by RL could form inputs into
Sinkhorn-like algorithms to search for unknown AME or EME states.

\section{Acknowledgments}
 We acknowledge the use of computational facilities supported by a grant from the Mphasis F1 Foundation given to the Center for Quantum Information, Communication, and Computing (CQuICC). SD thanks Professor Prabha Mandayam, IIT Madras, for fruitful discussions. AS acknowledges support by the Department of Science and Technology, Govt. of India through the INSPIRE Faculty Award (DST/INSPIRE/04/2023/001486), by the Anusandhan National Research Foundation (ANRF), Govt. of India through the Prime Minister’s Early Career Research Grant (PMECRG) (ANRF/ECRG/2024/001160/PMS), and by IIT Madras through the New Faculty Initiation Grant (NFIG). AL acknowledges funding under the NQM project 
DST/QTC/NQM/QA/2026/01.

\section*{Data and Code Availability}
The numerical data and source code supporting the
findings of this study are available from the
corresponding author upon reasonable request.

\clearpage
\onecolumngrid
\appendix
\section{Gate conventions and supporting results}
\label{app:theory}

\subsection{Gate definitions and register encodings}
\label{app:gates}

\subsubsection{Pauli structures in prime-power dimensions}
\label{app:pauli_field}
The cyclic projective Pauli group in dimension $p^m$ contains an element of order $p^m$, whereas every nonidentity projective Pauli on $m$ prime-dimensional wires has order $p$. For $m>1$ these are different groups. In contrast, the finite-field Pauli group has a constituent-wire realization~\cite{Ketkar2006,Ball2025}. For $a,b,x\in\mathbb F_{p^m}$, define $X(a)\ket{x}=\ket{x+a}$ and $Z(b)\ket{x}=\omega_p^{\operatorname{tr}(bx)}\ket{x}$, where $\operatorname{tr}$ is the field trace to $\mathbb F_p$. Choose bases $\{\beta_j\}$ and $\{\gamma_j\}$ with $\operatorname{tr}(\beta_i\gamma_j)=\delta_{ij}$. With $x=\sum_j x_j\beta_j$, $a=\sum_j a_j\beta_j$, and $b=\sum_j b_j\gamma_j$, the identification $\ket{x}\leftrightarrow\bigotimes_j\ket{x_j}$ gives
\begin{equation}
 X(a)\simeq\bigotimes_j X_p^{a_j},\qquad Z(b)\simeq\bigotimes_j Z_p^{b_j}.
\end{equation}
This identification concerns the Pauli groups. The cyclic Fourier gate $F_{p^m}$ is defined in the $\mathbb Z_{p^m}$ basis.

\subsection{Universality and limitations of the action spaces}
\label{app:universality}
\subsubsection{Reachability and prime-wire Clifford resources}
\label{app:reachability}\label{app:prime_clifford}
For an alphabet $\mathcal G$ (including allowed indices and parameters), initial state $\ket{\psi_0}$ and maximum learned length $L$, the reachable set is
\begin{equation}
 \mathcal R_L(\psi_0,\mathcal G)=\{U_k\cdots U_1\ket{\psi_0}: U_j\in\mathcal G,\ 0\le k\le L\}.
 \label{eq:finite_reachable_set}
\end{equation}
Exact universality means that every unitary on the active register admits a finite gate decomposition up to global phase; approximate universality means that such decompositions approximate every unitary arbitrarily well in operator norm. A finite alphabet cannot be exactly universal in dimension greater than one, by countability. In the approximate statement the accuracy $\epsilon>0$ is arbitrary:
for each target $U$ there is a circuit $V$ with
$\min_\varphi\|U-e^{i\varphi}V\|_{\rm op}<\epsilon$.
This statement allows the gate count to depend on $U$ and $\epsilon$.
The episode cap $L$ fixes the search space, and the marginal tolerance
in Eq.~\eqref{eq:tolerances} tests the prepared state.

The implemented prime-wire $F_p,S_p$ generate the displacements: $S_2^2=Z_2$ for qubits, and $F_p^2S_pF_p^{-2}S_p^{-1}=Z_p$ for odd prime $p$; Fourier conjugation gives $X_p^{-1}$. Together with the Fourier rotation and phase shear, these generate the single-wire projective Clifford group~\cite{Hostens2005,Farinholt2014}. The full prime Clifford group plus a non-Clifford one-wire gate is approximately universal on that wire~\cite{Borda2026}. Connected same-prime controlled additions extend local universality to the active prime-wire register~\cite{BrylinskiBrylinski2002}.

\subsubsection{Six-level factorization obstruction}
\label{app:crt_obstruction}
For $d=6$, the Chinese remainder theorem (CRT) gives the local basis change
\begin{equation}
 P\ket{x}_6=\ket{x\bmod2}_2\otimes\ket{x\bmod3}_3,
 \qquad x=(3a+4b)\bmod6,
 \label{eq:crt_basis}
\end{equation}
where $a=x\bmod2$ and $b=x\bmod3$. Substitution into the gate definitions gives
\begin{align}
 PX_6P^\dagger&=X_2\otimes X_3,& PZ_6P^\dagger&=Z_2\otimes Z_3^{-1},\
 PF_6P^\dagger&=F_2\otimes F_3^\dagger,& PS_6P^\dagger&=S_2^\dagger\otimes Z_3S_3^\dagger.
 \label{eq:crt_gate_identities}
\end{align}
For example, the Fourier phase becomes $(-1)^{ac}\omega_3^{-be}$ for $x=3a+4b$, $y=3c+4e$, and the phase-gate entry becomes $(-i)^a\omega_3^{b^2}$. Controlled addition likewise becomes $\SUM_2\otimes\SUM_3$ after applying $P$ on both parties and regrouping the factors. These identities agree with the projective Clifford factorization in Ref.~\cite{Borda2026}.

Both the zero state and the aligned Bell pairs factor into binary and ternary sectors under this identification. Every circuit built solely from these cyclic gates therefore produces a product $\ket{\phi_2}\otimes\ket{\phi_3}$ in the regrouped basis. On any physical subset $A$, its reduction is $\rho_A^{(2)}\otimes\rho_A^{(3)}$; it is maximally mixed if and only if both factors are maximally mixed (trace over either factor). An $\AME{4}{6}$ or $\AME{7}{6}$ state of this form would require the nonexistent $\AME{4}{2}$ or $\AME{7}{2}$, respectively~\cite{Higuchi2000,Huber2017}. This obstruction is consistent with the cyclic stabilizer no-go~\cite{LooiGriffiths2011,Cha2026}; it also holds for non-Clifford gates that act separately on these same sectors. Ordinary-digit wires need not coincide with the sectors of Eq.~\eqref{eq:crt_basis}. For instance, a qubit $T_2$ acting on the ordinary digit $\lfloor x/3\rfloor$ has a rank-two phase array in the CRT coordinates, with rows $(1,t,1)$ and $(t,1,t)$, where $t=e^{i\pi/4}$.

The obstruction does not apply to arbitrary fixed discrete gates. For example, the cube-root phase array of Casas \emph{et al.}~\cite{CasasPreprint2025} gives an exact $\AME{4}{6}$ witness in the five-learned-gate circuit of Eq.~\eqref{eq:ame46_learned_main} after arranging its exponent array $L$ in cyclic labels: $K_{xy}=L_{h(x),h(y)}$, $h(x)=3(x\bmod2)+(x\bmod3)$. The entries of $6U$ are $\zeta_6^{ik+j\ell+2K_{(i+j)\bmod6,(\ell-k)\bmod6}}$ for input $(i,j)$ and output $(k,\ell)$, with $\zeta_6=e^{\pi i/3}$. The three unnormalized Gram matrices equal $36\id$ in exact arithmetic over $\mathbb Z[\omega_3]$. This is a literature-based witness, not an additional RL discovery.

\subsubsection{Mixed-dimensional controlled addition}
\begin{equation}
 \SUM_{i\to j}\ket{a}_{q_i}\ket{b}_{q_j}=\ket{a}_{q_i}\ket{(b+a)\bmod q_j}_{q_j}.
 \label{eq:mixed_wire_sum}
\end{equation}
The operation is unitary because each control value induces a permutation of the target basis. For a qubit control and qutrit target, writing the gate as $C_{2,3}$ gives
\begin{equation}
 C_{2,3}(\id_2\otimes Z_3^{-1})C_{2,3}^\dagger=\operatorname{diag}(1,\omega_3)\otimes Z_3^{-1}.
 \label{eq:mixed_sum_kickback}
\end{equation}
The first factor is not a qubit Pauli, so $C_{2,3}$ is non-Clifford for the product Pauli group. Multiplication by $\id\otimes Z_3$ isolates a non-Clifford qubit phase: conjugating $X_2$ gives off-diagonal weights whose ratio is $\omega_3^{\pm2}$, not $\pm1$. The full local prime Clifford groups and the intra-party mixed addition give single-party approximate universality~\cite{Borda2026}. Two same-direction interparty additions between corresponding prime wires realize the logical $\SUM_6$ under the tensor-factor identification above; together with the single-party resources this gives approximate universality on the active parties~\cite{Borda2026}. These statements require the indicated generators and unrestricted length. In the ordinary-digit encoding $x=3a+b$, the same mixed addition sends the cyclic labels $2,5$ to $2,3$, so a CRT-sector product superposition can become entangled across sectors.

\subsubsection{Hybrid gates and diagonal factorization}
\label{app:diagonal_factorization}
For even $d$, arbitrary single-party unitaries admit a decomposition with $6d$ Fourier and $6d+1$ arbitrary diagonal gates~\cite{LopezPastor2021}. With suitable entangling $\SUM$ couplings, these resources are exactly universal on the active parties at unrestricted length~\cite{BrylinskiBrylinski2002}; two-party diagonals supply additional direct phase couplings in short circuits.

For a two-subsystem diagonal gate $D=\sum_{x,y}P_{xy}\ket{x}\bra{x}\otimes\ket{y}\bra{y}$, $P_{xy}=e^{i\theta_{xy}}$, the diagonal projectors are Hilbert--Schmidt orthonormal. A singular-value decomposition of $P$ therefore gives an operator Schmidt decomposition of $D$, so its operator Schmidt rank is $\operatorname{rank}P$. Rank one is equivalent to $P_{xy}=a_x b_y$ and hence to a product of local diagonals. The same test on internal factors of a six-level party uses $P_{ab}=e^{i\theta_{(3a+4b)\bmod6}}$. General diagonal gates need not have rank one in this basis and can thus couple the two sectors even when the gate acts on only one physical party.

\subsection{Eight-ququart stabilizer class}
\label{app:ququart_scope}
The finite-field Pauli identification of App.~\ref{app:pauli_field} applies to additive stabilizers on two qubits per party~\cite{Ball2025}. A four-uniform eight-ququart stabilizer state would give an $[[8,0,5]]_4$ code; Ref.~\cite{Ball2025} excludes this code, including additive codes that are not $\mathbb F_4$-linear. Since the balanced cuts occur in complementary pairs, the exact $34/35$ Clifford witness is optimal within this stabilizer class, without resolving unrestricted $\AME{8}{4}$ existence.

\section{Learning and optimization}
\label{app:learning}

\subsection{Reinforcement-learning implementation}
\label{app:rl}

We use PPO and generalized advantage estimation~\cite{Schulman2017,Schulman2016}. In the available implementation, a time-limit truncation bootstraps from the critic's value at the final observation before reset. A goal termination has zero bootstrap value. Both events end the advantage trace~\cite{Pardo2018}. The default critic target uses the old value plus the batch-normalized advantage clipped to $[-10,10]$. We use Adam and clip the gradient norm at $0.5$.

\emph{Discrete observations.} For $k=\lfloor n/2\rfloor$, define the normalized negative log-purity $\eta_S=-\ln\Tr(\rho_S^2)/(k\ln d)$, clipped to $[0,1]$ numerically. The action-specific observation is
\begin{equation}
 o_t=\left(\{\eta_S\}_{S\in\cuts_n},\frac{t}{L},\frac{N_t}{M_n},\frac{N_t^{\rm best}}{M_n},\frac{h_t}{L},\{f_t(a)\}_{a\in\mathcal A}\right),
\end{equation}
where $L$ is the learned-gate limit, $N_t$ and $N_t^{\rm best}$ are the current and episode-best cut counts, and $h_t$ is the number of steps since the last count improvement. These features include all balanced cuts, including the protected cut. Each action vector $f_t(a)$ contains a six-component family encoding $(X,Z,F,S,T,\SUM)$, cross-party and repeated-action indicators, and three further features. In the per-action mode these are
\begin{equation}
\left(\frac{4}{M_n}\sum_{S\in\mathcal B(a)}(1-\chi_S),\quad
\frac{\sum_{S\in\mathcal B(a)}(1-\eta_S)}{\max(1,|\mathcal B(a)|)},\quad
\frac{4}{M_n}\sum_{S\in\mathcal B(a)}\chi_S\right),
\end{equation}
where $\mathcal B(a)$ contains cuts crossed by $a$ and $\chi_S$ indicates a cut satisfying the environment's maximal-mixing threshold. With one-step lookahead these three entries are instead $4(N_t^{(a)}-N_t)/M_n$, $4(N_t^{(a)}-N_t^{\rm best})/M_n$ and $8(\bar\eta^{(a)}-\bar\eta)$, obtained by evaluating candidate gates. Here superscript $(a)$ denotes the candidate next state and $\bar\eta$ is the mean of the observation scores. Party-local gates leave these cut diagnostics unchanged. Lookahead uses simulator information; the per-action mode does not simulate candidate gates. Supported Clifford circuits use finite-field tableau ranks (App.~\ref{app:exact_ranks}); other circuits use state-vector simulation.

The global features and the concatenated global/action features are embedded by two separate networks, each with two 32-unit hidden layers and $\tanh$ activations in the standard configuration. A shared linear head gives each action logit $\ell_t(a)$ and
\begin{equation}
\pi_\theta(a\mid o_t)=\frac{e^{\ell_t(a)}}{\sum_{b\in\mathcal A}e^{\ell_t(b)}}.
\label{eq:policy_softmax}
\end{equation}
The critic uses the global embedding and the mean of the action embeddings, followed by one hidden layer and a scalar output. The observations compress the state and circuit into entanglement and gate features.

\emph{Hybrid observations.} The compact observation is
\begin{equation}
 o_t^{\rm hyb}=\left(\{\sigma_S\}_{S\in\cuts_n},\{\sigma_{\{i\}}\}_{i=1}^n,\frac{t}{L},\left\{\frac{c_f(t)}{L}\right\}_{f\in\mathcal F},\mathbf e(a_{t-1})\right),
\end{equation}
where $\sigma_R$ is the logarithmic purity-residual score of Eq.~\eqref{eq:eme_objective} evaluated using ideal purity $d^{-|R|}$, $c_f$ counts gates of family $f$ and $\mathbf e$ is the preceding-action one-hot vector (zero initially). The available source tracks 18 gate-family slots, including unused families; the flagship has seven available actions and a 33-component observation. Its actor and critic share two 512-unit hidden layers with $\tanh$ activations. Tables~\ref{tab:hyper} and \ref{tab:recorded_ppo} give the default and recorded settings.

\subsection{Hyperparameters}
The default classes use the Hilbert-space dimension $D$ of the simulated register, equal to $d^n$ for the searches reported here. Table~\ref{tab:hyper} gives the base values. The shared per-gate scorer uses learning rate $3\times10^{-4}$ and four optimizer passes, retaining the size-dependent discount, entropy schedule and minibatch. Discrete per-gate runs default to 32 parallel environments. The discrete length rule is $\min\{400,\max(26,2W(W+1))\}$ for $W$ wires, and the hybrid rule is $\max(8,3n)$. These rules supply defaults that the experiment commands can override.

\begin{table}[!tbp]
\centering
\caption{Size-dependent PPO defaults. Each size class uses clipping $0.1$, GAE parameter $0.95$, a 64-step rollout per environment, and two 512-unit hidden layers for the compact MLP. The default terminal bonus is 50.}
\label{tab:hyper}
\small\setlength{\tabcolsep}{6pt}
\begin{tabular}{@{}lcccc@{}}
\toprule
$D$ & $<10^3$ & $[10^3,2\times10^4)$ & $[2\times10^4,10^5)$ & $\ge10^5$\\
\midrule
Learning rate & $10^{-4}$ & $8\times10^{-5}$ & $5\times10^{-5}$ & $3\times10^{-5}$\\
Discount $\gamma$ & .990 & .995 & .997 & .998\\
Entropy coefficient, initial & .02 & .02 & .01 & .005\\
Entropy coefficient, final & .002 & .002 & .001 & .0005\\
Optimizer passes & 10 & 10 & 8 & 8\\
Minibatch & 256 & 256 & 512 & 512\\
\bottomrule
\end{tabular}
\end{table}

Table~\ref{tab:recorded_ppo} gives selected Bell-pair-start campaign settings. The discrete runs use the per-gate policy with one-step lookahead, while the six-level hybrid runs use the compact MLP and up to 150 L-BFGS iterations per gate. Both use the count objective on the logarithmic residual basis. The discrete examples use new-best shaping and the hybrid examples use signed changes between consecutive steps. 

\begin{table}[!tbp]
\centering
\caption{Selected resolved seed-0 settings from the campaign records. All use learning rate $3\times10^{-4}$ and minibatches of 256. Episode budgets are scheduled values.}
\label{tab:recorded_ppo}
\small
\begin{tabular}{@{}lcccc@{}}
\toprule
 & $(4,3)$ Clifford & $(4,4)$ Clifford+$T$ & \multicolumn{2}{c}{$(4,6)$ hybrid}\\
 & & & full-support circuit & length study\\
\midrule
Discount $\gamma$ & .990 & .990 & .995 & .995\\
Entropy coefficient, initial/final & .02/.002 & .02/.002 & .04/.004 & .04/.004\\
Rollout steps per environment & 64 & 64 & 128 & 128\\
Optimizer passes & 4 & 4 & 10 & 10\\
Learned-gate limit & 40 & 144 & 12 & 12\\
Episode budget & 20,000 & 20,000 & 5,000 & 5,000\\
\bottomrule
\end{tabular}
\end{table}

\subsection{Reward variants}
\label{app:rewards}

We varied the per-cut score, its aggregation over cuts and the way successive values enter the step reward. The code supports the logarithmic residual score $\sigma_S$ of Eq.~\eqref{eq:eme_objective}, normalized linear entropy $s_S=1-\Delta_S/(1-d^{-k})$, and normalized von Neumann entropy $b_S=H_{\mathrm{VN}}(\rho_S)/(k\ln d)$. The linear score changes proportionally to $\Delta_S$. The logarithmic score increases by $1/16$ for every decade of improvement above its $10^{-16}$ floor. At the nominal $10^{-12}$ purity-residual threshold it equals $3/4$.

\begin{table}[!tbp]
\centering
\caption{Implemented aggregations over the $M'$ scored cuts. Here $u_S$ denotes the chosen per-cut score, $\bar u$ its mean, and $q=N'/M'$ the fraction of passing cuts under the configured screening rule.}
\label{tab:reward_variants}
\small
\begin{tabular}{@{}lp{0.27\linewidth}p{0.47\linewidth}@{}}
\toprule
Option & State objective & Effect \\
\midrule
\texttt{maxmin} & $\min_S u_S$ & Targets the least entangled scored cut. \\
\texttt{loggap} & $\min_S\sigma_S$ & Worst-cut objective expressed in logarithmic residual units. \texttt{loggap} and \texttt{maxmin} use the same minimum routine on a common score basis. \\
\texttt{mean} & $\bar u$ & A normalized sum. Improvements on one cut can compensate losses on others. \\
\texttt{softmin} & $-\beta^{-1}\ln\big(M'^{-1}\sum_S e^{-\beta u_S}\big)$ & Smooth minimum with upward bias at most $\ln(M')/\beta$. \\
\texttt{eme} & $\bar u+\beta q$ & Weighted sum of the mean score and the passing-cut fraction. \\
\texttt{qex} & $q+w\bar u$ & Prioritizes the count with the scaled coefficient of Eq.~\eqref{eq:eme_objective}. \\
\bottomrule
\end{tabular}
\end{table}

For a common score threshold and $M'>1$, gaining a passing cut increases at least one entry when the two score lists are sorted and compared in order. Each of the other $M'-1$ entries can decrease by at most one. Thus $\beta>M'-1$ in \texttt{eme} or $0\leq w<1/(M'-1)$ in \texttt{qex} suffices for strict ordering by count. The automatically scaled $w=1/[2\max(M'-1,1)]$ meets this condition. The single-cut case follows directly by monotonicity. Some earlier fixed weights fall outside this sufficient range. The final count uses the circuit's independently verified reductions.

The archived seed-0 discrete $\AME{4}{3}$ checks with \texttt{maxmin}, \texttt{loggap} and \texttt{qex} used the purity-gap basis and retained the same successful 25-gate sequence in the first episode. These runs establish agreement on that example. A different historical run on four qubits used \texttt{maxmin} with the von Neumann basis through episode $10^4$, then switched to \texttt{qex}. Replay of episode 1560 in the worst-cut phase gives $b_{\min}=0.854691$ and zero passing cuts. Replay of episode 10001 in the count phase gives $b_{\min}=0.5$ and two of the three cuts maximally mixed.

The implementation supports rewards based on the current objective, the signed change from the previous step, and positive improvement over a reference value. In the discrete peak-reward formulation, positive increments before the step cost and terminal bonus telescope to the episode-best objective minus its initial value. In the hybrid implementation the reference for the positive-increment variant is the preceding objective, so recovering from a decline can earn another increment. The signed-change variant adds the terminal bonus without a step cost. The hybrid phase optimizer has its own choices, \texttt{sum} and \texttt{logsum} (App.~\ref{app:refine}).

\subsection{Continuous refinement}
\label{app:refine}

In the hybrid search, each selected gate is followed by joint L-BFGS refinement~\cite{Liu1989} of all diagonal phases in the current circuit, minimizing the configured loss over the scored cuts. The iteration budget is configurable. The reference defaults are 600, 400, 200 or 100 L-BFGS iterations for $D\le10^4$, $10^4<D\le10^5$, $10^5<D\le10^6$, and $D>10^6$, respectively. Earlier phases initialize the next optimization; new phases are initialized according to the run configuration (random or zero). Gradients are obtained by automatic differentiation. The two implemented refinement losses are the summed residual in Eq.~\eqref{eq:continuous_loss} and the logarithmic loss
\begin{equation}
\mathcal L_{\log}(\boldsymbol\theta)=\sum_{S\in\cuts_n'}\ln[\max(\Delta_S(\boldsymbol\theta),0)+\tau],\qquad \tau=10^{-12},
\end{equation}
which assigns greater weight to reductions with smaller residuals. The phase optimizer and the PPO policy use separate objectives. The available implementation uses a strong-Wolfe line search, history size 100, gradient tolerance $10^{-18}$ and function-change tolerance $10^{-20}$. 

\subsection{Learning dynamics}
\label{app:dynamics_curves}

A $\AME{6}{2}$ training run started from the product state with discrete
Clifford and $T$ gates. We independently replayed the successful
terminal circuits. The median length among these circuits is 45 gates
in the first half of the run and 13 in the second half.
The shortest verified sequence in this run uses 12 gates.

The separate Bell-pair-start $\AME{4}{6}$ length study records a
decrease in median successful length from 12 to 9 learned gates
between the first and last tenths of the run. Its retained five-gate
checkpoint at episode 2132 prepares the 216-support state in
Fig.~\ref{fig:ame46_216}. It is among the shortest recorded circuits
in that run.

\section{Discovered states and circuits}
\label{app:toolbox}
\label{app:state_data}
\label{app:circuits}

This appendix gives supporting calculations and representative circuits for Sec.~\ref{sec:results}. Circuits are read from left to right from the all-zero state, with fixed initialization separated by a dashed line. All cut counts refer to complete physical parties.

\subsection{Representative AME constructions}
\label{app:known_circuits}

\begin{figure*}[!tb]
\centering
\begin{minipage}[t]{.24\linewidth}\centering\textbf{(a)}\par\smallskip\resizebox{\linewidth}{!}{\begin{tikzpicture}[x=0.360cm,y=1cm]
\node[clabel] at (-0.828,-0.000) {$A_{0}$};
\draw[cwire] (-0.45,-0.000) -- (9.60,-0.000);
\node[clabel] at (-0.828,-0.300) {$A_{1}$};
\draw[cwire] (-0.45,-0.300) -- (9.60,-0.300);
\node[clabel] at (-0.828,-0.600) {$A_{2}$};
\draw[cwire] (-0.45,-0.600) -- (9.60,-0.600);
\node[clabel] at (-0.828,-0.900) {$A_{3}$};
\draw[cwire] (-0.45,-0.900) -- (9.60,-0.900);
\node[clabel] at (-0.828,-1.200) {$A_{4}$};
\draw[cwire] (-0.45,-1.200) -- (9.60,-1.200);
\node[cgate,minimum height=0.34cm] at (0.50,-0.000) {$F$};
\draw[cvline] (1.50,-0.000) -- (1.50,-0.600);
\node[cctrl] at (1.50,-0.000) {};
\node[ctarg] at (1.50,-0.600) {};
\node[cgate,minimum height=0.34cm] at (2.50,-0.300) {$F$};
\draw[cvline] (3.50,-0.300) -- (3.50,-0.900);
\node[cctrl] at (3.50,-0.300) {};
\node[ctarg] at (3.50,-0.900) {};
\draw[cvline] (5.50,-0.900) -- (5.50,-1.200);
\node[cctrl] at (5.50,-0.900) {};
\node[ctarg] at (5.50,-1.200) {};
\node[cgate,minimum height=0.34cm] at (6.50,-0.900) {$F$};
\draw[cvline] (7.50,-0.900) -- (7.50,-0.600);
\node[cctrl] at (7.50,-0.900) {};
\node[ctarg] at (7.50,-0.600) {};
\draw[cvline] (8.50,-0.600) -- (8.50,-1.200);
\node[cctrl] at (8.50,-0.600) {};
\node[ctarg] at (8.50,-1.200) {};
\draw[black!60, dashed, line width=0.6pt] (4.50,0.320) -- (4.50,-1.520);
\node[font=\scriptsize, text=black, anchor=south] at (2.00,0.300) {Bell pairs};
\end{tikzpicture}
}\end{minipage}
\hfill
\begin{minipage}[t]{.24\linewidth}\centering\textbf{(b)}\par\smallskip\resizebox{\linewidth}{!}{\begin{tikzpicture}[x=0.360cm,y=1cm]
\node[clabel] at (-0.828,-0.000) {$A_{0}$};
\draw[cwire] (-0.45,-0.000) -- (9.60,-0.000);
\node[clabel] at (-0.828,-0.300) {$A_{1}$};
\draw[cwire] (-0.45,-0.300) -- (9.60,-0.300);
\node[clabel] at (-0.828,-0.600) {$A_{2}$};
\draw[cwire] (-0.45,-0.600) -- (9.60,-0.600);
\node[clabel] at (-0.828,-0.900) {$A_{3}$};
\draw[cwire] (-0.45,-0.900) -- (9.60,-0.900);
\node[clabel] at (-0.828,-1.200) {$A_{4}$};
\draw[cwire] (-0.45,-1.200) -- (9.60,-1.200);
\node[cgate,minimum height=0.34cm] at (0.50,-0.000) {$F$};
\draw[cvline] (1.50,-0.000) -- (1.50,-0.600);
\node[cctrl] at (1.50,-0.000) {};
\node[ctarg] at (1.50,-0.600) {};
\node[cgate,minimum height=0.34cm] at (2.50,-0.300) {$F$};
\draw[cvline] (3.50,-0.300) -- (3.50,-0.900);
\node[cctrl] at (3.50,-0.300) {};
\node[ctarg] at (3.50,-0.900) {};
\draw[cvline] (5.50,-0.900) -- (5.50,-1.200);
\node[cctrl] at (5.50,-0.900) {};
\node[ctarg] at (5.50,-1.200) {};
\draw[cvline] (6.50,-0.600) -- (6.50,-1.200);
\node[cctrl] at (6.50,-0.600) {};
\node[ctarg] at (6.50,-1.200) {};
\node[cgate,minimum height=0.34cm] at (7.50,-0.900) {$F$};
\draw[cvline] (8.50,-0.900) -- (8.50,-0.600);
\node[cctrl] at (8.50,-0.900) {};
\node[ctarg] at (8.50,-0.600) {};
\draw[black!60, dashed, line width=0.6pt] (4.50,0.320) -- (4.50,-1.520);
\node[font=\scriptsize, text=black, anchor=south] at (2.00,0.300) {Bell pairs};
\end{tikzpicture}
}\end{minipage}
\hfill
\begin{minipage}[t]{.42\linewidth}\centering\textbf{(c)}\par\smallskip\resizebox{\linewidth}{!}{\begin{tikzpicture}[x=0.360cm,y=1cm]
\node[clabel] at (-0.828,-0.000) {$A_{0}$};
\draw[cwire] (-0.45,-0.000) -- (13.60,-0.000);
\node[clabel] at (-0.828,-0.300) {$A_{1}$};
\draw[cwire] (-0.45,-0.300) -- (13.60,-0.300);
\node[clabel] at (-0.828,-0.600) {$A_{2}$};
\draw[cwire] (-0.45,-0.600) -- (13.60,-0.600);
\node[clabel] at (-0.828,-0.900) {$A_{3}$};
\draw[cwire] (-0.45,-0.900) -- (13.60,-0.900);
\node[clabel] at (-0.828,-1.200) {$A_{4}$};
\draw[cwire] (-0.45,-1.200) -- (13.60,-1.200);
\node[clabel] at (-0.828,-1.500) {$A_{5}$};
\draw[cwire] (-0.45,-1.500) -- (13.60,-1.500);
\node[clabel] at (-0.828,-1.800) {$A_{6}$};
\draw[cwire] (-0.45,-1.800) -- (13.60,-1.800);
\node[cgate,minimum height=0.34cm] at (0.50,-0.000) {$F$};
\draw[cvline] (1.50,-0.000) -- (1.50,-0.900);
\node[cctrl] at (1.50,-0.000) {};
\node[ctarg] at (1.50,-0.900) {};
\node[cgate,minimum height=0.34cm] at (2.50,-0.300) {$F$};
\draw[cvline] (3.50,-0.300) -- (3.50,-1.200);
\node[cctrl] at (3.50,-0.300) {};
\node[ctarg] at (3.50,-1.200) {};
\node[cgate,minimum height=0.34cm] at (4.50,-0.600) {$F$};
\draw[cvline] (5.50,-0.600) -- (5.50,-1.500);
\node[cctrl] at (5.50,-0.600) {};
\node[ctarg] at (5.50,-1.500) {};
\draw[cvline] (7.50,-1.200) -- (7.50,-0.900);
\node[cctrl] at (7.50,-1.200) {};
\node[ctarg] at (7.50,-0.900) {};
\draw[cvline] (7.50,-1.500) -- (7.50,-1.800);
\node[cctrl] at (7.50,-1.500) {};
\node[ctarg] at (7.50,-1.800) {};
\node[cgate,minimum height=0.34cm] at (8.50,-1.500) {$F$};
\draw[cvline] (9.50,-0.900) -- (9.50,-1.800);
\node[cctrl] at (9.50,-0.900) {};
\node[ctarg] at (9.50,-1.800) {};
\draw[cvline] (10.50,-1.500) -- (10.50,-1.200);
\node[cctrl] at (10.50,-1.500) {};
\node[ctarg] at (10.50,-1.200) {};
\draw[cvline] (11.50,-0.900) -- (11.50,-1.500);
\node[cctrl] at (11.50,-0.900) {};
\node[ctarg] at (11.50,-1.500) {};
\draw[cvline] (12.50,-1.200) -- (12.50,-1.800);
\node[cctrl] at (12.50,-1.200) {};
\node[ctarg] at (12.50,-1.800) {};
\draw[black!60, dashed, line width=0.6pt] (6.50,0.320) -- (6.50,-2.120);
\node[font=\scriptsize, text=black, anchor=south] at (3.00,0.300) {Bell pairs};
\end{tikzpicture}
}\end{minipage}
\par\medskip
\begin{minipage}[t]{.43\linewidth}\centering\textbf{(d)}\par\smallskip\resizebox{\linewidth}{!}{\begin{tikzpicture}[x=0.360cm,y=1cm]
\node[clabel] at (-0.828,-0.000) {$A_{0}$};
\draw[cwire] (-0.45,-0.000) -- (15.60,-0.000);
\node[clabel] at (-0.828,-0.300) {$A_{1}$};
\draw[cwire] (-0.45,-0.300) -- (15.60,-0.300);
\node[clabel] at (-0.828,-0.600) {$A_{2}$};
\draw[cwire] (-0.45,-0.600) -- (15.60,-0.600);
\node[clabel] at (-0.828,-0.900) {$A_{3}$};
\draw[cwire] (-0.45,-0.900) -- (15.60,-0.900);
\node[clabel] at (-0.828,-1.200) {$A_{4}$};
\draw[cwire] (-0.45,-1.200) -- (15.60,-1.200);
\node[clabel] at (-0.828,-1.500) {$A_{5}$};
\draw[cwire] (-0.45,-1.500) -- (15.60,-1.500);
\node[clabel] at (-0.828,-1.800) {$A_{6}$};
\draw[cwire] (-0.45,-1.800) -- (15.60,-1.800);
\node[clabel] at (-0.828,-2.100) {$A_{7}$};
\draw[cwire] (-0.45,-2.100) -- (15.60,-2.100);
\node[cgate,minimum height=0.34cm] at (0.50,-0.000) {$F$};
\draw[cvline] (1.50,-0.000) -- (1.50,-1.200);
\node[cctrl] at (1.50,-0.000) {};
\node[ctarg] at (1.50,-1.200) {};
\node[cgate,minimum height=0.34cm] at (2.50,-0.300) {$F$};
\draw[cvline] (3.50,-0.300) -- (3.50,-1.500);
\node[cctrl] at (3.50,-0.300) {};
\node[ctarg] at (3.50,-1.500) {};
\node[cgate,minimum height=0.34cm] at (4.50,-0.600) {$F$};
\draw[cvline] (5.50,-0.600) -- (5.50,-1.800);
\node[cctrl] at (5.50,-0.600) {};
\node[ctarg] at (5.50,-1.800) {};
\node[cgate,minimum height=0.34cm] at (6.50,-0.900) {$F$};
\draw[cvline] (7.50,-0.900) -- (7.50,-2.100);
\node[cctrl] at (7.50,-0.900) {};
\node[ctarg] at (7.50,-2.100) {};
\draw[cvline] (9.50,-2.100) -- (9.50,-1.500);
\node[cctrl] at (9.50,-2.100) {};
\node[ctarg] at (9.50,-1.500) {};
\draw[cvline] (10.50,-1.200) -- (10.50,-2.100);
\node[cctrl] at (10.50,-1.200) {};
\node[ctarg] at (10.50,-2.100) {};
\draw[cvline] (11.50,-1.500) -- (11.50,-1.200);
\node[cctrl] at (11.50,-1.500) {};
\node[ctarg] at (11.50,-1.200) {};
\draw[cvline] (12.50,-1.800) -- (12.50,-1.500);
\node[cctrl] at (12.50,-1.800) {};
\node[ctarg] at (12.50,-1.500) {};
\draw[cvline] (13.50,-2.100) -- (13.50,-1.800);
\node[cctrl] at (13.50,-2.100) {};
\node[ctarg] at (13.50,-1.800) {};
\draw[cvline] (14.50,-1.500) -- (14.50,-2.100);
\node[cctrl] at (14.50,-1.500) {};
\node[ctarg] at (14.50,-2.100) {};
\draw[black!60, dashed, line width=0.6pt] (8.50,0.320) -- (8.50,-2.420);
\node[font=\scriptsize, text=black, anchor=south] at (4.00,0.300) {Bell pairs};
\end{tikzpicture}
}\end{minipage}
\hfill
\begin{minipage}[t]{.53\linewidth}\centering\textbf{(e)}\par\smallskip\resizebox{\linewidth}{!}{\begin{tikzpicture}[x=0.360cm,y=1cm]
\node[clabel] at (-0.828,-0.000) {$A_{0}$};
\draw[cwire] (-0.45,-0.000) -- (19.60,-0.000);
\node[clabel] at (-0.828,-0.300) {$A_{1}$};
\draw[cwire] (-0.45,-0.300) -- (19.60,-0.300);
\node[clabel] at (-0.828,-0.600) {$A_{2}$};
\draw[cwire] (-0.45,-0.600) -- (19.60,-0.600);
\node[clabel] at (-0.828,-0.900) {$A_{3}$};
\draw[cwire] (-0.45,-0.900) -- (19.60,-0.900);
\node[clabel] at (-0.828,-1.200) {$A_{4}$};
\draw[cwire] (-0.45,-1.200) -- (19.60,-1.200);
\node[clabel] at (-0.828,-1.500) {$A_{5}$};
\draw[cwire] (-0.45,-1.500) -- (19.60,-1.500);
\node[clabel] at (-0.828,-1.800) {$A_{6}$};
\draw[cwire] (-0.45,-1.800) -- (19.60,-1.800);
\node[clabel] at (-0.828,-2.100) {$A_{7}$};
\draw[cwire] (-0.45,-2.100) -- (19.60,-2.100);
\node[clabel] at (-0.828,-2.400) {$A_{8}$};
\draw[cwire] (-0.45,-2.400) -- (19.60,-2.400);
\node[cgate,minimum height=0.34cm] at (0.50,-0.000) {$F$};
\draw[cvline] (1.50,-0.000) -- (1.50,-1.200);
\node[cctrl] at (1.50,-0.000) {};
\node[ctarg] at (1.50,-1.200) {};
\node[cgate,minimum height=0.34cm] at (2.50,-0.300) {$F$};
\draw[cvline] (3.50,-0.300) -- (3.50,-1.500);
\node[cctrl] at (3.50,-0.300) {};
\node[ctarg] at (3.50,-1.500) {};
\node[cgate,minimum height=0.34cm] at (4.50,-0.600) {$F$};
\draw[cvline] (5.50,-0.600) -- (5.50,-1.800);
\node[cctrl] at (5.50,-0.600) {};
\node[ctarg] at (5.50,-1.800) {};
\node[cgate,minimum height=0.34cm] at (6.50,-0.900) {$F$};
\draw[cvline] (7.50,-0.900) -- (7.50,-2.100);
\node[cctrl] at (7.50,-0.900) {};
\node[ctarg] at (7.50,-2.100) {};
\draw[cvline] (9.50,-1.500) -- (9.50,-1.800);
\node[cctrl] at (9.50,-1.500) {};
\node[ctarg] at (9.50,-1.800) {};
\draw[cvline] (10.50,-1.200) -- (10.50,-2.400);
\node[cctrl] at (10.50,-1.200) {};
\node[ctarg] at (10.50,-2.400) {};
\node[cgate,minimum height=0.34cm] at (11.50,-1.200) {$F$};
\draw[cvline] (11.50,-1.500) -- (11.50,-2.400);
\node[cctrl] at (11.50,-1.500) {};
\node[ctarg] at (11.50,-2.400) {};
\node[cgate,minimum height=0.34cm] at (12.50,-1.800) {$F$};
\draw[cvline] (13.50,-2.100) -- (13.50,-1.500);
\node[cctrl] at (13.50,-2.100) {};
\node[ctarg] at (13.50,-1.500) {};
\draw[cvline] (14.50,-1.800) -- (14.50,-1.500);
\node[cctrl] at (14.50,-1.800) {};
\node[ctarg] at (14.50,-1.500) {};
\draw[cvline] (15.50,-1.200) -- (15.50,-2.100);
\node[cctrl] at (15.50,-1.200) {};
\node[ctarg] at (15.50,-2.100) {};
\draw[cvline] (16.50,-2.100) -- (16.50,-1.800);
\node[cctrl] at (16.50,-2.100) {};
\node[ctarg] at (16.50,-1.800) {};
\draw[cvline] (17.50,-2.400) -- (17.50,-2.100);
\node[cctrl] at (17.50,-2.400) {};
\node[ctarg] at (17.50,-2.100) {};
\draw[cvline] (18.50,-1.500) -- (18.50,-2.400);
\node[cctrl] at (18.50,-1.500) {};
\node[ctarg] at (18.50,-2.400) {};
\draw[black!60, dashed, line width=0.6pt] (8.50,0.320) -- (8.50,-2.720);
\node[font=\scriptsize, text=black, anchor=south] at (4.00,0.300) {Bell pairs};
\end{tikzpicture}
}\end{minipage}
\caption{Additional Clifford circuits: (a) $\AME{5}{2}$ and (b) $\AME{5}{3}$, both $4+4$ gates; (c) seven qubits, $6+7$, $32/35$ reductions; (d) eight qubits, $8+6$, $56/70$ reductions; (e) nine qubits, $8+11$, $112/126$ reductions. The dashed line marks the fixed Bell-pair initialization. All counts are certified by finite-field ranks. The drawing in (e) is an exact representative; the archived 11-learned-gate nine-qubit run gives a distinct sequence with the same count.}
\label{fig:circ_app}
\end{figure*}
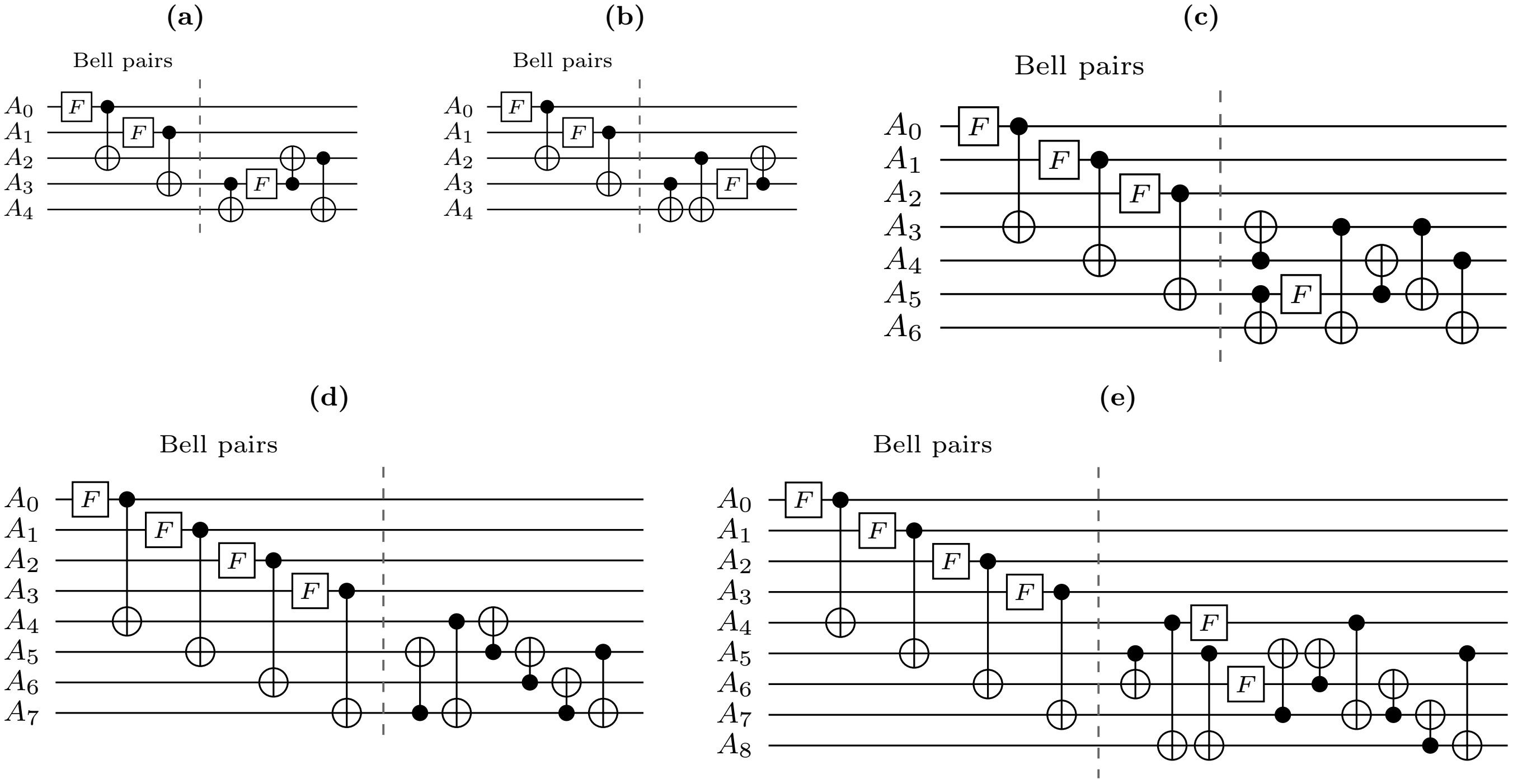

The four-party prime-dimensional circuits of Fig.~\ref{fig:prime_four} give the orthogonal-Latin-square state of Eq.~\eqref{eq:state4d_ols}, with minimal support $d^2$. The constituent-wire circuits for $d=4,8,9$ also attain this support. Figure~\ref{fig:circ_app}(a,b) gives two five-party examples with supports 8 and 27. For $d=6$, the $4+12$-gate five-party circuit is a product of $\AME{5}{2}$ and $\AME{5}{3}$ in the factorization of App.~\ref{app:crt_obstruction}.

The $8+81$-gate $\AME{8}{5}$ Clifford circuit has full support, with amplitude modulus $5^{-4}$ and relative phases in multiples of $2\pi/5$. The $\AME{9}{3}$, $\AME{9}{4}$ and $\AME{9}{5}$ representatives have supports $3^9$, $4^9$ and $5^8$, respectively. Longer circuits are more conveniently recorded as ordered gate lists than drawn in full.

For Fig.~\ref{fig:tgates}(a), let $\ket{\psi_C}$ be the state obtained by deleting its four $T$ gates. Direct circuit replay verifies, up to global phase,
\begin{equation}
\ket{\psi_T}=\big[(S\otimes T)_{A_0}\otimes(\id\otimes T)_{A_1}\otimes\id_{A_2A_3}\big]\ket{\psi_C}.
\end{equation}
Thus the non-stabilizer state in Results is local-unitarily equivalent to a stabilizer AME state; the classification of the output is distinct from non-local non-stabilizerness.

\subsection{Hybrid \texorpdfstring{$\AME{4}{6}$}{AME(4,6)} constructions}
\label{app:ame46_details}

For the party-order amplitudes $\psi_{ijkl}$, let $M_{S|\bar S}$ be the coefficient matrix multiplied by $d$ across a balanced cut. Since $\rho_S=M_{S|\bar S}M_{S|\bar S}^\dagger/d^2$, the four-party criterion is
\begin{equation}
 \ket\psi\text{ is }\AME{4}{d}
 \iff M_{01|23},M_{02|13},M_{03|12}\in\mathrm U(d^2).
 \label{eq:multiunitary_criterion}
\end{equation}
For the Bell-pair start, $M_{01|23}=U^T$ and the other two matrices give the remaining 2-unitarity tests~\cite{Goyeneche2015,Rather2022}.

Write $C=\SUM_{A_2\to A_3}$, $C'=\SUM_{A_3\to A_2}$, and $P=F^2$, with $P\ket{x}=\ket{-x}$. On cyclic labels, both $(F^\dagger\otimes\id)C^T(F\otimes F)$ and $(\id\otimes F)C'$ send $\ket{i,j}$ to $\ket{i+j}\otimes F\ket{j}$. Also $C^T(P\otimes\id)=(P\otimes\id)C$ and $F^\dagger P=F$. Inserting these identities into Rather's construction~\cite{Rather2024} proves Eqs.~\eqref{eq:ame46_biunimodular} and \eqref{eq:ame46_216_biunimodular} for arbitrary diagonal phases. Right multiplication by a product of local Fourier gates corresponds to local transposed gates on the input parties of the Bell-pair state.

For $\omega=e^{2\pi i/6}$ and indices modulo six, the two circuit amplitudes in party order $A_0,A_1,A_2,A_3$ are
\begin{align}
\langle i,j,k,\ell|\psi_1\rangle &=\frac{\omega^{ik+j\ell}}{36}e^{i\theta^{(1)}_{i+j,\ell-k}},\\
\langle i,j,k,\ell|\psi_2\rangle &=\frac{\delta_{\ell,i+j+k}}{36}\sum_{x=0}^{5}\omega^{x(i+k)}e^{i\theta^{(2)}_{x,i+j}},
\end{align}
where the Kronecker delta uses cyclic indices. The first formula establishes equal moduli independent of phase optimization. The second has at most 216 nonzero amplitudes and generally unequal moduli; the reported phases attain support 216.

Let $\Lambda_{ab}=e^{i\theta_{ab}}$ for either diagonal. Biunimodularity with respect to $F\otimes F$ requires $|(F\Lambda F^T)_{ab}|=1$. Equivalently, the periodic autocorrelations $C_{kl}$ vanish at each nonzero displacement $(k,l)$. The additional weighted autocorrelation condition for 2-unitarity in Ref.~\cite{Rather2024} is
\begin{align}
C_{kl}&=\sum_{a,b}\Lambda_{ab}\Lambda^*_{a+k,b+l}=0,\\
C^{(w)}_{kl}&=\sum_{a,b}\omega^{al-bk}\Lambda_{ab}\Lambda^*_{a+k,b+l}=0.
\end{align}
Table~\ref{tab:ame46_phase_checks} reports independent double-precision checks. The smallest singular values establish full numerical rank of the phase-factor matrices, hence operator Schmidt rank six for both diagonal gates (App.~\ref{app:diagonal_factorization}). These checks establish agreement with the structural conditions, not equality to a published phase array or an exact analytic solution.

\begin{table}[!tb]
\centering
\caption{Maximum errors across all balanced cuts or nonzero displacements, as applicable, for the archived full-precision AME(4,6) circuits. The rounded-phase row uses the six-decimal phase tables below.}
\label{tab:ame46_phase_checks}
\begin{tabular}{lcc}
\toprule
Quantity & $D^{(1)}$ & $D^{(2)}$\\
\midrule
$\max_S\Delta_S$ & $9.06\times10^{-18}$ & $1.16\times10^{-17}$\\
$\max_S\Delta_S$ (rounded phases) & $5.51\times10^{-15}$ & $5.03\times10^{-15}$\\
$\max_{a,b}\big|| (F\Lambda F^T)_{ab}|-1\big|$ & $2.03\times10^{-8}$ & $2.36\times10^{-8}$\\
$\max_{(k,l)\ne(0,0)}|C_{kl}|$ & $1.60\times10^{-7}$ & $2.32\times10^{-7}$\\
$\max_{(k,l)\ne(0,0)}|C^{(w)}_{kl}|$ & $1.82\times10^{-7}$ & $1.95\times10^{-7}$\\
$\sigma_{\min}(\Lambda)$ & $0.7275$ & $0.9302$\\
\bottomrule
\end{tabular}
\end{table}

The following tables give the diagonal phases rounded
to six decimal places, with
$D^{(r)}\ket{x,y}=e^{i\theta^{(r)}_{xy}}\ket{x,y}$,
where $x,y\in\ZZ_6$.

\begin{table}[!tb]
\noindent
\begin{minipage}[t]{0.49\linewidth}
\centering\refstepcounter{table}\label{tab:angles46}
{\small\textbf{TABLE~\thetable.} Phases of $D^{(1)}$ (radians).}\par\smallskip
\scriptsize\setlength{\tabcolsep}{2.5pt}
\resizebox{\linewidth}{!}{\begin{tabular}{c|cccccc}
\toprule
$x\backslash y$ & 0 & 1 & 2 & 3 & 4 & 5\\
\midrule
0 & 6.223860 & 2.331948 & 0.237553 & 1.197521 & 1.197521 & 4.129465\\
1 & 3.789630 & 5.176663 & 3.789630 & 3.379145 & 1.695235 & 2.244718\\
2 & 4.129465 & 2.331948 & 2.331948 & 5.386311 & 1.197521 & 6.223860\\
3 & 5.884025 & 3.082268 & 3.789630 & 5.473540 & 5.884025 & 2.244718\\
4 & 4.129465 & 4.426343 & 0.237553 & 5.386311 & 3.291916 & 4.129465\\
5 & 3.789630 & 3.082268 & 5.884025 & 3.379145 & 5.884025 & 4.339113\\
\bottomrule
\end{tabular}}
\end{minipage}\hfill
\begin{minipage}[t]{0.49\linewidth}
\centering\refstepcounter{table}\label{tab:angles46_216}
{\small\textbf{TABLE~\thetable.} Phases of $D^{(2)}$ (radians).}\par\smallskip
\scriptsize\setlength{\tabcolsep}{2.5pt}
\resizebox{\linewidth}{!}{\begin{tabular}{c|cccccc}
\toprule
$x\backslash y$ & 0 & 1 & 2 & 3 & 4 & 5\\
\midrule
0 & 0.350025 & 2.420521 & 2.444421 & 4.388543 & 2.444421 & 0.488474\\
1 & 0.326126 & 2.420521 & 0.199752 & 4.388543 & 0.488474 & 0.488474\\
2 & 4.538816 & 4.677264 & 0.350025 & 4.514916 & 0.350025 & 4.388543\\
3 & 4.677264 & 0.488474 & 2.420521 & 0.326126 & 0.199752 & 0.199753\\
4 & 0.350025 & 0.199753 & 2.444421 & 4.677264 & 2.444421 & 2.420521\\
5 & 2.294148 & 4.388543 & 4.677264 & 2.582869 & 0.326126 & 0.326126\\
\bottomrule
\end{tabular}}
\end{minipage}
\end{table}

\subsection{Extremal and unresolved cases}
\label{app:extremal_states}

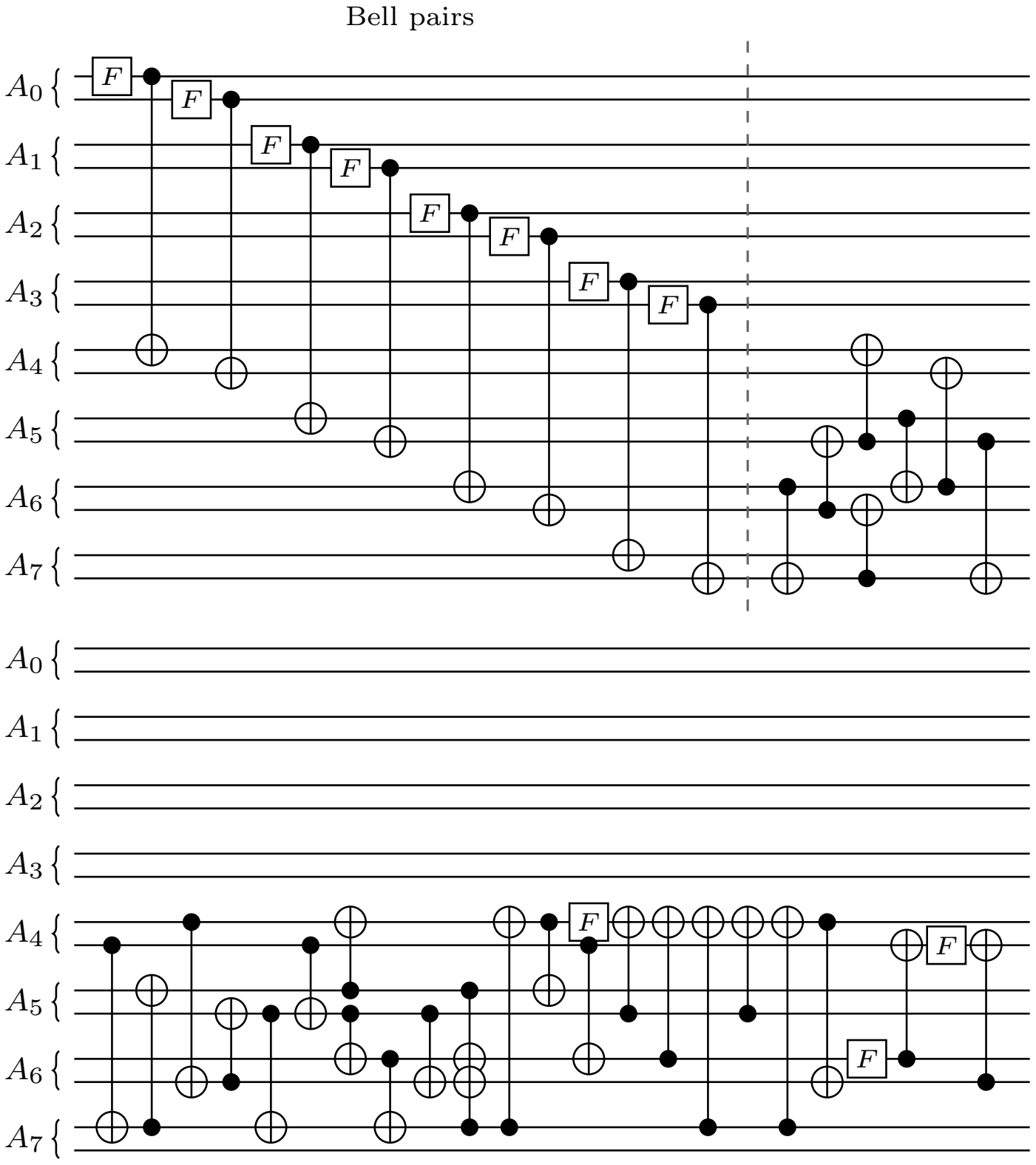
\begin{figure}[!tbp]
\centering
\resizebox{0.77\linewidth}{!}{\begin{minipage}{0.78\linewidth}
\centering
\begin{tikzpicture}[x=0.360cm,y=1cm]
\draw[cbrace] (-0.828,0.070) -- (-0.828,-0.280);
\node[clabel] at (-1.161,-0.105) {$A_{0}$};
\draw[cwire] (-0.45,-0.000) -- (23.60,-0.000);
\draw[cwire] (-0.45,-0.210) -- (23.60,-0.210);
\draw[cbrace] (-0.828,-0.550) -- (-0.828,-0.900);
\node[clabel] at (-1.161,-0.725) {$A_{1}$};
\draw[cwire] (-0.45,-0.620) -- (23.60,-0.620);
\draw[cwire] (-0.45,-0.830) -- (23.60,-0.830);
\draw[cbrace] (-0.828,-1.170) -- (-0.828,-1.520);
\node[clabel] at (-1.161,-1.345) {$A_{2}$};
\draw[cwire] (-0.45,-1.240) -- (23.60,-1.240);
\draw[cwire] (-0.45,-1.450) -- (23.60,-1.450);
\draw[cbrace] (-0.828,-1.790) -- (-0.828,-2.140);
\node[clabel] at (-1.161,-1.965) {$A_{3}$};
\draw[cwire] (-0.45,-1.860) -- (23.60,-1.860);
\draw[cwire] (-0.45,-2.070) -- (23.60,-2.070);
\draw[cbrace] (-0.828,-2.410) -- (-0.828,-2.760);
\node[clabel] at (-1.161,-2.585) {$A_{4}$};
\draw[cwire] (-0.45,-2.480) -- (23.60,-2.480);
\draw[cwire] (-0.45,-2.690) -- (23.60,-2.690);
\draw[cbrace] (-0.828,-3.030) -- (-0.828,-3.380);
\node[clabel] at (-1.161,-3.205) {$A_{5}$};
\draw[cwire] (-0.45,-3.100) -- (23.60,-3.100);
\draw[cwire] (-0.45,-3.310) -- (23.60,-3.310);
\draw[cbrace] (-0.828,-3.650) -- (-0.828,-4.000);
\node[clabel] at (-1.161,-3.825) {$A_{6}$};
\draw[cwire] (-0.45,-3.720) -- (23.60,-3.720);
\draw[cwire] (-0.45,-3.930) -- (23.60,-3.930);
\draw[cbrace] (-0.828,-4.270) -- (-0.828,-4.620);
\node[clabel] at (-1.161,-4.445) {$A_{7}$};
\draw[cwire] (-0.45,-4.340) -- (23.60,-4.340);
\draw[cwire] (-0.45,-4.550) -- (23.60,-4.550);
\node[cgate,minimum height=0.34cm] at (0.50,-0.000) {$F$};
\draw[cvline] (1.50,-0.000) -- (1.50,-2.480);
\node[cctrl] at (1.50,-0.000) {};
\node[ctarg] at (1.50,-2.480) {};
\node[cgate,minimum height=0.34cm] at (2.50,-0.210) {$F$};
\draw[cvline] (3.50,-0.210) -- (3.50,-2.690);
\node[cctrl] at (3.50,-0.210) {};
\node[ctarg] at (3.50,-2.690) {};
\node[cgate,minimum height=0.34cm] at (4.50,-0.620) {$F$};
\draw[cvline] (5.50,-0.620) -- (5.50,-3.100);
\node[cctrl] at (5.50,-0.620) {};
\node[ctarg] at (5.50,-3.100) {};
\node[cgate,minimum height=0.34cm] at (6.50,-0.830) {$F$};
\draw[cvline] (7.50,-0.830) -- (7.50,-3.310);
\node[cctrl] at (7.50,-0.830) {};
\node[ctarg] at (7.50,-3.310) {};
\node[cgate,minimum height=0.34cm] at (8.50,-1.240) {$F$};
\draw[cvline] (9.50,-1.240) -- (9.50,-3.720);
\node[cctrl] at (9.50,-1.240) {};
\node[ctarg] at (9.50,-3.720) {};
\node[cgate,minimum height=0.34cm] at (10.50,-1.450) {$F$};
\draw[cvline] (11.50,-1.450) -- (11.50,-3.930);
\node[cctrl] at (11.50,-1.450) {};
\node[ctarg] at (11.50,-3.930) {};
\node[cgate,minimum height=0.34cm] at (12.50,-1.860) {$F$};
\draw[cvline] (13.50,-1.860) -- (13.50,-4.340);
\node[cctrl] at (13.50,-1.860) {};
\node[ctarg] at (13.50,-4.340) {};
\node[cgate,minimum height=0.34cm] at (14.50,-2.070) {$F$};
\draw[cvline] (15.50,-2.070) -- (15.50,-4.550);
\node[cctrl] at (15.50,-2.070) {};
\node[ctarg] at (15.50,-4.550) {};
\draw[cvline] (17.50,-3.720) -- (17.50,-4.550);
\node[cctrl] at (17.50,-3.720) {};
\node[ctarg] at (17.50,-4.550) {};
\draw[cvline] (18.50,-3.930) -- (18.50,-3.310);
\node[cctrl] at (18.50,-3.930) {};
\node[ctarg] at (18.50,-3.310) {};
\draw[cvline] (19.50,-3.310) -- (19.50,-2.480);
\node[cctrl] at (19.50,-3.310) {};
\node[ctarg] at (19.50,-2.480) {};
\draw[cvline] (19.50,-4.550) -- (19.50,-3.930);
\node[cctrl] at (19.50,-4.550) {};
\node[ctarg] at (19.50,-3.930) {};
\draw[cvline] (20.50,-3.100) -- (20.50,-3.720);
\node[cctrl] at (20.50,-3.100) {};
\node[ctarg] at (20.50,-3.720) {};
\draw[cvline] (21.50,-3.720) -- (21.50,-2.690);
\node[cctrl] at (21.50,-3.720) {};
\node[ctarg] at (21.50,-2.690) {};
\draw[cvline] (22.50,-3.310) -- (22.50,-4.550);
\node[cctrl] at (22.50,-3.310) {};
\node[ctarg] at (22.50,-4.550) {};
\draw[black!60, dashed, line width=0.6pt] (16.50,0.320) -- (16.50,-4.870);
\node[font=\scriptsize, text=black, anchor=south] at (8.00,0.300) {Bell pairs};
\end{tikzpicture}\\[1.4ex]
\begin{tikzpicture}[x=0.360cm,y=1cm]
\draw[cbrace] (-0.828,0.070) -- (-0.828,-0.280);
\node[clabel] at (-1.161,-0.105) {$A_{0}$};
\draw[cwire] (-0.45,-0.000) -- (23.60,-0.000);
\draw[cwire] (-0.45,-0.210) -- (23.60,-0.210);
\draw[cbrace] (-0.828,-0.550) -- (-0.828,-0.900);
\node[clabel] at (-1.161,-0.725) {$A_{1}$};
\draw[cwire] (-0.45,-0.620) -- (23.60,-0.620);
\draw[cwire] (-0.45,-0.830) -- (23.60,-0.830);
\draw[cbrace] (-0.828,-1.170) -- (-0.828,-1.520);
\node[clabel] at (-1.161,-1.345) {$A_{2}$};
\draw[cwire] (-0.45,-1.240) -- (23.60,-1.240);
\draw[cwire] (-0.45,-1.450) -- (23.60,-1.450);
\draw[cbrace] (-0.828,-1.790) -- (-0.828,-2.140);
\node[clabel] at (-1.161,-1.965) {$A_{3}$};
\draw[cwire] (-0.45,-1.860) -- (23.60,-1.860);
\draw[cwire] (-0.45,-2.070) -- (23.60,-2.070);
\draw[cbrace] (-0.828,-2.410) -- (-0.828,-2.760);
\node[clabel] at (-1.161,-2.585) {$A_{4}$};
\draw[cwire] (-0.45,-2.480) -- (23.60,-2.480);
\draw[cwire] (-0.45,-2.690) -- (23.60,-2.690);
\draw[cbrace] (-0.828,-3.030) -- (-0.828,-3.380);
\node[clabel] at (-1.161,-3.205) {$A_{5}$};
\draw[cwire] (-0.45,-3.100) -- (23.60,-3.100);
\draw[cwire] (-0.45,-3.310) -- (23.60,-3.310);
\draw[cbrace] (-0.828,-3.650) -- (-0.828,-4.000);
\node[clabel] at (-1.161,-3.825) {$A_{6}$};
\draw[cwire] (-0.45,-3.720) -- (23.60,-3.720);
\draw[cwire] (-0.45,-3.930) -- (23.60,-3.930);
\draw[cbrace] (-0.828,-4.270) -- (-0.828,-4.620);
\node[clabel] at (-1.161,-4.445) {$A_{7}$};
\draw[cwire] (-0.45,-4.340) -- (23.60,-4.340);
\draw[cwire] (-0.45,-4.550) -- (23.60,-4.550);
\draw[cvline] (0.50,-2.690) -- (0.50,-4.340);
\node[cctrl] at (0.50,-2.690) {};
\node[ctarg] at (0.50,-4.340) {};
\draw[cvline] (1.50,-4.340) -- (1.50,-3.100);
\node[cctrl] at (1.50,-4.340) {};
\node[ctarg] at (1.50,-3.100) {};
\draw[cvline] (2.50,-2.480) -- (2.50,-3.930);
\node[cctrl] at (2.50,-2.480) {};
\node[ctarg] at (2.50,-3.930) {};
\draw[cvline] (3.50,-3.930) -- (3.50,-3.310);
\node[cctrl] at (3.50,-3.930) {};
\node[ctarg] at (3.50,-3.310) {};
\draw[cvline] (4.50,-3.310) -- (4.50,-4.340);
\node[cctrl] at (4.50,-3.310) {};
\node[ctarg] at (4.50,-4.340) {};
\draw[cvline] (5.50,-2.690) -- (5.50,-3.310);
\node[cctrl] at (5.50,-2.690) {};
\node[ctarg] at (5.50,-3.310) {};
\draw[cvline] (6.50,-3.100) -- (6.50,-2.480);
\node[cctrl] at (6.50,-3.100) {};
\node[ctarg] at (6.50,-2.480) {};
\draw[cvline] (6.50,-3.310) -- (6.50,-3.720);
\node[cctrl] at (6.50,-3.310) {};
\node[ctarg] at (6.50,-3.720) {};
\draw[cvline] (7.50,-3.720) -- (7.50,-4.340);
\node[cctrl] at (7.50,-3.720) {};
\node[ctarg] at (7.50,-4.340) {};
\draw[cvline] (8.50,-3.310) -- (8.50,-3.930);
\node[cctrl] at (8.50,-3.310) {};
\node[ctarg] at (8.50,-3.930) {};
\draw[cvline] (9.50,-3.100) -- (9.50,-3.720);
\node[cctrl] at (9.50,-3.100) {};
\node[ctarg] at (9.50,-3.720) {};
\draw[cvline] (9.50,-4.340) -- (9.50,-3.930);
\node[cctrl] at (9.50,-4.340) {};
\node[ctarg] at (9.50,-3.930) {};
\draw[cvline] (10.50,-4.340) -- (10.50,-2.480);
\node[cctrl] at (10.50,-4.340) {};
\node[ctarg] at (10.50,-2.480) {};
\draw[cvline] (11.50,-2.480) -- (11.50,-3.100);
\node[cctrl] at (11.50,-2.480) {};
\node[ctarg] at (11.50,-3.100) {};
\node[cgate,minimum height=0.34cm] at (12.50,-2.480) {$F$};
\draw[cvline] (12.50,-2.690) -- (12.50,-3.720);
\node[cctrl] at (12.50,-2.690) {};
\node[ctarg] at (12.50,-3.720) {};
\draw[cvline] (13.50,-3.310) -- (13.50,-2.480);
\node[cctrl] at (13.50,-3.310) {};
\node[ctarg] at (13.50,-2.480) {};
\draw[cvline] (14.50,-3.720) -- (14.50,-2.480);
\node[cctrl] at (14.50,-3.720) {};
\node[ctarg] at (14.50,-2.480) {};
\draw[cvline] (15.50,-4.340) -- (15.50,-2.480);
\node[cctrl] at (15.50,-4.340) {};
\node[ctarg] at (15.50,-2.480) {};
\draw[cvline] (16.50,-3.310) -- (16.50,-2.480);
\node[cctrl] at (16.50,-3.310) {};
\node[ctarg] at (16.50,-2.480) {};
\draw[cvline] (17.50,-4.340) -- (17.50,-2.480);
\node[cctrl] at (17.50,-4.340) {};
\node[ctarg] at (17.50,-2.480) {};
\draw[cvline] (18.50,-2.480) -- (18.50,-3.930);
\node[cctrl] at (18.50,-2.480) {};
\node[ctarg] at (18.50,-3.930) {};
\node[cgate,minimum height=0.34cm] at (19.50,-3.720) {$F$};
\draw[cvline] (20.50,-3.720) -- (20.50,-2.690);
\node[cctrl] at (20.50,-3.720) {};
\node[ctarg] at (20.50,-2.690) {};
\node[cgate,minimum height=0.34cm] at (21.50,-2.690) {$F$};
\draw[cvline] (22.50,-3.930) -- (22.50,-2.690);
\node[cctrl] at (22.50,-3.930) {};
\node[ctarg] at (22.50,-2.690) {};
\end{tikzpicture}

\end{minipage}}
\caption{Wire-level Clifford circuit for eight four-level parties with
68 of 70 maximally mixed four-party reductions. Each brace groups the
two qubits of one party. The circuit uses 16 Bell-prelude gates and
33 learned gates. The second line continues the first.}
\label{fig:circ84}
\end{figure}

Table~\ref{tab:eme_state_properties} summarizes exact Clifford witnesses. For each exceptional reduction of rank $r$, the nonzero eigenvalues are all $1/r$. The eight-qutrit exceptional cuts are represented by $0137$ and $0234$; the eight-ququart exceptional cut is $0456|1237$. Here the digits label parties $A_0,A_1,\ldots$. The eight-qutrit and eight-ququart circuits appear in Figs.~\ref{fig:eme83_circuit} and~\ref{fig:circ84}, respectively.

\begin{table}[!tb]
\centering
\caption{Properties of selected exact Clifford witnesses. Counts include all $\lfloor n/2\rfloor$-party reductions. The last column gives the rank and multiplicity of nonmaximally mixed reductions; complementary reductions are counted separately for even $n$.}
\label{tab:eme_state_properties}
\begin{tabular}{ccccc}
\toprule
$(n,d)$ & Gates & Support & Count & Exceptional ranks (multiplicity)\\
\midrule
$(7,2)$ & $6+7$ & 16 & $32/35$ & $4\ (3)$\\
$(8,2)$ & $8+6$ & 16 & $56/70$ & $4\ (14)$\\
$(9,2)$ & $8+11$ & 64 & $112/126$ & $8\ (12),\ 4\ (2)$\\
$(8,3)$ & $8+9$ & 243 & $66/70$ & $9\ (4)$\\
$(8,4)$ & $16+33$ & 2048 & $68/70$ & $16\ (2)$\\
\bottomrule
\end{tabular}
\end{table}

\subsection{Hybrid circuits for eight four-level parties}
\label{app:ame84_hybrid_circuits}

The reported 34-cut hybrid sequence starts from a product of 16 qubits and contains 54 Hadamards, 344 CNOTs, and two party-level diagonal gates on $A_5A_6$ at positions 391 and 393. Each diagonal has 16 phase entries. The recorded party-level Bell-pair-start sequence attaining 28 cuts uses eight initialization gates followed by nine $\SUM$ and 15 diagonal gates. These ordered gate sequences are recorded separately from the printed diagrams. The complete full-precision phase records for these particular two hybrid sequences must be recovered before their numerical cut counts can be independently reproduced. Replacing the two diagonal gates of the 400-gate sequence by identities gives a Clifford circuit that also attains 34 cuts exactly; this is a separate check of the fixed-gate sequence, not verification of the original optimized phases.

\subsection{Starting from the product state}
\label{app:start_compare}
\label{sec:start_compare}

\begin{figure*}[!tb]
\centering
\ifdefined\cpanels\else\newenvironment{cpanels}{}{}\fi
\begin{cpanels}
\ifdefined\cpbPa\else\newsavebox{\cpbPa}\fi
\ifdefined\cpbPb\else\newsavebox{\cpbPb}\fi
\ifdefined\cpbPc\else\newsavebox{\cpbPc}\fi
\sbox{\cpbPa}{\begin{tikzpicture}[x=0.400cm,y=1cm]
\node[clabel] at (-0.745,-0.000) {$A_{0}$};
\draw[cwire] (-0.45,-0.000) -- (6.60,-0.000);
\node[clabel] at (-0.745,-0.400) {$A_{1}$};
\draw[cwire] (-0.45,-0.400) -- (6.60,-0.400);
\node[clabel] at (-0.745,-0.800) {$A_{2}$};
\draw[cwire] (-0.45,-0.800) -- (6.60,-0.800);
\node[clabel] at (-0.745,-1.200) {$A_{3}$};
\draw[cwire] (-0.45,-1.200) -- (6.60,-1.200);
\node[cgate,minimum height=0.34cm] at (0.50,-0.000) {$F$};
\node[cgate,minimum height=0.34cm] at (1.50,-0.800) {$F$};
\draw[cvline] (2.50,-0.000) -- (2.50,-0.400);
\node[cctrl] at (2.50,-0.000) {};
\node[ctarg] at (2.50,-0.400) {};
\draw[cvline] (3.50,-0.000) -- (3.50,-1.200);
\node[cctrl] at (3.50,-0.000) {};
\node[ctarg] at (3.50,-1.200) {};
\draw[cvline] (4.50,-0.800) -- (4.50,-1.200);
\node[cctrl] at (4.50,-0.800) {};
\node[ctarg] at (4.50,-1.200) {};
\draw[cvline] (5.50,-1.200) -- (5.50,-0.400);
\node[cctrl] at (5.50,-1.200) {};
\node[ctarg] at (5.50,-0.400) {};
\end{tikzpicture}
}\sbox{\cpbPb}{\begin{tikzpicture}[x=0.400cm,y=1cm]
\node[clabel] at (-0.745,-0.000) {$A_{0}$};
\draw[cwire] (-0.45,-0.000) -- (8.60,-0.000);
\node[clabel] at (-0.745,-0.400) {$A_{1}$};
\draw[cwire] (-0.45,-0.400) -- (8.60,-0.400);
\node[clabel] at (-0.745,-0.800) {$A_{2}$};
\draw[cwire] (-0.45,-0.800) -- (8.60,-0.800);
\node[clabel] at (-0.745,-1.200) {$A_{3}$};
\draw[cwire] (-0.45,-1.200) -- (8.60,-1.200);
\node[clabel] at (-0.745,-1.600) {$A_{4}$};
\draw[cwire] (-0.45,-1.600) -- (8.60,-1.600);
\node[cgate,minimum height=0.34cm] at (0.50,-0.000) {$F$};
\draw[cvline] (1.50,-0.000) -- (1.50,-1.600);
\node[cctrl] at (1.50,-0.000) {};
\node[ctarg] at (1.50,-1.600) {};
\node[cgate,minimum height=0.34cm] at (2.50,-1.200) {$F$};
\node[cgate,minimum height=0.34cm] at (3.50,-1.600) {$F$};
\draw[cvline] (4.50,-1.200) -- (4.50,-0.800);
\node[cctrl] at (4.50,-1.200) {};
\node[ctarg] at (4.50,-0.800) {};
\draw[cvline] (5.50,-0.800) -- (5.50,-0.400);
\node[cctrl] at (5.50,-0.800) {};
\node[ctarg] at (5.50,-0.400) {};
\draw[cvline] (6.50,-1.600) -- (6.50,-0.400);
\node[cctrl] at (6.50,-1.600) {};
\node[ctarg] at (6.50,-0.400) {};
\draw[cvline] (7.50,-0.000) -- (7.50,-1.200);
\node[cctrl] at (7.50,-0.000) {};
\node[ctarg] at (7.50,-1.200) {};
\end{tikzpicture}
}\sbox{\cpbPc}{\begin{tikzpicture}[x=0.400cm,y=1cm]
\node[clabel] at (-0.745,-0.000) {$A_{0}$};
\draw[cwire] (-0.45,-0.000) -- (12.60,-0.000);
\node[clabel] at (-0.745,-0.400) {$A_{1}$};
\draw[cwire] (-0.45,-0.400) -- (12.60,-0.400);
\node[clabel] at (-0.745,-0.800) {$A_{2}$};
\draw[cwire] (-0.45,-0.800) -- (12.60,-0.800);
\node[clabel] at (-0.745,-1.200) {$A_{3}$};
\draw[cwire] (-0.45,-1.200) -- (12.60,-1.200);
\node[clabel] at (-0.745,-1.600) {$A_{4}$};
\draw[cwire] (-0.45,-1.600) -- (12.60,-1.600);
\node[clabel] at (-0.745,-2.000) {$A_{5}$};
\draw[cwire] (-0.45,-2.000) -- (12.60,-2.000);
\node[cgate,minimum height=0.34cm] at (0.50,-0.800) {$F$};
\node[cgate,minimum height=0.34cm] at (1.50,-1.200) {$F$};
\draw[cvline] (2.50,-1.200) -- (2.50,-0.400);
\node[cctrl] at (2.50,-1.200) {};
\node[ctarg] at (2.50,-0.400) {};
\draw[cvline] (3.50,-0.800) -- (3.50,-0.000);
\node[cctrl] at (3.50,-0.800) {};
\node[ctarg] at (3.50,-0.000) {};
\draw[cvline] (4.50,-0.800) -- (4.50,-1.600);
\node[cctrl] at (4.50,-0.800) {};
\node[ctarg] at (4.50,-1.600) {};
\node[cgate,minimum height=0.34cm] at (5.50,-0.000) {$F$};
\draw[cvline] (6.50,-0.000) -- (6.50,-2.000);
\node[cctrl] at (6.50,-0.000) {};
\node[ctarg] at (6.50,-2.000) {};
\draw[cvline] (7.50,-1.600) -- (7.50,-0.400);
\node[cctrl] at (7.50,-1.600) {};
\node[ctarg] at (7.50,-0.400) {};
\draw[cvline] (8.50,-0.400) -- (8.50,-2.000);
\node[cctrl] at (8.50,-0.400) {};
\node[ctarg] at (8.50,-2.000) {};
\draw[cvline] (9.50,-2.000) -- (9.50,-1.600);
\node[cctrl] at (9.50,-2.000) {};
\node[ctarg] at (9.50,-1.600) {};
\node[cgate,minimum height=0.34cm] at (10.50,-1.600) {$F$};
\draw[cvline] (11.50,-1.600) -- (11.50,-0.400);
\node[cctrl] at (11.50,-1.600) {};
\node[ctarg] at (11.50,-0.400) {};
\end{tikzpicture}
}\pgfmathsetmacro\cpscale{min(1,(\the\textwidth-36pt)/(\the\wd\cpbPa+\the\wd\cpbPb+\the\wd\cpbPc))}\noindent\hbox to\textwidth{\parbox[t]{\cpscale\wd\cpbPa}{\centering{\small\textbf{(a)}}\\[0.6ex]\scalebox{\cpscale}{\usebox{\cpbPa}}}\hfill
\parbox[t]{\cpscale\wd\cpbPb}{\centering{\small\textbf{(b)}}\\[0.6ex]\scalebox{\cpscale}{\usebox{\cpbPb}}}\hfill
\parbox[t]{\cpscale\wd\cpbPc}{\centering{\small\textbf{(c)}}\\[0.6ex]\scalebox{\cpscale}{\usebox{\cpbPc}}}}
\end{cpanels}
\caption{Product-state-start circuits for (a) $\AME{4}{3}$, 6 gates; (b) $\AME{5}{2}$, 8 gates; and (c) $\AME{6}{2}$, 12 gates. No fixed Bell-pair initialization is used.}
\label{fig:product}
\end{figure*}
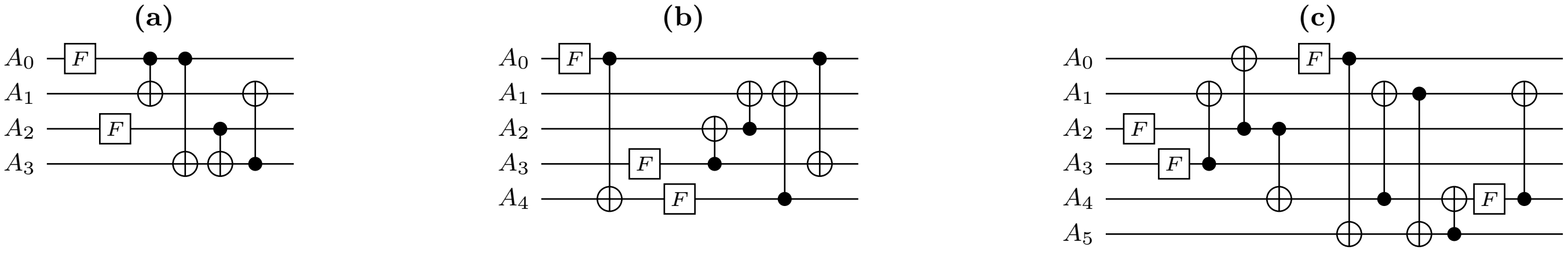

The product-state start permits gates on all parties and scores all balanced cuts; the Bell-pair start restricts learned gates to the complementary subsystem and protects one cut (Sec.~\ref{sec:operator_state_reduction}). Both protocols recover AME states in the eight cases of Table~\ref{tab:start}. The shortest observed total gate counts agree in six cases and differ by one in the other two. Figure~\ref{fig:product} gives three product-state AME examples, including five and six qubits. The comparison is not an isolated change of initialization, since the action placements and scored cuts also differ.

\begin{table}[!tb]
\caption{Matched comparison of Bell-pair (B) and product-state (P) starts. Shortest gates are the smallest total gate counts observed, including the fixed initialization for B. Because allowed actions and cuts included in the objective differ, the comparison does not isolate the effect of initialization alone.}
\label{tab:start}
\centering\scriptsize\setlength{\tabcolsep}{5pt}
\begin{tabular}{@{}lclclc@{}}
\toprule
Case & B/P & Case & B/P & Case & B/P \\
\midrule
$\AME{4}{3}$ & 6/6 & $\AME{4}{4}$ & 12/12 & $\AME{4}{5}$ & 6/6 \\
$\AME{4}{8}$ & 18/18 & $\AME{5}{2}$ & 8/8 & $\AME{5}{3}$ & 8/8 \\
$\AME{6}{2}$ & 13/12 & $\AME{6}{3}$ & 13/12 & & \\
\bottomrule
\end{tabular}
\end{table}

\subsubsection{Four-qubit product-start circuit}
\label{app:four_qubit_product}
The four-qubit product-start count search returned a ten-gate
representative. The following six-gate circuit prepares the same state
from $\ket{0000}$, as checked by replay. Listed in application order,
the gates are
\begin{equation}
 F_{0},\ F_{1},\ \SUM_{0\to2},\ \SUM_{1\to2},\ \SUM_{0\to3},\ S_{1}.
\end{equation}
It gives
\begin{equation}
 \ket{\psi_{\rm P}}=\tfrac12\big(
 \ket{0000}+i\ket{0110}+\ket{1011}+i\ket{1101}\big).
\end{equation}
The cuts $01|23$ and $02|13$ are maximally mixed, so this state attains $\Qex^{(2)}(4)=4$ in the full-subset convention.

\subsubsection{Six-level product-start circuit}
\label{app:ame46_product}
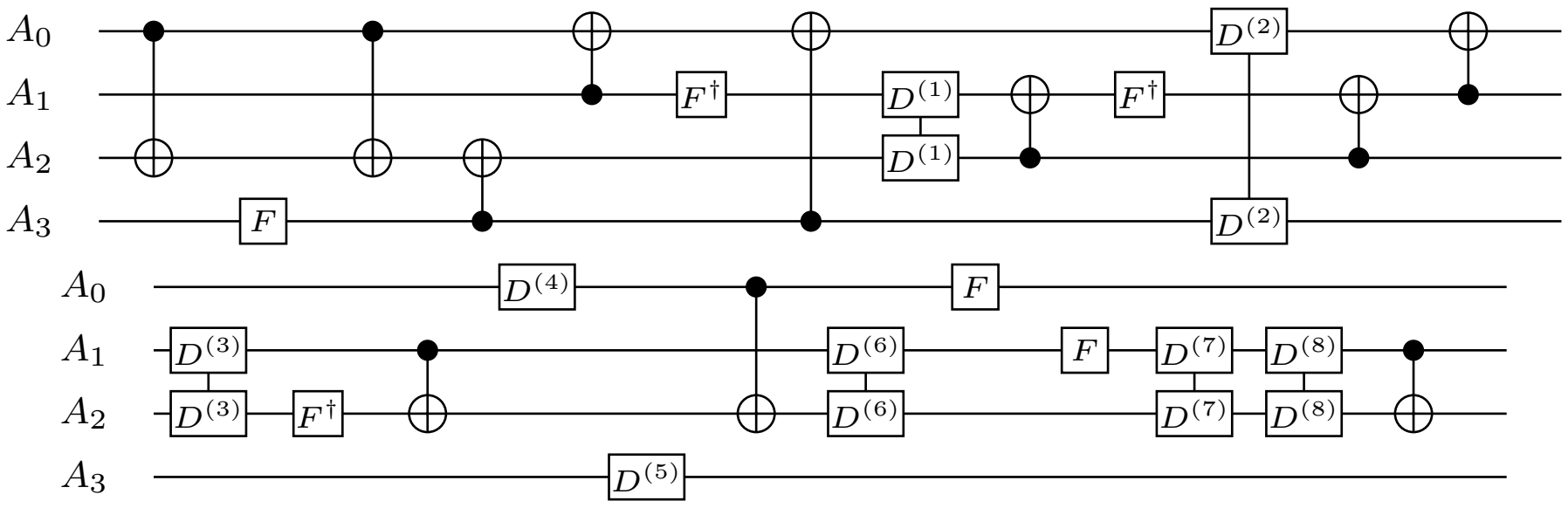
\begin{figure}[!tbp]
\centering
\begin{tikzpicture}[x=0.83cm,y=0.48cm]
\foreach \p in {0,1,2,3}{
  \node[clabel] at (-0.55,-\p) {$A_{\p}$};
  \draw[cwire] (-0.15,-\p) -- (13.20,-\p);
}
\draw[cvline] (0.35,-0) -- (0.35,-2);
\node[cctrl] at (0.35,-0) {};
\node[ctarg] at (0.35,-2) {};
\node[cgate] at (1.35,-3) {$F$};
\draw[cvline] (2.35,-0) -- (2.35,-2);
\node[cctrl] at (2.35,-0) {};
\node[ctarg] at (2.35,-2) {};
\draw[cvline] (3.35,-3) -- (3.35,-2);
\node[cctrl] at (3.35,-3) {};
\node[ctarg] at (3.35,-2) {};
\draw[cvline] (4.35,-1) -- (4.35,-0);
\node[cctrl] at (4.35,-1) {};
\node[ctarg] at (4.35,-0) {};
\node[cgate] at (5.35,-1) {$F^{\dagger}$};
\draw[cvline] (6.35,-3) -- (6.35,-0);
\node[cctrl] at (6.35,-3) {};
\node[ctarg] at (6.35,-0) {};
\draw[cvline] (7.35,-1) -- (7.35,-2);
\node[cgate] at (7.35,-1) {$D^{(1)}$};
\node[cgate] at (7.35,-2) {$D^{(1)}$};
\draw[cvline] (8.35,-2) -- (8.35,-1);
\node[cctrl] at (8.35,-2) {};
\node[ctarg] at (8.35,-1) {};
\node[cgate] at (9.35,-1) {$F^{\dagger}$};
\draw[cvline] (10.35,-0) -- (10.35,-3);
\node[cgate] at (10.35,-0) {$D^{(2)}$};
\node[cgate] at (10.35,-3) {$D^{(2)}$};
\draw[cvline] (11.35,-2) -- (11.35,-1);
\node[cctrl] at (11.35,-2) {};
\node[ctarg] at (11.35,-1) {};
\draw[cvline] (12.35,-1) -- (12.35,-0);
\node[cctrl] at (12.35,-1) {};
\node[ctarg] at (12.35,-0) {};
\end{tikzpicture}
\par\smallskip
\begin{tikzpicture}[x=0.83cm,y=0.48cm]
\foreach \p in {0,1,2,3}{
  \node[clabel] at (-0.55,-\p) {$A_{\p}$};
  \draw[cwire] (-0.15,-\p) -- (12.20,-\p);
}
\draw[cvline] (0.35,-1) -- (0.35,-2);
\node[cgate] at (0.35,-1) {$D^{(3)}$};
\node[cgate] at (0.35,-2) {$D^{(3)}$};
\node[cgate] at (1.35,-2) {$F^{\dagger}$};
\draw[cvline] (2.35,-1) -- (2.35,-2);
\node[cctrl] at (2.35,-1) {};
\node[ctarg] at (2.35,-2) {};
\node[cgate] at (3.35,-0) {$D^{(4)}$};
\node[cgate] at (4.35,-3) {$D^{(5)}$};
\draw[cvline] (5.35,-0) -- (5.35,-2);
\node[cctrl] at (5.35,-0) {};
\node[ctarg] at (5.35,-2) {};
\draw[cvline] (6.35,-1) -- (6.35,-2);
\node[cgate] at (6.35,-1) {$D^{(6)}$};
\node[cgate] at (6.35,-2) {$D^{(6)}$};
\node[cgate] at (7.35,-0) {$F$};
\node[cgate] at (8.35,-1) {$F$};
\draw[cvline] (9.35,-1) -- (9.35,-2);
\node[cgate] at (9.35,-1) {$D^{(7)}$};
\node[cgate] at (9.35,-2) {$D^{(7)}$};
\draw[cvline] (10.35,-1) -- (10.35,-2);
\node[cgate] at (10.35,-1) {$D^{(8)}$};
\node[cgate] at (10.35,-2) {$D^{(8)}$};
\draw[cvline] (11.35,-1) -- (11.35,-2);
\node[cctrl] at (11.35,-1) {};
\node[ctarg] at (11.35,-2) {};
\end{tikzpicture}

\caption{Product-start $\AME{4}{6}$ circuit with 25 party-level gates.
Each wire represents one six-level party. Read both rows from left to right, starting with the top row. The superscript numbers the diagonal gates in order. Two boxes joined by a line denote one joint diagonal gate.}
\label{fig:ame46_product}
\end{figure}

An earlier hybrid run from $\ket0^{\otimes4}$ found a 25-gate
six-level circuit (Fig.~\ref{fig:ame46_product}). It acts on all
four parties and uses one- and two-party diagonal gates, Fourier
gates and controlled additions. Independent replay of the full-precision
phases gives full logical support with unequal amplitude moduli, rank 36
on all three balanced cuts and $\max_S\Delta_S\simeq8.06\times10^{-19}$.

\section{Verification and reproducibility}
\label{app:reproducibility}

\subsection{Numerical verification}
\label{app:verification}

For independent numerical verification, we reconstruct
the normalized quantum state from the ordered circuit
and, where applicable, its full-precision phase parameters,
using complex double precision.

For each balanced cut $S\in\cuts_n$, including the cut
protected by Bell-pair initialization, let $A_S$ denote
the bipartition coefficient matrix obtained by grouping
complete physical parties. With $k=\lfloor n/2\rfloor$,
the reduced density matrix is $\rho_S=A_S A_S^\dagger$.
We use the numerical maximal-mixing criterion
\begin{equation}
    \Delta_S=
    \left\|\rho_S-\frac{\id_{d^k}}{d^k}\right\|_{\mathrm F}^2
    \leq 10^{-12}.
    \label{eq:tolerances}
\end{equation}
Evaluating the squared Frobenius norm directly avoids
numerical cancellation associated with subtracting
the minimum purity from $\Tr\rho_S^2$.

A state satisfies the numerical AME criterion if every
balanced cut passes this test. Otherwise, we report
the number of passing cuts, with the corresponding
full subset count given by Eq.~\eqref{eq:qex_conversion}.
The verification tolerance is distinct from the
numerical floor used in the logarithmic reward.
Finite-precision verification does not establish
exact maximal mixing.

For both learned $\AME{4}{6}$ circuits, the purity
residuals obtained using the full-precision and
rounded phase parameters are given in
Table~\ref{tab:ame46_phase_checks}.

\subsection{Exact stabilizer verification}
\label{app:exact_ranks}

For a pure stabilizer state on $W$ wires of prime
dimension $p$, the $W$ independent stabilizer generators
can be represented by an exponent matrix
\begin{equation}
    G=[G_X\mid G_Z]\in\mathbb F_p^{W\times 2W},
\end{equation}
where $G_X$ and $G_Z$ contain the exponents of the
generalized Pauli operators.

For a subsystem $A$ containing $a$ wires, let $G_A$
denote the matrix obtained by retaining the corresponding
$X$ and $Z$ columns of $G$, and define
\begin{equation}
    r_A=\operatorname{rank}_{\mathbb F_p}(G_A).
\end{equation}

The number of independent generators of the stabilizer
subgroup supported entirely within $A$ is
$s_A=W-r_{A^c}$, by the rank-nullity theorem.
The reduced density matrix $\rho_A$ is a normalized
projector of rank $p^{a-s_A}$
\cite{Fattal2004,Hostens2005}.
Since complementary subsystems of a pure state have
equal entropies,
\begin{equation}
    a-s_A=(W-a)-s_{A^c}=r_A-a.
\end{equation}
Consequently,
\begin{equation}
    H_{\mathrm{VN}}(\rho_A)=(r_A-a)\ln p,
    \qquad
    \Tr\rho_A^2=p^{-(r_A-a)}.
    \label{eq:stabilizer_rank_entropy}
\end{equation}

The reduced state is therefore maximally mixed
if and only if
\begin{equation}
    r_A=2a.
\end{equation}

For bipartitions of physical parties, all constituent
wires of each selected party are included in $A$.
This criterion allows us to determine the number of
maximally mixed balanced cuts exactly using finite-field
arithmetic, without relying on numerical tolerances.

For states that factor into independent prime-dimensional
sectors, the corresponding reduced-state purities
multiply and their entropies add.

\end{document}